\pdfoutput=1
\documentclass[conference,compsoc]{IEEEtran}

\usepackage[utf8]{inputenc}
\usepackage[T1]{fontenc}
\usepackage{amsmath,amssymb,amsthm}
\usepackage{graphicx}
\usepackage{booktabs}
\usepackage{multirow}
\usepackage{array}
\usepackage{xcolor}
\usepackage{cite}
\usepackage{algorithm}
\usepackage[noend]{algorithmic}

\usepackage{microtype}
\usepackage{url}
\usepackage[hidelinks]{hyperref}

\newtheorem{theorem}{Theorem}
\newtheorem{lemma}{Lemma}
\newtheorem{proposition}{Proposition}
\newtheorem{corollary}{Corollary}
\theoremstyle{definition}
\newtheorem{definition}{Definition}
\newtheorem{remark}{Remark}

\newcommand{\R}{\mathbb{R}}
\newcommand{\E}{\mathbb{E}}
\newcommand{\Var}{\operatorname{Var}}
\newcommand{\tr}{\operatorname{tr}}
\newcommand{\unit}{\operatorname{unit}}

\newcommand{\diag}{\operatorname{diag}}
\newcommand{\KL}{\operatorname{KL}}
\newcommand{\NLL}{\operatorname{NLL}}
\newcommand{\PPL}{\operatorname{PPL}}
\newcommand{\SNR}{\operatorname{SNR}}
\newcommand{\CRB}{\operatorname{CRB}}
\newcommand{\ULP}{\operatorname{ulp}}
\newcommand{\RMSNorm}{\operatorname{RMSNorm}}

\newcommand{\DefGBOSAtwoMin}{38.26^\circ}
\newcommand{\DefGBOSAtwoProbed}{2}
\newcommand{\DefGBOSDPPL}{+0.15\%}

\newcommand{\DefGBOSFlops}{+0.00\%}
\newcommand{\DefGBOSKL}{8.46\times 10^{-2}}
\newcommand{\DefGBOSLatOv}{+0.5\%}
\newcommand{\DefGBOSPoneClean}{31}

\newcommand{\DefGBOSTopOne}{86.82\%}

\newcommand{\DefGBaseAtwoMin}{31.84^\circ}
\newcommand{\DefGBaseAtwoProbed}{2}
\newcommand{\DefGBaseDPPL}{+0.00\%}

\newcommand{\DefGBaseFlops}{+0.00\%}
\newcommand{\DefGBaseKL}{0.00}
\newcommand{\DefGBaseLatOv}{+0.0\%}
\newcommand{\DefGBasePoneClean}{24}

\newcommand{\DefGBaseTopOne}{100.00\%}

\newcommand{\DefGDenseDthreeAtwoMin}{54.36^\circ}
\newcommand{\DefGDenseDthreeAtwoProbed}{2}
\newcommand{\DefGDenseDthreeDPPL}{+3314.67\%}

\newcommand{\DefGDenseDthreeFlops}{+0.00\%}
\newcommand{\DefGDenseDthreeKL}{3.64}
\newcommand{\DefGDenseDthreeLatOv}{-1.2\%}
\newcommand{\DefGDenseDthreePoneClean}{0}

\newcommand{\DefGDenseDthreeTopOne}{22.69\%}

\newcommand{\DefGDfiveDfourAtwoMin}{\text{N/A}}
\newcommand{\DefGDfiveDfourAtwoProbed}{0}
\newcommand{\DefGDfiveDfourDPPL}{-0.07\%}

\newcommand{\DefGDfiveDfourFlops}{+4.74\%}
\newcommand{\DefGDfiveDfourKL}{7.56\times 10^{-4}}
\newcommand{\DefGDfiveDfourLatOv}{+532.2\%}
\newcommand{\DefGDfiveDfourPoneClean}{0}

\newcommand{\DefGDfiveDfourTopOne}{98.91\%}

\newcommand{\DefGDfiveMatchZeroFiveAtwoMin}{83.77^\circ}
\newcommand{\DefGDfiveMatchZeroFiveAtwoProbed}{2}
\newcommand{\DefGDfiveMatchZeroFiveDPPL}{+0.15\%}

\newcommand{\DefGDfiveMatchZeroFiveFlops}{+18.07\%}
\newcommand{\DefGDfiveMatchZeroFiveKL}{1.03\times 10^{-2}}
\newcommand{\DefGDfiveMatchZeroFiveLatOv}{+371.1\%}
\newcommand{\DefGDfiveMatchZeroFivePoneClean}{0}

\newcommand{\DefGDfiveMatchZeroFiveTopOne}{94.96\%}

\newcommand{\DefGDfiveMatchZeroTwoAtwoMin}{82.84^\circ}
\newcommand{\DefGDfiveMatchZeroTwoAtwoProbed}{2}
\newcommand{\DefGDfiveMatchZeroTwoDPPL}{-0.06\%}

\newcommand{\DefGDfiveMatchZeroTwoFlops}{+8.05\%}
\newcommand{\DefGDfiveMatchZeroTwoKL}{3.07\times 10^{-3}}
\newcommand{\DefGDfiveMatchZeroTwoLatOv}{+371.2\%}
\newcommand{\DefGDfiveMatchZeroTwoPoneClean}{0}

\newcommand{\DefGDfiveMatchZeroTwoTopOne}{97.42\%}

\newcommand{\DefGDfourAAtwoMin}{\text{N/A}}
\newcommand{\DefGDfourAAtwoProbed}{0}
\newcommand{\DefGDfourADPPL}{+0.02\%}

\newcommand{\DefGDfourAFlops}{+0.00\%}
\newcommand{\DefGDfourAKL}{2.60\times 10^{-5}}
\newcommand{\DefGDfourALatOv}{+168.3\%}
\newcommand{\DefGDfourATopOne}{99.69\%}

\newcommand{\DefGDfourBAtwoMin}{\text{N/A}}
\newcommand{\DefGDfourBAtwoProbed}{0}
\newcommand{\DefGDfourBDPPL}{-0.00\%}

\newcommand{\DefGDfourBFlops}{+0.00\%}
\newcommand{\DefGDfourBKL}{5.40\times 10^{-5}}
\newcommand{\DefGDfourBLatOv}{+1.4\%}
\newcommand{\DefGDfourBTopOne}{99.14\%}

\newcommand{\DefGDthreeAtwoMin}{74.51^\circ}
\newcommand{\DefGDthreeAtwoProbed}{2}

\newcommand{\DefGDthreeBOSAtwoMin}{52.18^\circ}
\newcommand{\DefGDthreeBOSAtwoProbed}{2}
\newcommand{\DefGDthreeBOSDPPL}{+0.15\%}

\newcommand{\DefGDthreeBOSFlops}{+0.00\%}
\newcommand{\DefGDthreeBOSKL}{8.46\times 10^{-2}}
\newcommand{\DefGDthreeBOSLatOv}{+0.6\%}
\newcommand{\DefGDthreeBOSPoneClean}{0}

\newcommand{\DefGDthreeBOSTopOne}{86.82\%}
\newcommand{\DefGDthreeDPPL}{+0.01\%}

\newcommand{\DefGDthreeFlops}{+0.00\%}
\newcommand{\DefGDthreeKL}{1.10\times 10^{-5}}
\newcommand{\DefGDthreeLatOv}{+0.0\%}
\newcommand{\DefGDthreePoneClean}{0}

\newcommand{\DefGDthreeTopOne}{100.00\%}

\newcommand{\DefGDtwoZeroFiveAtwoMin}{82.94^\circ}
\newcommand{\DefGDtwoZeroFiveAtwoProbed}{2}
\newcommand{\DefGDtwoZeroFiveDPPL}{+0.21\%}

\newcommand{\DefGDtwoZeroFiveFlops}{+0.00\%}
\newcommand{\DefGDtwoZeroFiveKL}{8.98\times 10^{-3}}
\newcommand{\DefGDtwoZeroFiveLatOv}{+8.8\%}
\newcommand{\DefGDtwoZeroFiveTopOne}{95.04\%}

\newcommand{\DefGDtwoZeroTwoAtwoMin}{83.57^\circ}
\newcommand{\DefGDtwoZeroTwoAtwoProbed}{2}
\newcommand{\DefGDtwoZeroTwoDPPL}{+0.04\%}

\newcommand{\DefGDtwoZeroTwoFlops}{+0.00\%}
\newcommand{\DefGDtwoZeroTwoKL}{3.10\times 10^{-3}}
\newcommand{\DefGDtwoZeroTwoLatOv}{+8.7\%}
\newcommand{\DefGDtwoZeroTwoTopOne}{97.62\%}

\newcommand{\DefGECtwoFiveAtwoMin}{25.83^\circ}
\newcommand{\DefGECtwoFiveAtwoProbed}{2}
\newcommand{\DefGECtwoFiveDPPL}{-0.08\%}

\newcommand{\DefGECtwoFiveFlops}{+4.74\%}
\newcommand{\DefGECtwoFiveKL}{7.49\times 10^{-4}}
\newcommand{\DefGECtwoFiveLatOv}{+362.6\%}
\newcommand{\DefGECtwoFivePoneClean}{0}

\newcommand{\DefGECtwoFiveTopOne}{99.00\%}

\newcommand{\DefGECtwoTenAtwoMin}{26.08^\circ}
\newcommand{\DefGECtwoTenAtwoProbed}{2}
\newcommand{\DefGECtwoTenDPPL}{-0.12\%}

\newcommand{\DefGECtwoTenFlops}{+8.94\%}
\newcommand{\DefGECtwoTenKL}{1.16\times 10^{-3}}
\newcommand{\DefGECtwoTenLatOv}{+362.5\%}
\newcommand{\DefGECtwoTenPoneClean}{0}

\newcommand{\DefGECtwoTenTopOne}{98.68\%}
\newcommand{\DefGLzeroBase}{50.19^\circ}

\newcommand{\DefGLzeroComboAtwoMin}{\text{N/A}}
\newcommand{\DefGLzeroComboAtwoProbed}{0}
\newcommand{\DefGLzeroComboDPPL}{-0.23\%}

\newcommand{\DefGLzeroComboFlops}{+1.32\%}
\newcommand{\DefGLzeroComboKL}{3.21\times 10^{-3}}
\newcommand{\DefGLzeroComboLatOv}{+14.9\%}
\newcommand{\DefGLzeroComboTopOne}{97.19\%}

\newcommand{\DefGLzeroDtwoFiftyAtwoMin}{\text{N/A}}
\newcommand{\DefGLzeroDtwoFiftyAtwoProbed}{0}
\newcommand{\DefGLzeroDtwoFiftyDPPL}{+8.29\%}

\newcommand{\DefGLzeroDtwoFiftyFlops}{+0.00\%}
\newcommand{\DefGLzeroDtwoFiftyKL}{0.13}
\newcommand{\DefGLzeroDtwoFiftyLatOv}{-0.2\%}
\newcommand{\DefGLzeroDtwoFiftyTopOne}{84.02\%}

\newcommand{\DefGLzeroDtwoFiveAtwoMin}{32.33^\circ}
\newcommand{\DefGLzeroDtwoFiveAtwoProbed}{2}
\newcommand{\DefGLzeroDtwoFiveDPPL}{-0.06\%}

\newcommand{\DefGLzeroDtwoFiveFlops}{+0.00\%}
\newcommand{\DefGLzeroDtwoFiveKL}{1.59\times 10^{-3}}
\newcommand{\DefGLzeroDtwoFiveLatOv}{+1.1\%}
\newcommand{\DefGLzeroDtwoFiveTopOne}{98.45\%}

\newcommand{\DefGLzeroDtwoTwentyAtwoMin}{45.73^\circ}
\newcommand{\DefGLzeroDtwoTwentyAtwoProbed}{2}
\newcommand{\DefGLzeroDtwoTwentyDPPL}{-0.04\%}

\newcommand{\DefGLzeroDtwoTwentyFlops}{+0.00\%}
\newcommand{\DefGLzeroDtwoTwentyKL}{1.12\times 10^{-2}}
\newcommand{\DefGLzeroDtwoTwentyLatOv}{+1.0\%}
\newcommand{\DefGLzeroDtwoTwentyTopOne}{95.13\%}
\newcommand{\DefGLzeroECtwo}{33.72^\circ}
\newcommand{\DefGLzeroSmoothSMoE}{8.24^\circ}
\newcommand{\DefGLzeroSoftLap}{28.47^\circ}

\newcommand{\DefGMatchRatioZeroTwo}{1.012}

\newcommand{\DefGSmoothSMoEAtwoMin}{\text{N/A}}
\newcommand{\DefGSmoothSMoEAtwoProbed}{0}
\newcommand{\DefGSmoothSMoEDPPL}{-0.41\%}

\newcommand{\DefGSmoothSMoEFlops}{+81.73\%}
\newcommand{\DefGSmoothSMoEKL}{3.82\times 10^{-3}}
\newcommand{\DefGSmoothSMoELatOv}{+353.0\%}
\newcommand{\DefGSmoothSMoEPoneClean}{0}

\newcommand{\DefGSmoothSMoETopOne}{97.25\%}

\newcommand{\DefGSoftLapAtwoMin}{31.47^\circ}
\newcommand{\DefGSoftLapAtwoProbed}{1}
\newcommand{\DefGSoftLapDPPL}{-0.31\%}

\newcommand{\DefGSoftLapFlops}{+122.15\%}
\newcommand{\DefGSoftLapKL}{2.39\times 10^{-3}}
\newcommand{\DefGSoftLapLatOv}{+468.4\%}
\newcommand{\DefGSoftLapPoneClean}{0}

\newcommand{\DefGSoftLapTopOne}{97.79\%}

\newcommand{\DefGSoftSigAtwoMin}{\text{N/A}}
\newcommand{\DefGSoftSigAtwoProbed}{0}
\newcommand{\DefGSoftSigDPPL}{-0.38\%}

\newcommand{\DefGSoftSigFlops}{+129.44\%}
\newcommand{\DefGSoftSigKL}{3.30\times 10^{-3}}
\newcommand{\DefGSoftSigLatOv}{+256.9\%}
\newcommand{\DefGSoftSigPoneClean}{0}

\newcommand{\DefGSoftSigTopOne}{97.45\%}

\newcommand{\DefOBOSAtwoMin}{\text{N/A}}
\newcommand{\DefOBOSAtwoProbed}{0}
\newcommand{\DefOBOSDPPL}{+4.30\%}

\newcommand{\DefOBOSFlops}{+0.00\%}
\newcommand{\DefOBOSKL}{5.49\times 10^{-2}}
\newcommand{\DefOBOSLatOv}{+1.2\%}

\newcommand{\DefOBOSPoneCleanNineFive}{7}

\newcommand{\DefOBOSTopOne}{91.92\%}

\newcommand{\DefOBaseAtwoMin}{\text{N/A}}
\newcommand{\DefOBaseAtwoProbed}{0}
\newcommand{\DefOBaseDPPL}{+0.00\%}

\newcommand{\DefOBaseFlops}{+0.00\%}
\newcommand{\DefOBaseKL}{0.00}
\newcommand{\DefOBaseLatOv}{+0.0\%}

\newcommand{\DefOBasePoneCleanNineFive}{12}

\newcommand{\DefOBaseTopOne}{100.00\%}

\newcommand{\DefODenseDthreeAtwoMin}{84.67^\circ}
\newcommand{\DefODenseDthreeAtwoProbed}{1}
\newcommand{\DefODenseDthreeDPPL}{+132.73\%}

\newcommand{\DefODenseDthreeFlops}{+0.00\%}
\newcommand{\DefODenseDthreeKL}{0.77}
\newcommand{\DefODenseDthreeLatOv}{-4.5\%}

\newcommand{\DefODenseDthreePoneCleanNineFive}{0}

\newcommand{\DefODenseDthreeTopOne}{64.60\%}

\newcommand{\DefODfiveDfourAtwoMin}{\text{N/A}}
\newcommand{\DefODfiveDfourAtwoProbed}{0}
\newcommand{\DefODfiveDfourDPPL}{-0.11\%}

\newcommand{\DefODfiveDfourFlops}{+6.71\%}
\newcommand{\DefODfiveDfourKL}{1.16\times 10^{-3}}
\newcommand{\DefODfiveDfourLatOv}{+161.1\%}

\newcommand{\DefODfiveDfourPoneCleanNineFive}{0}

\newcommand{\DefODfiveDfourTopOne}{97.90\%}

\newcommand{\DefODfiveMatchZeroFiveAtwoMin}{\text{N/A}}
\newcommand{\DefODfiveMatchZeroFiveAtwoProbed}{0}
\newcommand{\DefODfiveMatchZeroFiveDPPL}{+0.07\%}

\newcommand{\DefODfiveMatchZeroFiveFlops}{+26.41\%}
\newcommand{\DefODfiveMatchZeroFiveKL}{8.57\times 10^{-3}}
\newcommand{\DefODfiveMatchZeroFiveLatOv}{+99.0\%}

\newcommand{\DefODfiveMatchZeroFivePoneCleanNineFive}{0}

\newcommand{\DefODfiveMatchZeroFiveTopOne}{95.63\%}

\newcommand{\DefODfiveMatchZeroTwoAtwoMin}{\text{N/A}}
\newcommand{\DefODfiveMatchZeroTwoAtwoProbed}{0}
\newcommand{\DefODfiveMatchZeroTwoDPPL}{+0.00\%}

\newcommand{\DefODfiveMatchZeroTwoFlops}{+11.31\%}
\newcommand{\DefODfiveMatchZeroTwoKL}{3.11\times 10^{-3}}
\newcommand{\DefODfiveMatchZeroTwoLatOv}{+98.3\%}

\newcommand{\DefODfiveMatchZeroTwoPoneCleanNineFive}{0}

\newcommand{\DefODfiveMatchZeroTwoTopOne}{97.37\%}

\newcommand{\DefODfourAAtwoMin}{\text{N/A}}
\newcommand{\DefODfourAAtwoProbed}{0}
\newcommand{\DefODfourADPPL}{+0.02\%}

\newcommand{\DefODfourAFlops}{+0.00\%}
\newcommand{\DefODfourAKL}{2.80\times 10^{-5}}
\newcommand{\DefODfourALatOv}{+69.0\%}
\newcommand{\DefODfourATopOne}{98.98\%}

\newcommand{\DefODfourBAtwoMin}{\text{N/A}}
\newcommand{\DefODfourBAtwoProbed}{0}
\newcommand{\DefODfourBDPPL}{+0.02\%}

\newcommand{\DefODfourBFlops}{+0.00\%}
\newcommand{\DefODfourBKL}{6.60\times 10^{-5}}
\newcommand{\DefODfourBLatOv}{+2.1\%}
\newcommand{\DefODfourBTopOne}{99.97\%}

\newcommand{\DefODthreeAtwoMin}{80.92^\circ}
\newcommand{\DefODthreeAtwoProbed}{1}

\newcommand{\DefODthreeBOSAtwoMin}{72.92^\circ}
\newcommand{\DefODthreeBOSAtwoProbed}{1}
\newcommand{\DefODthreeBOSDPPL}{+4.30\%}

\newcommand{\DefODthreeBOSFlops}{+0.00\%}
\newcommand{\DefODthreeBOSKL}{5.49\times 10^{-2}}
\newcommand{\DefODthreeBOSLatOv}{+1.4\%}

\newcommand{\DefODthreeBOSPoneCleanNineFive}{0}

\newcommand{\DefODthreeBOSTopOne}{91.92\%}
\newcommand{\DefODthreeDPPL}{+0.00\%}

\newcommand{\DefODthreeFlops}{+0.00\%}
\newcommand{\DefODthreeKL}{0.00}
\newcommand{\DefODthreeLatOv}{+1.4\%}

\newcommand{\DefODthreePoneCleanNineFive}{0}

\newcommand{\DefODthreeTopOne}{100.00\%}

\newcommand{\DefODtwoZeroFiveAtwoMin}{\text{N/A}}
\newcommand{\DefODtwoZeroFiveAtwoProbed}{0}
\newcommand{\DefODtwoZeroFiveDPPL}{+0.46\%}

\newcommand{\DefODtwoZeroFiveFlops}{+0.00\%}
\newcommand{\DefODtwoZeroFiveKL}{8.09\times 10^{-3}}
\newcommand{\DefODtwoZeroFiveLatOv}{+5.1\%}
\newcommand{\DefODtwoZeroFiveTopOne}{95.83\%}

\newcommand{\DefODtwoZeroTwoAtwoMin}{\text{N/A}}
\newcommand{\DefODtwoZeroTwoAtwoProbed}{0}
\newcommand{\DefODtwoZeroTwoDPPL}{+0.05\%}

\newcommand{\DefODtwoZeroTwoFlops}{+0.00\%}
\newcommand{\DefODtwoZeroTwoKL}{3.40\times 10^{-3}}
\newcommand{\DefODtwoZeroTwoLatOv}{+5.0\%}
\newcommand{\DefODtwoZeroTwoTopOne}{97.18\%}

\newcommand{\DefOECtwoFiveAtwoMin}{\text{N/A}}
\newcommand{\DefOECtwoFiveAtwoProbed}{0}
\newcommand{\DefOECtwoFiveDPPL}{-0.12\%}

\newcommand{\DefOECtwoFiveFlops}{+6.71\%}
\newcommand{\DefOECtwoFiveKL}{1.15\times 10^{-3}}
\newcommand{\DefOECtwoFiveLatOv}{+94.3\%}

\newcommand{\DefOECtwoFivePoneCleanNineFive}{0}

\newcommand{\DefOECtwoFiveTopOne}{98.29\%}

\newcommand{\DefOECtwoTenAtwoMin}{\text{N/A}}
\newcommand{\DefOECtwoTenAtwoProbed}{0}
\newcommand{\DefOECtwoTenDPPL}{-0.25\%}

\newcommand{\DefOECtwoTenFlops}{+12.60\%}
\newcommand{\DefOECtwoTenKL}{1.51\times 10^{-3}}
\newcommand{\DefOECtwoTenLatOv}{+94.2\%}

\newcommand{\DefOECtwoTenPoneCleanNineFive}{0}

\newcommand{\DefOECtwoTenTopOne}{98.00\%}
\newcommand{\DefOLzeroBase}{79.88^\circ}

\newcommand{\DefOLzeroComboAtwoMin}{\text{N/A}}
\newcommand{\DefOLzeroComboAtwoProbed}{0}
\newcommand{\DefOLzeroComboDPPL}{-0.01\%}

\newcommand{\DefOLzeroComboFlops}{+3.16\%}
\newcommand{\DefOLzeroComboKL}{3.09\times 10^{-3}}
\newcommand{\DefOLzeroComboLatOv}{+7.8\%}
\newcommand{\DefOLzeroComboTopOne}{97.31\%}

\newcommand{\DefOLzeroDtwoFiftyAtwoMin}{\text{N/A}}
\newcommand{\DefOLzeroDtwoFiftyAtwoProbed}{0}
\newcommand{\DefOLzeroDtwoFiftyDPPL}{+0.89\%}

\newcommand{\DefOLzeroDtwoFiftyFlops}{+0.00\%}
\newcommand{\DefOLzeroDtwoFiftyKL}{1.78\times 10^{-2}}
\newcommand{\DefOLzeroDtwoFiftyLatOv}{+1.4\%}
\newcommand{\DefOLzeroDtwoFiftyTopOne}{94.45\%}

\newcommand{\DefOLzeroDtwoFiveAtwoMin}{\text{N/A}}
\newcommand{\DefOLzeroDtwoFiveAtwoProbed}{0}
\newcommand{\DefOLzeroDtwoFiveDPPL}{+0.05\%}

\newcommand{\DefOLzeroDtwoFiveFlops}{+0.00\%}
\newcommand{\DefOLzeroDtwoFiveKL}{2.21\times 10^{-3}}
\newcommand{\DefOLzeroDtwoFiveLatOv}{+1.1\%}
\newcommand{\DefOLzeroDtwoFiveTopOne}{97.93\%}

\newcommand{\DefOLzeroDtwoTwentyAtwoMin}{\text{N/A}}
\newcommand{\DefOLzeroDtwoTwentyAtwoProbed}{0}
\newcommand{\DefOLzeroDtwoTwentyDPPL}{+0.04\%}

\newcommand{\DefOLzeroDtwoTwentyFlops}{+0.00\%}
\newcommand{\DefOLzeroDtwoTwentyKL}{5.29\times 10^{-3}}
\newcommand{\DefOLzeroDtwoTwentyLatOv}{+2.0\%}
\newcommand{\DefOLzeroDtwoTwentyTopOne}{96.75\%}
\newcommand{\DefOLzeroECtwo}{17.12^\circ}
\newcommand{\DefOLzeroSmoothSMoE}{\text{N/A}}
\newcommand{\DefOLzeroSoftLap}{\text{N/A}}

\newcommand{\DefOMatchRatioZeroTwo}{1.092}

\newcommand{\DefOSmoothSMoEAtwoMin}{\text{N/A}}
\newcommand{\DefOSmoothSMoEAtwoProbed}{0}
\newcommand{\DefOSmoothSMoEDPPL}{-0.70\%}

\newcommand{\DefOSmoothSMoEFlops}{+151.41\%}
\newcommand{\DefOSmoothSMoEKL}{3.86\times 10^{-3}}
\newcommand{\DefOSmoothSMoELatOv}{+93.7\%}

\newcommand{\DefOSmoothSMoEPoneCleanNineFive}{0}

\newcommand{\DefOSmoothSMoETopOne}{96.75\%}

\newcommand{\DefOSoftLapAtwoMin}{\text{N/A}}
\newcommand{\DefOSoftLapAtwoProbed}{0}
\newcommand{\DefOSoftLapDPPL}{-0.56\%}

\newcommand{\DefOSoftLapFlops}{+237.53\%}
\newcommand{\DefOSoftLapKL}{2.58\times 10^{-3}}
\newcommand{\DefOSoftLapLatOv}{+122.3\%}

\newcommand{\DefOSoftLapPoneCleanNineFive}{0}

\newcommand{\DefOSoftLapTopOne}{97.50\%}

\newcommand{\DefOSoftSigAtwoMin}{\text{N/A}}
\newcommand{\DefOSoftSigAtwoProbed}{0}
\newcommand{\DefOSoftSigDPPL}{-0.67\%}

\newcommand{\DefOSoftSigFlops}{+251.48\%}
\newcommand{\DefOSoftSigKL}{3.39\times 10^{-3}}
\newcommand{\DefOSoftSigLatOv}{+66.3\%}

\newcommand{\DefOSoftSigPoneCleanNineFive}{0}

\newcommand{\DefOSoftSigTopOne}{97.04\%}
\newcommand{\GraftGBfLinBErr}{100.13\%}
\newcommand{\GraftGBfLinCos}{0.99768}

\newcommand{\GraftGBfLinWErr}{94.29\%}
\newcommand{\GraftGLinTwoBErr}{6.05\%}
\newcommand{\GraftGLinTwoCos}{0.99942}
\newcommand{\GraftGLinTwoLayerLtwo}{0.0241}

\newcommand{\GraftGLinTwoWErr}{0.05\%}
\newcommand{\GraftGSigLowABErr}{26.03\%}
\newcommand{\GraftGSigLowACos}{0.91283}

\newcommand{\GraftGSigLowAWErr}{18.04\%}
\newcommand{\GraftGSigLowBBErr}{61.21\%}
\newcommand{\GraftGSigLowBCos}{0.84178}

\newcommand{\GraftGSigLowBWErr}{50.50\%}
\newcommand{\GraftGSigOneBErr}{4.44\%}
\newcommand{\GraftGSigOneCos}{0.99663}

\newcommand{\GraftGSigOneWErr}{0.75\%}
\newcommand{\GraftGSoftTwoBErr}{4.29\%}
\newcommand{\GraftGSoftTwoCos}{0.99933}
\newcommand{\GraftGSoftTwoLayerLtwo}{0.0157}

\newcommand{\GraftGSoftTwoWErr}{2.39\%}
\newcommand{\GraftOLinBErr}{142.35\%}
\newcommand{\GraftOLinCos}{0.99547}
\newcommand{\GraftOLinLayerLtwo}{0.1500}

\newcommand{\GraftOLinWErr}{113.37\%}
\newcommand{\GraftOSigBErr}{71.64\%}
\newcommand{\GraftOSigCos}{0.95488}
\newcommand{\GraftOSigLayerLtwo}{0.0582}

\newcommand{\GraftOSigWErr}{3.89\%}
\newcommand{\GraftOSoftBErr}{14.79\%}
\newcommand{\GraftOSoftCos}{0.99677}
\newcommand{\GraftOSoftLayerLtwo}{0.0339}

\newcommand{\GraftOSoftWErr}{17.05\%}

\newcommand{\GraniteEvalTok}{3,491}

\newcommand{\GraniteLallKL}{9.29\times 10^{-4}}

\newcommand{\GraniteLallTopOne}{99.03\%}

\newcommand{\GraniteMaxChatErr}{2.61\%}

\newcommand{\GraniteMeanCos}{0.999981}

\newcommand{\GraniteMedChatErr}{0.63\%}
\newcommand{\GraniteMinLayerCos}{0.999927}

\newcommand{\GraniteRandKL}{6.86}
\newcommand{\GraniteRandKLRatio}{7379}

\newcommand{\GraniteRandTopOne}{2.69\%}
\newcommand{\GraniteTopOneCiHi}{99.30\%}
\newcommand{\GraniteTopOneCiLo}{98.64\%}

\newcommand{\GraniteUncalKL}{7.13\times 10^{-2}}
\newcommand{\GraniteUncalKLRatio}{76.8}

\newcommand{\GraniteUncalTopOne}{87.42\%}

\newcommand{\OlmoeBlindFourKL}{0.21}

\newcommand{\OlmoeBlindFourTopOne}{81.94\%}
\newcommand{\OlmoeBlindOverExactKLRatio}{5.10}

\newcommand{\OlmoeBlindRandKL}{2.11}

\newcommand{\OlmoeBlindRandTopOne}{44.53\%}
\newcommand{\OlmoeBlindTopOneCiHi}{83.26\%}
\newcommand{\OlmoeBlindTopOneCiLo}{80.53\%}

\newcommand{\OlmoeBlindUncalKL}{0.37}

\newcommand{\OlmoeBlindUncalTopOne}{75.21\%}
\newcommand{\OlmoeEvalTok}{3,045}

\newcommand{\OlmoeExactFourKL}{4.09\times 10^{-2}}

\newcommand{\OlmoeExactFourTopOne}{91.33\%}

\newcommand{\OlmoeKeptNormals}{4,629}

\newcommand{\OlmoeTotalQ}{205.86\text{M}}
\newcommand{\OlmoeTotalWallH}{9.55}

\newcommand{\PtwoCompDPPL}{-0.070\%}
\newcommand{\PtwoCompKL}{9.30\times 10^{-4}}
\newcommand{\PtwoCompTopOne}{99.08\%}
\newcommand{\PtwoEtwoGaussLtwo}{0.0948}
\newcommand{\PtwoEtwoGoldRDPPL}{-0.012\%}
\newcommand{\PtwoEtwoGoldRKL}{1.78\times 10^{-4}}
\newcommand{\PtwoEtwoGoldRLtwo}{0.0119}
\newcommand{\PtwoEtwoGoldRTopOne}{99.65\%}
\newcommand{\PtwoEtwoGoldRandRKL}{6.01\times 10^{-2}}
\newcommand{\PtwoEtwoGoldRatioRand}{337.1}
\newcommand{\PtwoEtwoGoldRatioZero}{33.6}
\newcommand{\PtwoEtwoGoldZeroRKL}{5.99\times 10^{-3}}
\newcommand{\PtwoEtwoHybRDPPL}{+0.368\%}
\newcommand{\PtwoEtwoHybRKL}{8.01\times 10^{-4}}
\newcommand{\PtwoEtwoHybRLtwo}{0.0451}
\newcommand{\PtwoEtwoHybRTopOne}{99.31\%}
\newcommand{\PtwoEtwoHybRandRKL}{0.11}
\newcommand{\PtwoEtwoHybRatioRand}{140.5}
\newcommand{\PtwoEtwoHybRatioZero}{7.5}
\newcommand{\PtwoEtwoHybZeroRKL}{5.99\times 10^{-3}}
\newcommand{\PtwoEtwoPoneRDPPL}{+0.009\%}
\newcommand{\PtwoEtwoPoneRKL}{1.64\times 10^{-4}}
\newcommand{\PtwoEtwoPoneRLtwo}{0.0082}
\newcommand{\PtwoEtwoPoneRTopOne}{99.48\%}
\newcommand{\PtwoEtwoPoneRandRKL}{8.00\times 10^{-2}}
\newcommand{\PtwoEtwoPoneRatioRand}{488.1}
\newcommand{\PtwoEtwoPoneRatioZero}{36.5}
\newcommand{\PtwoEtwoPoneTopOneRKL}{8.96\times 10^{-5}}
\newcommand{\PtwoEtwoPoneTopOneRatioRand}{10430}
\newcommand{\PtwoEtwoPoneTopOneRatioZero}{326.8}
\newcommand{\PtwoEtwoPoneZeroRKL}{5.99\times 10^{-3}}
\newcommand{\PtwoEtwoPooledRandKL}{8.42\times 10^{-2}}
\newcommand{\PtwoEtwoScaleErr}{0.201\%}
\newcommand{\PtwoEtwoSignAcc}{99.80\%}
\newcommand{\PtwoEtwoWdMean}{0.999926}
\newcommand{\PtwoEzeroGaussLtwo}{0.0246}
\newcommand{\PtwoEzeroGoldRDPPL}{+0.034\%}
\newcommand{\PtwoEzeroGoldRKL}{1.06\times 10^{-4}}
\newcommand{\PtwoEzeroGoldRLtwo}{0.0169}
\newcommand{\PtwoEzeroGoldRTopOne}{99.52\%}
\newcommand{\PtwoEzeroGoldRandRKL}{0.12}
\newcommand{\PtwoEzeroGoldRatioRand}{1137.5}
\newcommand{\PtwoEzeroGoldRatioZero}{18.8}
\newcommand{\PtwoEzeroGoldZeroRKL}{2.00\times 10^{-3}}

\newcommand{\PtwoEzeroWdMin}{0.9997}
\newcommand{\PtwoGoldQ}{1.456\text{M}}
\newcommand{\PtwoGoldQPerParam}{0.93}
\newcommand{\PtwoHybridQ}{875.6\text{k}}
\newcommand{\PtwoHybridQPerParam}{0.56}
\newcommand{\PtwoPoneRouterCos}{0.999995}
\newcommand{\PtwoRoutedFracEtwo}{16.50\%}
\newcommand{\PtwoRoutedFracEzero}{23.95\%}
\newcommand{\PtwoRoutedTokEtwo}{576}
\newcommand{\PtwoRoutedTokEzero}{836}
\newcommand{\PtwoTopOneSliceCiHi}{99.37\%}
\newcommand{\PtwoTopOneSliceCiLo}{82.29\%}
\newcommand{\SynAfourModeFDeg}{21.97^\circ}
\newcommand{\SynAfourModeTDeg}{21.96^\circ}
\newcommand{\SynDfiveModeFDeg}{1.82^\circ}
\newcommand{\SynDfiveModeTDeg}{1.87^\circ}
\newcommand{\SynECtwoHiDeg}{5.12^\circ}
\newcommand{\SynECtwoLowDeg}{1.15^\circ}
\newcommand{\SynECtwoMidDeg}{2.39^\circ}
\newcommand{\SynSmoothSMoEDeg}{11.69^\circ}
\newcommand{\SynSmoothSMoEDfourDeg}{14.51^\circ}
\newcommand{\SynSoftLapDeg}{4.31^\circ}
\newcommand{\SynSoftSigDeg}{11.05^\circ}
\newcommand{\ThmDenseLzeroCurvJump}{21.4}

\newcommand{\ThmFfourPassTwoWFourAEight}{3.784^\circ}
\newcommand{\ThmFfourPassTwoWFourASixteen}{1.375^\circ}

\newcommand{\ThmFthreeCondEq}{1459.9}
\newcommand{\ThmFthreeCondFine}{7.51}
\newcommand{\ThmFthreeLegacyPostResErr}{7.55}
\newcommand{\ThmFthreeMinCosEqGranite}{0.0355}
\newcommand{\ThmFthreePairDiffErr}{0.0114}

\newcommand{\TopFiveCleanTwoPct}{76.8\%}
\newcommand{\TopFiveInlierMed}{0.516^\circ}

\newcommand{\TopFiveKept}{328}

\begin{document}

\title{Exact Router Extraction in Production Mixture-of-Experts LLMs}

\author{%
\IEEEauthorblockN{Jiashuo Liu$^{1}$, Yi Chen$^{2}$, Manman Li$^{1}$, and Shaozhen Chen$^{1}$}
\IEEEauthorblockA{$^{1}$Cyberspace Force Information Engineering University, Zhengzhou, Henan, China\\
$^{2}$Institute for Advanced Study, Tsinghua University, Beijing, China}
}

\maketitle

\begin{abstract}
Sparse Mixture-of-Experts (MoE) language models reduce inference cost by routing each token to only a few experts, yet this discrete selection creates sharp switching boundaries inside every layer.
Targeting exact parameter extraction, we study whether an external attacker with continuous inputs and output scores can recover hidden routing weights.
We also examine practical defenses and their effectiveness.
On the attack side, we show that large continuous inputs weaken earlier-layer nonlinearities, exposing hidden deep routing boundaries directly in the final output scores.
Building on this observation, we develop a black-box extraction method that separates and recovers hidden routers using only a small subset of output scores---or even just the top-5 log-probabilities.
On unmodified Granite-1B (FP32) and OLMoE-1B-7B (native BF16), our method recovers all 24 and four deep routers at \GraniteMeanCos{} and over 0.99 weight cosine, reaching \GraniteLallTopOne{} and \OlmoeBlindFourTopOne{} next-token agreement, respectively.
On the defense side, we prove that hiding routing boundaries by softening discrete switches or adding randomness faces an inherent accuracy--security trade-off and incurs substantial GPU latency.
Therefore, because deep extraction relies on abnormally large inputs, simply capping input norms to the normal token range blocks deep-layer attacks at virtually zero cost and no quality loss.
\end{abstract}

\section{Introduction}
\label{sec:intro}

Large language models (LLMs) have become core infrastructure across modern AI systems and represent substantial proprietary training investment, yet scaling dense architectures drives up inference cost alongside parameter count.
To break this bottleneck, frontier systems increasingly adopt Sparse Mixture-of-Experts (MoE) architectures~\cite{shazeer2017outrageously}, which use a learned router in each layer to activate only a small subset of feed-forward networks (``experts'') per token, expanding model capacity at nearly constant compute.
As these models grow in commercial value, the black-box extraction and security attacks long studied on dense neural networks and LLMs~\cite{carlini2020cryptanalytic,carlini2024stealing} have recently extended to MoE architectures.

Existing attacks on MoE models have explored several distinct vectors: co-batching tie probes can steal user prompts~\cite{yona2024stealing}, microarchitectural side channels can infer active experts~\cite{ding2025moecho,kalyanapu2025gatebleed}, routing traces leak membership and input text~\cite{nuriyev2026expert,tan2026membership,wang2026utilization}, gate-guided attacks disable safety-critical experts~\cite{wu2026gatebreaker}, and open-weight expert attribution enables unauthorized pruning and compression~\cite{neogi2025exploiting}.
Together, these studies show that sparse routing introduces a substantial attack surface, with existing efforts centered on user privacy, active expert identification, safety disruption, and approximate model compression.

\begin{figure*}[t]
\centering
\includegraphics{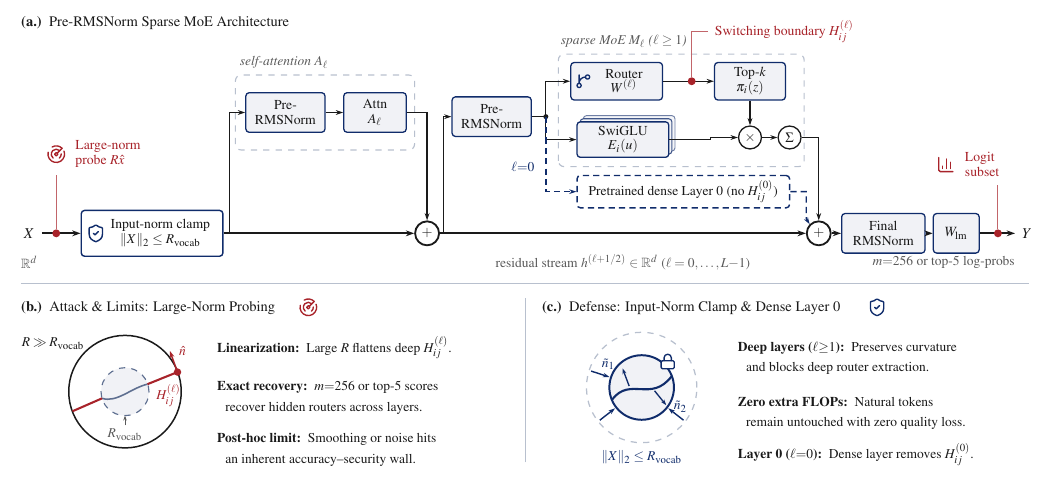}
\caption{Overview of router extraction and defenses in a Pre-RMSNorm Sparse MoE. (a)~Model architecture and attack-defense interfaces. (b)~Large-norm boundary flattening. (c)~Input-norm clamping and dense Layer~0.}
\label{fig:system_circuit}
\end{figure*}

By contrast, exact parameter extraction recovers the underlying model weights themselves rather than merely approximating output behavior.
In a Sparse MoE, routing weights govern the computational path of every token; exposing them reveals proprietary expert specialization and opens the door to expert theft and targeted attacks.
Recent cryptanalytic works extract dense Transformers~\cite{tang2026gpt2,chen2026discrete,shen2026pythia32,zheng2026pythia16} as well as shallow or small FP64 MoEs using full logits~\cite{zhang2026moeextract,tang2026moe}.
Yet production MoEs run under finite precision (FP32 and BF16) with limited output scores, and existing smooth-routing methods~\cite{huu2026smoothsmoe,zasada2026softmoe,dong2025maxscore} were not designed for extraction resistance.
Understanding both the real reach of exact extraction and the true cost of defenses is therefore essential for securing modern MoE deployments.

To this end, we conduct a systematic theoretical and empirical study from both the offensive and defensive perspectives.
We consider the following black-box assumption: an external adversary has no access to model weights or intermediate states, and can only submit continuous embedding inputs and observe limited final output scores.
Our main contributions are summarized below:
\begin{enumerate}
\item \textbf{Exact Extraction for Finite-Precision MoEs.}
We analyze how large continuous inputs weaken earlier-layer nonlinearities and expose deep routing boundaries directly in the final output scores.
Building on this analysis, we design an end-to-end black-box extraction method that separates, orders, and calibrates hidden routers from limited final output scores---or even strict top-5 log-probabilities---and reconstructs complete single-expert weights when first-layer module access is available.
\item \textbf{Theoretical Boundaries of Extraction.}
We establish clear feasibility limits across three dimensions: why discrete text probes fail to extract multi-layer MoEs whereas continuous inputs succeed, how far extraction reaches under FP32, FP16, BF16, and quantized formats, and the width condition under which complete experts can be isolated directly from final outputs.
\item \textbf{Defense Limits and Input-Norm Hardening.}
We prove that hiding routing boundaries by softening discrete switches or adding randomness faces an inherent accuracy--security trade-off.
Because deep extraction relies on abnormally large inputs, we propose capping input vector norms to the normal token range to block deep-layer attacks at virtually zero cost and no quality loss, and provide a dense first-layer design for future MoE models.
\item \textbf{Empirical Evaluation on Production MoEs.}
We evaluate our attacks and defenses on two unmodified open-source MoE models.
On Granite-1B (FP32), using 256 final logits, our method recovers all 24 routers at \GraniteMeanCos{} average weight cosine and \GraniteLallTopOne{} next-token agreement, extends across all 24 layers under strict top-5 log-probabilities, and reconstructs complete experts at over 0.9999 cosine under first-layer access.
On OLMoE-1B-7B (native BF16), it recovers four deep routers at over 0.99 median weight cosine and \OlmoeBlindFourTopOne{} next-token agreement.
On the defense side, we evaluate 21 configurations per model---spanning routing smoothing, router noise, output perturbation, and architectural defenses---under both adaptive attacks and real GPU latency, showing that routing smoothing adds \DefOSoftSigLatOv{}--\DefGSoftLapLatOv{} latency whereas input-norm capping incurs \DefGDthreeLatOv{}--\DefODthreeLatOv{} latency overhead and preserves \DefGDthreeTopOne{} next-token agreement while blocking deep-layer extraction.
\end{enumerate}

Fig.~\ref{fig:system_circuit} illustrates our overall attack-and-defense framework.

\section{Preliminaries}
\label{sec:threat_discrete}

This section formalizes the Pre-RMSNorm Sparse Mixture-of-Experts (MoE) architecture and defines our threat model and practical deployment boundaries.

\subsection{Basic Definitions and Notation}
\label{sec:notation}

\begin{definition}[Pre-RMSNorm Sparse MoE Transformer]
\label{def:moe_arch}
An $L$-layer causal Pre-RMSNorm Sparse MoE Transformer of hidden dimension $d$ updates its residual stream $h^{(\ell)} \in \R^d$ across layers $\ell \in \{0, \dots, L-1\}$ via
\begin{equation}
h^{(\ell+1/2)} = h^{(\ell)} + A_\ell\!\bigl(\RMSNorm(h^{(\ell)})\bigr),
\label{eq:res_attn}
\end{equation}
\begin{equation}
h^{(\ell+1)} = h^{(\ell+1/2)} + M_\ell\!\bigl(\RMSNorm(h^{(\ell+1/2)})\bigr),
\label{eq:res_moe}
\end{equation}
where $A_\ell$ is a self-attention sublayer and $M_\ell$ is a Sparse MoE sublayer with $E$ feed-forward experts $\{E_i^{(\ell)}\}_{i=1}^E$ activating the top-$k$ experts per token:
\begin{equation}
M_\ell(u) = \sum_{i \in \operatorname{Top}_k(z^{(\ell)})} \pi_i^{(\ell)}\!\bigl(z^{(\ell)}\bigr)\, E_i^{(\ell)}(u),
\label{eq:moe_sum}
\end{equation}
with softmax gate weights $\pi_i^{(\ell)}$ and router logits $z^{(\ell)} = W^{(\ell)} \hat{h}^{(\ell+1/2)}$, where $\hat{h} = h / \|h\|_2$ and $W^{(\ell)} \in \R^{E \times d}$ has rows $w_i^{(\ell)}$.
\end{definition}

In this formulation, Pre-RMSNorm normalizes hidden states to the unit direction $\hat{h}$ up to a learned gain vector; absorbing this gain into the linear router yields the effective router matrix $W^{(\ell)}$ and scale-invariant logits $z^{(\ell)}$.

\begin{definition}[Routing Switching Boundary]
\label{def:tie_boundary}
For experts $i$ and $j$ in layer~$\ell$, the rank-$k$ routing switching boundary on the unit sphere $\mathbb{S}^{d-1}$ is
\begin{equation}
\begin{aligned}
H_{ij}^{(\ell)} = \bigl\{\hat{h} \in \mathbb{S}^{d-1} :\;& (w_i^{(\ell)} - w_j^{(\ell)})^\top \hat{h} = 0, \\
& z_i^{(\ell)} = z_j^{(\ell)} = z_{(k)}^{(\ell)}\bigr\}.
\end{aligned}
\label{eq:tie_cone}
\end{equation}
\end{definition}

Crossing $H_{ij}^{(\ell)}$ abruptly swaps expert $i$ for expert $j$, injecting a discontinuous jump into $M_\ell$ whose normal directly encodes the router row difference $w_i^{(\ell)} - w_j^{(\ell)}$.

\subsection{Threat Model and Deployment Surfaces}
\label{sec:threat_model}

\noindent\textbf{Threat Model.}
The adversary's goal is to recover the hidden router weight matrices $W^{(\ell)}$ of a deployed Sparse MoE model exactly, rather than merely approximating its output distribution.
The adversary knows only the model's basic architecture configuration (layer count $L$, hidden dimension $d$, expert count $E$, active count $k$, expert width, and runtime precision), and has no access to model weights, normalization gains, or intermediate states.
To interact with the model, the adversary queries a black-box final-logit interface: it submits a continuous embedding $X \in \R^d$ and observes only the top-$K$ final output scores or log-probabilities (e.g., $K = 5$), or a fixed subset of final logits $Y(X) \in \R^m$ ($m \ll V$).

\noindent\textbf{Deployment Surfaces and Scope.}
This continuous embedding interface arises in three practical deployment settings: raw embedding-input serving engines (such as vLLM and SGLang), soft-prompt customization APIs, and split-inference backends.
Official documentation of mainstream open-source serving frameworks shows that vLLM's prompt-embedding option and SGLang's raw embedding-input endpoint validate tensor shape and data type but enforce no default $L_2$-norm limit, whereas standard HuggingFace TGI text endpoints accept discrete token IDs only.
To delineate scope, let $R_{\mathrm{vocab}}$ denote the maximum $L_2$ norm of natural vocabulary embeddings.
First, continuous embedding access does not apply to text-only chat APIs.
Second, mainstream vision-language models (VLMs) normalize visual features before a bounded projector, confining projected inputs to $O(R_{\mathrm{vocab}})$ and separating them from unrestricted continuous embedding endpoints.

\section{Exact Extraction for Finite-Precision MoEs}
\label{sec:extraction_theory}

\subsection{Problem Analysis}
\label{sec:problem_analysis}

Under the threat model in Section~\ref{sec:threat_model}, a black-box adversary controls only the initial input $X \in \R^d$ and observes final outputs, with no access to intermediate hidden states; consequently, it cannot directly observe the switching hyperplanes of deeper layers.
For any deep layer $\ell \ge 1$, let $b_\ell(X) \triangleq h^{(\ell+1/2)}(X) - X$ denote the sum of nonlinear outputs from all preceding self-attention and Sparse MoE sublayers before the layer-$\ell$ router.
This yields the following property:

\begin{corollary}
\label{cor:deep_curvature}
In input space $\R^d$, the layer-$\ell$ ($\ell \ge 1$) switching boundary between experts $i$ and $j$ satisfies
\begin{equation}
(w_i^{(\ell)} - w_j^{(\ell)})^\top \bigl(X + b_\ell(X)\bigr) = 0,
\label{eq:deep_boundary}
\end{equation}
with local normal at a boundary point $X$ given by
\begin{equation}
\bigl(w_i^{(\ell)} - w_j^{(\ell)}\bigr) + \nabla_X \Bigl[(w_i^{(\ell)} - w_j^{(\ell)})^\top b_\ell(X)\Bigr].
\label{eq:deep_normal}
\end{equation}
Because Pre-RMSNorm normalizes hidden states by their norm, the gradient norm of $b_\ell(X)$ with respect to $X$ scales with the ratio $\|b_\ell(X)\|_2 / \|X\|_2$.
Within the natural vocabulary norm range $\|X\|_2 \le R_{\mathrm{vocab}}$, the norm $\|b_\ell(X)\|_2$ of preceding layer outputs is non-negligible relative to (and can exceed) $\|X\|_2$, so the perturbation term $\nabla_X [(w_i^{(\ell)} - w_j^{(\ell)})^\top b_\ell(X)]$ varies substantially with $X$.
Hence, deep switching boundaries bend into nonlinear surfaces in input space, and their measured normals deviate from the true difference between the layer-$\ell$ router weight vectors of experts $i$ and $j$, namely $w_i^{(\ell)} - w_j^{(\ell)}$.
\end{corollary}

Another challenge arises from finite precision (such as FP32 or native BF16): multi-layer rounding noise combined with limited final-output access makes weak routing switches difficult to detect reliably.
At the same time, along any probe path the adversary observes only final outputs while crossing switching boundaries from all $L$ layers simultaneously, causing jumps from different layers to overlap without revealing layer grouping or order.
Furthermore, for any scalar $c_\ell > 0$, scaling $W^{(\ell)} \mapsto c_\ell W^{(\ell)}$ leaves every switching boundary $H_{ij}^{(\ell)}$ unchanged while altering the gate weights $\pi_i^{(\ell)}(c_\ell z^{(\ell)})$; boundary geometry alone therefore determines $W^{(\ell)}$ only up to direction and cannot recover its scale $c_\ell$.

This analysis yields four concrete questions addressed by our extraction method:
\begin{itemize}
\item \textbf{$Q_1$:} How can an input-only adversary remove upstream curvature from deep routing boundaries?
\item \textbf{$Q_2$:} How can it reliably detect routing switches and estimate boundary normals under finite-precision noise and limited outputs (including top-$K$ log-probabilities)?
\item \textbf{$Q_3$:} How can it separate mixed boundaries by layer and recover the true layer order?
\item \textbf{$Q_4$:} How can it recover each router's absolute scale $c_\ell$ without access to normalization gains?
\end{itemize}
Sections~\ref{sec:stage_q1}--\ref{sec:stage_q4} address Questions~$Q_1$--$Q_4$ in order, and Algorithm~\ref{alg:router_extraction} summarizes the resulting end-to-end extraction pipeline.

\subsection{Large-Norm Linearization \texorpdfstring{($Q_1$)}{(Q1)}}
\label{sec:stage_q1}

To overcome the curvature identified in Corollary~\ref{cor:deep_curvature}, the adversary queries continuous inputs on a sphere of large radius $\|X\|_2 = R \gg R_{\mathrm{vocab}}$.
Because every preceding self-attention and Sparse MoE sublayer applies Pre-RMSNorm before computing its output, the norm of $b_\ell(X)$ remains bounded independently of $R$.
This yields the following property:

\begin{corollary}
\label{cor:large_norm_linear}
On the sphere $\|X\|_2 = R$, the norm of $b_\ell(X)$ ($\ell \ge 1$) is bounded independently of $R$.
Away from switching boundaries of preceding layers, both the boundary offset and the gradient perturbation in~\eqref{eq:deep_boundary}--\eqref{eq:deep_normal} vanish as $O(R^{-1})$:
\begin{equation}
\begin{aligned}
\frac{1}{R}(w_i^{(\ell)} - w_j^{(\ell)})^\top \bigl(X + b_\ell(X)\bigr)
  &= (w_i^{(\ell)} - w_j^{(\ell)})^\top \frac{X}{R} \\
  &\quad + O(R^{-1}), \\
\nabla_X \Bigl[(w_i^{(\ell)} - w_j^{(\ell)})^\top b_\ell(X)\Bigr]
  &= O(R^{-1}).
\end{aligned}
\label{eq:large_norm_linear}
\end{equation}
Hence, as $R$ grows, every deep switching boundary straightens toward the linear hyperplane $(w_i^{(\ell)} - w_j^{(\ell)})^\top X = 0$ in input space, and its local normal converges in direction to $w_i^{(\ell)} - w_j^{(\ell)}$.
\end{corollary}

Accordingly, we conduct all subsequent probing on a large sphere $\|X\|_2 = R \gg R_{\mathrm{vocab}}$, reducing curved deep switching surfaces to directly measurable linear hyperplanes.

\subsection{Crossing Detection and Normal Estimation \texorpdfstring{($Q_2$)}{(Q2)}}
\label{sec:stage_q2}

\begin{figure*}[t]
\centering
\includegraphics{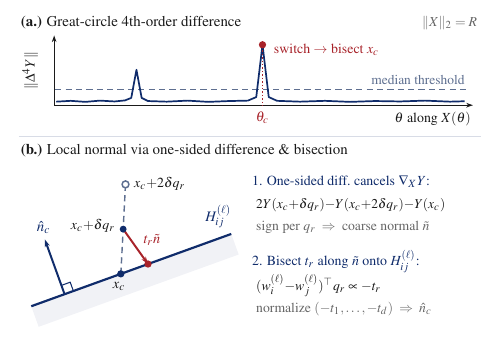}\hfill\includegraphics{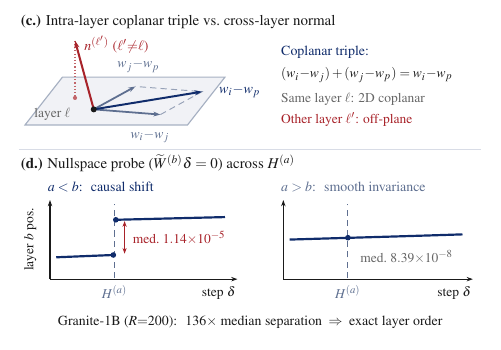}
\caption{Black-box router extraction geometry. (a)~Fourth-order crossing detection. (b)~One-sided difference and bisection for normal estimation. (c)~Layer separation via coplanar triples. (d)~Layer ordering via nullspace perturbation on Granite-1B.}
\label{fig:extraction_mechanism}
\end{figure*}

On the sphere $\|X\|_2 = R$, we sample $Y(X)$ at uniform angular steps along random great circles $X(\theta) = R(\cos\theta\,u + \sin\theta\,v)$ (with orthonormal $u, v \in \R^d$) and compute its fourth-order finite difference (Fig.~\ref{fig:extraction_mechanism}(a)): on smooth segments the difference norm remains near zero, whereas each routing switch produces a pronounced local maximum.
Taking the median difference norm along the circle as the background baseline, we flag local maxima exceeding a fixed multiple of this baseline as candidate crossings, and refine each candidate crossing by one-dimensional bisection along the circle to a boundary point $x_c$ ($\|x_c\|_2 = R$).

To estimate the boundary normal at $x_c$, observe that in a standard two-point difference $Y(x_c + \delta q_r) - Y(x_c)$, the first-order smooth term $\delta \nabla_X Y(x_c) q_r$ overwhelms the $O(R^{-1})$ routing jump.
We therefore choose a randomly rotated orthogonal unit basis $\{q_r\}_{r=1}^d$ and evaluate the one-sided difference across all $r \in \{1, \dots, d\}$ with a small step $\delta \ll R$ ($2d{+}1$ queries total):
\begin{equation}
2Y(x_c + \delta q_r) - Y(x_c + 2\delta q_r) - Y(x_c).
\label{eq:pass1_diff}
\end{equation}
By first-order Taylor expansion,~\eqref{eq:pass1_diff} cancels both the constant baseline $Y(x_c)$ and the linear term $\delta \nabla_X Y(x_c) q_r$ identically: it vanishes when $x_c + \delta q_r$ and $x_c + 2\delta q_r$ remain on the same side of the boundary, and retains the full routing jump when both cross to the opposite side.
This determines the sign of $(w_i^{(\ell)} - w_j^{(\ell)})^\top q_r$ for every coordinate, forming a coarse normal $\tilde{n}$.
Next, starting from each shifted point $x_c + \delta q_r$, we run one-dimensional bisection along $\tilde{n}$ to find the exact step $t_r$ back onto the switching boundary.
Because the straightened boundary satisfies $(w_i^{(\ell)} - w_j^{(\ell)})^\top (x_c + \delta q_r + t_r \tilde{n}) = 0$, the coordinates obey $(w_i^{(\ell)} - w_j^{(\ell)})^\top q_r \propto -t_r$; normalizing $(-t_1, \dots, -t_d)$ in the basis $\{q_r\}_{r=1}^d$ yields an accurate unit normal $\hat{n}_c$ (Fig.~\ref{fig:extraction_mechanism}(b)).

This procedure extends directly to restricted outputs: for a fixed logit subset $Y(X) \in \R^m$, subtracting the mean across its $m$ coordinates removes any shared baseline; for strictly top-$K$ log-probabilities ($K \ge 2$), subtracting the mean across the common top-$K$ tokens within each local difference cancels the softmax normalization constant identically, reducing them to mean-subtracted raw logits.

\subsection{Layer Separation and Ordering \texorpdfstring{($Q_3$)}{(Q3)}}
\label{sec:stage_q3}

After harvesting switching boundaries, the adversary holds an unordered pool $\mathcal{N}$ of unit normals mixed across all $L$ layers.
To separate boundaries by layer, observe that any three pairwise boundary normals sharing experts $i, j, p$ within the same layer $\ell$ satisfy the linear identity
\begin{equation}
(w_i^{(\ell)} - w_j^{(\ell)}) + (w_j^{(\ell)} - w_p^{(\ell)}) = w_i^{(\ell)} - w_p^{(\ell)},
\label{eq:coplanar_triple}
\end{equation}
and therefore lie in a common two-dimensional plane, whereas three generic normals from different layers are linearly independent in $\R^d$ (Fig.~\ref{fig:extraction_mechanism}(c)).
Retaining only pairs that participate in multiple coplanar triples eliminates spurious cross-layer coincidences and partitions $\mathcal{N}$ into $L$ layer-specific clusters.
Solving these consistent difference relations within each cluster assembles a candidate router matrix $\widetilde{W}^{(a)} \in \R^{E \times d}$ ($a \in \{1, \dots, L\}$, normalized to zero row mean since adding a common vector to all rows leaves top-$k$ selection and softmax weights unchanged), uniquely up to expert permutation, a positive scale $c_\ell > 0$, and a global sign $\pm \widetilde{W}^{(a)}$.
Moreover, every harvested boundary point $x_c$ lies on a rank-$k$ tie between its matched pair $(i, j)$: under the true sign $+\widetilde{W}^{(a)}$, exactly $k{-}1$ other experts score above the tie, whereas under $-\widetilde{W}^{(a)}$ the ranking reverses and $E{-}k{-}1$ experts score above it.
Whenever $E \neq 2k$, comparing the median count of higher-scoring experts across harvested crossings against $k{-}1$ versus $E{-}k{-}1$ uniquely determines the global sign with zero extra queries.

We next describe how to recover the true layer order $\{0, \dots, L{-}1\}$ without accessing intermediate hidden states.
Because each candidate router matrix $\widetilde{W}^{(a)} \in \R^{E \times d}$ has rank at most $E{-}1 \ll d$, perturbing $X$ along a vector $\boldsymbol{\delta}$ in its nullspace ($\widetilde{W}^{(a)} \boldsymbol{\delta} = 0$) leaves the linear input term $\widetilde{W}^{(a)} X$ in~\eqref{eq:deep_boundary} unchanged.
For any two distinct candidate layers $a$ and $b$, starting near an intersection of their switching boundaries, we apply a perturbation $\boldsymbol{\delta}$ in layer $b$'s nullspace ($\widetilde{W}^{(b)} \boldsymbol{\delta} = 0$) that crosses layer $a$'s boundary to trigger a routing switch in layer $a$, while measuring layer $b$'s boundary position along a direction in layer $a$'s nullspace.
By~\eqref{eq:deep_boundary}, because layer $b$'s input term $\widetilde{W}^{(b)} X$ is invariant to $\boldsymbol{\delta}$, layer $b$'s boundary position exhibits an abrupt shift across layer $a$'s switch if and only if layer $a$'s output enters the preceding-layer sum $b_b(X)$---that is, if and only if $a < b$; when $a > b$, layer $b$'s boundary position varies smoothly.
Testing this one-way influence across all pairs of candidate layers determines the complete precedence order among layers, assigning every candidate matrix to its true layer index $\ell \in \{0, \dots, L{-}1\}$ (Fig.~\ref{fig:extraction_mechanism}(d)).

\begin{algorithm}[t]
\caption{End-to-End Black-Box MoE Router Extraction}
\label{alg:router_extraction}
\begin{algorithmic}[1]
\REQUIRE Oracle $Y$, config $(L, d, E, k)$, radius $R \gg R_{\mathrm{vocab}}$
\ENSURE Recovered routers $\{\widehat{W}^{(\ell)}\}_{\ell=0}^{L-1}$
\item[] \textit{// Stage 1 ($Q_1$): Linearize deep boundaries}
\STATE $\mathcal{N} \leftarrow \emptyset$; sample random great circles on $\|X\|_2 = R$
\item[] \textit{// Stage 2 ($Q_2$): Detect crossings and estimate normals}
\FOR{each great circle}
    \STATE Detect crossings $x_c$ via 4th-order differences and bisection
    \STATE Estimate $\hat{n}_c$ via local differences and bisection; add $(x_c, \hat{n}_c)$ to $\mathcal{N}$
\ENDFOR
\item[] \textit{// Stage 3 ($Q_3$): Separate layers, fix signs, order depths}
\STATE Partition $\mathcal{N}$ into $L$ clusters via coplanar triples
\STATE Assemble candidate routers $\widetilde{W}^{(a)}$ ($a=1,\dots,L$); fix signs via rank-$k$ counts
\FOR{each ordered pair $(a, b)$}
    \STATE Cross layer $a$ with $\widetilde{W}^{(b)}\boldsymbol{\delta} = 0$; test whether layer $b$'s boundary shifts
\ENDFOR
\STATE Order layers by one-way shifts ($\widetilde{W}^{(a)} \mapsto \widetilde{W}^{(\ell)}$)
\item[] \textit{// Stage 4 ($Q_4$): Recover absolute router scale}
\FOR{$\ell = 0$ \TO $L{-}1$}
    \STATE Fit scale $\hat{c}_\ell$ from boundary jump amplitudes; set $\widehat{W}^{(\ell)} \leftarrow \hat{c}_\ell \widetilde{W}^{(\ell)}$
\ENDFOR
\RETURN $\{\widehat{W}^{(\ell)}\}_{\ell=0}^{L-1}$
\end{algorithmic}
\end{algorithm}

\subsection{Scale Calibration and End-to-End Algorithm \texorpdfstring{($Q_4$)}{(Q4)}}
\label{sec:stage_q4}

After layer ordering, each candidate matrix $\widetilde{W}^{(\ell)}$ differs from the true router $W^{(\ell)}$ only by an unknown positive scale $c_\ell > 0$.
Although switching boundaries depend solely on the signs of score differences, moving the input along a boundary changes the relative scores of the remaining experts, causing the gate weights $\pi_i^{(\ell)}(c_\ell \widetilde{W}^{(\ell)}\hat{x})$---and hence the amplitude of the routing jump in $Y(X)$---to vary nonlinearly with $c_\ell$.
Sparse MoEs normalize these gate weights in two standard ways: top-$k$ softmax (\emph{Mode~T}, $\pi_i^{(\ell)}(z) = e^{z_i}/\sum_{j \in \operatorname{Top}_k(z)} e^{z_j}$) and full-expert softmax before truncation (\emph{Mode~F}, $\pi_i^{(\ell)}(z) = e^{z_i}/\sum_{j=1}^E e^{z_j}$).
Under Mode~T, raising one active expert's unscaled score by $\Delta z > 0$ above a tied group of active experts scales the isolated switching jump by the exact ratio
\begin{equation}
\frac{k}{e^{c_\ell \Delta z} + k - 1}
\label{eq:mode_t_ratio}
\end{equation}
relative to a reference configuration where that expert is inactive, inverting directly for $c_\ell$.
Under Mode~F, all experts share the same softmax denominator at any fixed input, so this ratio equals $1$; instead, holding the tied pair fixed while smoothly varying a high-scoring expert along the boundary shifts the log-amplitude of the jump as $-\ln \sum_{r=1}^E e^{c_\ell (\tilde{z}_r - \tilde{z}_i)}$ (where $\tilde{z} = \widetilde{W}^{(\ell)}\hat{x}$), which uniquely identifies $c_\ell$ via a one-dimensional fit after subtracting a low-degree polynomial trend.
Finally, because direct amplitude estimation in $m$-dimensional output space accumulates noise across all $m$ coordinates, we project each jump vector onto a unit jump direction estimated from an independent query (an instrumental variable), reducing noise from $m$ dimensions to $1$ and yielding the calibrated router $\widehat{W}^{(\ell)} = \hat{c}_\ell \widetilde{W}^{(\ell)}$ without accessing normalization gains.

\section{Extraction Boundaries and Low-Precision Adaptation}
\label{sec:extraction_boundaries}

Algorithm~\ref{alg:router_extraction} in Section~\ref{sec:extraction_theory} shows that probing on a large sphere $\|X\|_2 = R \gg R_{\mathrm{vocab}}$ straightens deep switching boundaries and recovers all hidden routers from limited final outputs.
In practice, however, its reach is governed by two fundamental constraints: the finite numerical precision of inference and whether the interface permits continuous inputs.
This section first formalizes the finite-precision extraction boundary (Section~\ref{sec:precision_laws}), then derives low-precision enhancements tailored to that boundary (Section~\ref{sec:low_prec_adapt}), and finally establishes the input-interface boundary separating discrete text from continuous probing (Section~\ref{sec:discrete_vs_continuous}).

\subsection{Theoretical Precision Boundaries}
\label{sec:precision_laws}

Corollary~\ref{cor:large_norm_linear} assumes exact arithmetic, under which the probe radius $R$ can grow arbitrarily large to eliminate deep boundary curvature.
Under real finite-precision inference (such as FP32, native BF16, or quantized formats), numerical error enters through two distinct mechanisms: \emph{static quantization} of stored weights ($W \mapsto W^{(q)}$ with weight error $\epsilon_w$) before inference, and \emph{dynamic rounding} of activations, residual accumulations, and final logits during inference (with relative precisions $\epsilon_a, \epsilon_{\mathrm{res}}, \epsilon_{\mathrm{lm}}$).
The following proposition separates these two effects (proof in Appendix~\ref{app:propositions}, Proposition~\ref{prop:app_quant}):

\begin{proposition}
\label{prop:quant}
Under static weight quantization $W \mapsto W^{(q)}$ and dynamic runtime precisions $(\epsilon_a, \epsilon_{\mathrm{res}}, \epsilon_{\mathrm{lm}})$:
\begin{enumerate}
\item For any pair of quantized router rows with $w_i^{(q)} \neq w_j^{(q)}$ and a nonzero routing jump, the switching boundary remains an exact linear hyperplane of $W^{(q)}$ shifted in angle by at most $O(\epsilon_w / \|w_i - w_j\|_2)$; consequently, detection and normal-recovery accuracy depend solely on $(\epsilon_a, \epsilon_{\mathrm{res}}, \epsilon_{\mathrm{lm}})$.
\item Because column $j$ of the quantized router weights $q_{ij}$ is multiplied by an unknown continuous Pre-RMSNorm gain $\gamma_j > 0$, the effective coordinate ratios $(\gamma_j / \gamma_{j'})(q_{ij} / q_{ij'})$ remain continuous, preventing direct recovery of $q_{ij}$ by rounding to the quantization grid~\cite{ma2026gemma,ayma2026quantized}.
\item Symmetric $b_a$-bit activation quantization on $d$-dimensional Gaussian hidden states injects dynamic error $\epsilon_{\mathrm{dyn}}(d) = (1 + o_p(1))\sqrt{2\ln d}/(2^{b_a - 1} - 1)$.
\end{enumerate}
\end{proposition}

By Proposition~\ref{prop:quant}, the dynamic precisions $(\epsilon_a, \epsilon_{\mathrm{res}}, \epsilon_{\mathrm{lm}})$ directly determine whether Algorithm~\ref{alg:router_extraction} admits a feasible probe radius at each layer.
Let $J_\ell$ denote the output change norm induced by a single routing switch in layer $\ell$, $r_{\mathrm{eff}} \ge 1$ the effective output rank, and $R_{\mathrm{ovf}}$ the format overflow ceiling.
The following proposition characterizes the finite-precision extraction boundary across the feasible radius range, floating-point exponent boundaries, and single-crossing angular resolution (exact constants and full proof in Appendix~\ref{app:propositions}, Proposition~\ref{prop:app_window}):

\begin{proposition}
\label{prop:window}
Under dynamic runtime precisions $(\epsilon_a, \epsilon_{\mathrm{res}}, \epsilon_{\mathrm{lm}})$:
\begin{enumerate}
\item To maintain bounded normal error and bounded signal-to-noise ratio, the feasible probe radius $R$ at layer $\ell$ must exceed a depth-dependent curvature lower bound while satisfying the upper bound
\begin{equation}
R \le \min\!\left(\Theta\!\left(\frac{\sqrt{r_{\mathrm{eff}}}\, J_\ell}{\sqrt{L\,\epsilon_{\mathrm{res}}^2 + \epsilon_{\mathrm{lm}}^2}}\right),\; R_{\mathrm{ovf}}\right),
\label{eq:f4_window}
\end{equation}
and whenever $R > 2J_\ell / \epsilon_{\mathrm{res}}$, the output change is rounded to zero during residual addition.
\item Under unbiased rounding, two adjacent floating-point values separated by 1-ULP collapse to $0$ or widen to 2-ULP with probability $1/2$ each when crossing a power-of-two exponent boundary.
\item For i.i.d.\ Gaussian router rows ($1 \le k \le E/2$), the expected number of single-layer crossings along a great circle scales as $\Theta(k\sqrt{\ln(E/k)})$, imposing an angular resolution floor of $\min\bigl(\tfrac{\pi}{2},\, \Theta(\epsilon_a L k \sqrt{\ln(E/k)})\bigr)$ on single-crossing bisection.
\end{enumerate}
\end{proposition}

\begin{figure}[t]
\centering
\includegraphics{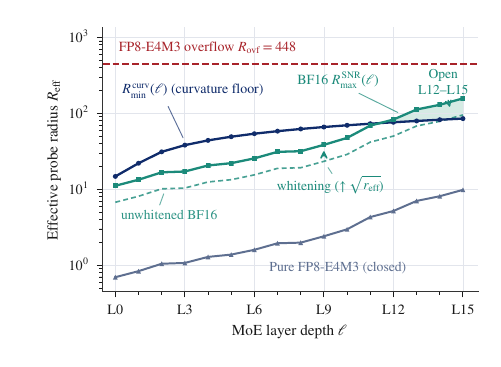}
\caption{Feasible effective probe-radius range $R_{\mathrm{eff}} = m_{\mathrm{emb}} R$ across 16 MoE layers under Proposition~\ref{prop:window}, with a nonempty BF16 range at L12--L15 after whitening.}
\label{fig:radius_window}
\end{figure}

As illustrated in Fig.~\ref{fig:radius_window}, Proposition~\ref{prop:window} accounts for the sharp differences in extraction depth across numerical formats: in FP32, tiny $\epsilon_{\mathrm{res}}$ and non-binding $R_{\mathrm{ovf}}$ leave a wide feasible range of probe radii across all layers; in native BF16, larger $\epsilon_{\mathrm{res}}$ causes smaller shallow-layer changes $J_\ell$ to be rounded to zero once $R > 2J_\ell/\epsilon_{\mathrm{res}}$, leaving a narrow feasible range only in deeper layers with larger $J_\ell$; and in pure FP8, tight overflow limits $R_{\mathrm{ovf}}$ and large $\epsilon_a$ simultaneously restrict the feasible radius range and inflate the angular error of single-crossing bisection.
Crucially, the upper bound on $R$ scales with $\sqrt{r_{\mathrm{eff}}}$, directly motivating our low-precision enhancements in Section~\ref{sec:low_prec_adapt}.

\subsection{Low-Precision Extraction Enhancements}
\label{sec:low_prec_adapt}

Under coarser precision such as native BF16, although deeper layers still satisfy the feasible radius condition of Proposition~\ref{prop:window}, residual rounding errors from all layers pass through the output layer into $Y(X) \in \R^m$ and exhibit strong correlation across output coordinates.
Under the standard Euclidean norm, this cross-coordinate correlation lowers the effective output rank $r_{\mathrm{eff}}$ in Proposition~\ref{prop:window}, making weak deep-layer routing switches difficult to separate from rounding noise.
To address this without extra model queries, we estimate the background noise covariance matrix $\Sigma_{\mathrm{bg}}$ from the non-crossing samples already collected along each great circle in Section~\ref{sec:stage_q2}, and apply the whitening transform $\Sigma_{\mathrm{bg}}^{-1/2}$ to each fourth-order difference vector before taking its norm.
This transform removes cross-coordinate noise correlation while leaving all switching boundaries unchanged, increasing $r_{\mathrm{eff}}$ and improving the signal-to-noise ratio of deep-layer switches.

Even after whitening, low-precision rounding fluctuations can still produce false candidate crossings whose normals would contaminate the pool $\mathcal{N}$ prior to layer separation in Section~\ref{sec:stage_q3}.
To remove such false detections without extra queries, observe that at a genuine switching boundary $x_c$, every basis direction $q_r$ crossing the boundary in~\eqref{eq:pass1_diff} yields the same output jump vector up to small rounding noise, whereas at a rounding-induced false crossing the difference vectors across distinct directions lack a common direction.
Accordingly, we partition the $d$ basis indices into two disjoint halves, average the difference vectors~\eqref{eq:pass1_diff} over the crossing directions within each half, and retain the candidate crossing and its normal estimate only if the cosine similarity between the two half-averaged vectors exceeds a fixed threshold.
This consistency check requires zero additional queries and effectively filters out rounding-induced false detections before layer clustering.

\subsection{Input-Interface Boundaries}
\label{sec:discrete_vs_continuous}

Both Algorithm~\ref{alg:router_extraction} in Section~\ref{sec:extraction_theory} and the feasible radius condition in Section~\ref{sec:precision_laws} rely on continuous embedding inputs $X \in \R^d$.
A natural question is whether an adversary restricted to discrete tokens can still extract Sparse MoE routers by varying text prefixes.
Prior work shows that prefix variation succeeds on small float64 dense decoders~\cite{chen2026discrete}, whereas empirical tests on MoEs find that discrete inputs fail to recover routing boundaries~\cite{ma2026gemma}.
Three constraints explain this divide.
First, discrete prompts ending in a query token $q$ confine the output of the first self-attention sublayer to a bounded convex region $\mathcal{R}_0(q)$, allowing a repeated prefix of length $n$ to shift the state only in steps of size $O(1/n)$.
Second, in a multi-layer Sparse MoE, distinct query tokens typically activate different subsets of experts, preventing linear equations from being combined across queries.
Third, under finite precision (especially BF16), the tiny shifts produced by long prefixes are rounded to zero.
The following proposition formalizes these three regimes (proof in Appendix~\ref{app:propositions}, Proposition~\ref{prop:app_discrete}):

\begin{proposition}
\label{prop:discrete}
Consider an adversary restricted to discrete tokens querying an $L$-layer Top-$k$ Sparse MoE with $E$ experts, hidden dimension $d$, attention-head variation bound $\Gamma_{\mathrm{head}} \ge 1$, and activation precision $\epsilon_a$:
\begin{enumerate}
\item If $L = 1$, $\epsilon_a \ll 1/n$, and the embedding matrix $E_{\mathrm{tok}}$ and first self-attention sublayer $A_0$ are known up to an orthogonal frame, achieving angular error $\varepsilon$ requires prefix length $n = \Omega(\Gamma_{\mathrm{head}}/\varepsilon)$ (up to conditioning factors) and $\Omega(d^2 \Gamma_{\mathrm{head}}^2 \varepsilon^{-2})$ attention FLOPs, compared with $O(d^2 \log(1/\varepsilon))$ for continuous single-token inputs.
\item Under independent routing across layers and queries with layer-$\ell$ marginal $p_\ell$, two distinct query tokens activate the same $L$-layer sequence of expert sets with probability $\prod_{\ell=0}^{L-1} \sum_S p_\ell(S)^2$ ($\binom{E}{k}^{-L}$ under uniform routing), preventing linear equations from being combined across queries while keeping $\|h^{(1/2)}\|_2 = O(R_{\mathrm{vocab}})$.
\item Whenever $\epsilon_a L k \sqrt{\ln(E/k)}\,\Gamma_{\mathrm{head}} = \Omega(1)$, no prefix length can simultaneously avoid multi-layer routing collisions and finite-precision rounding to zero.
\end{enumerate}
\end{proposition}

For typical deep Sparse MoEs ($L \ge 16$, $E \ge 32$), the uniform probability that two queries activate the same sequence of expert sets drops below $10^{-150}$, and under native BF16 $\epsilon_a L k \sqrt{\ln(E/k)}\,\Gamma_{\mathrm{head}} > 1$; text-only chat APIs are therefore protected in theory against prefix-based deep router extraction.
In addition, single-expert weight reconstruction under direct access to the first MoE sublayer (together with the $2d_{\mathrm{ff}} < d$ width condition for extracting experts from final outputs) and extensions to shared-expert and bias-routed architectures are provided in Appendix~\ref{app:attack_extensions}.

\section{Attack Evaluation}
\label{sec:attack_eval}

\subsection{Experimental Setup}
\label{sec:setup}

\noindent\textbf{Target Models and Evaluation Corpus.}
We evaluate two unmodified open-source Sparse MoE models: \emph{Granite-1B} (IBM Granite-3.0-1B-A400M base: $L{=}24$, $E{=}32$, $k{=}8$, $d{=}1024$, $d_{\mathrm{ff}}{=}512$, $V{=}49{,}152$, top-$k$ softmax Mode~T routing, embedding multiplier $12.0$, residual multiplier $0.22$), executed in FP32; and \emph{OLMoE-1B-7B} (AllenAI OLMoE-1B-7B-0924: $L{=}16$, $E{=}64$, $k{=}8$, $d{=}2048$, $d_{\mathrm{ff}}{=}1024$, $V{=}50{,}304$, full-softmax Mode~F routing, unit embedding and residual multipliers), executed in native BF16.
All GPU inference disables TF32 to preserve exact FP32 and BF16 arithmetic.
To measure language-modeling fidelity after replacing victim routers with recovered ones, we evaluate on a held-out multi-domain text corpus segmented into 14 chunks of length 256 on Granite-1B (\GraniteEvalTok{} evaluated tokens) and 12 chunks on OLMoE-1B-7B (\OlmoeEvalTok{} evaluated tokens).

\noindent\textbf{Evaluation Protocol and Core Metrics.}
Throughout extraction, the attack accesses zero ground-truth weights, normalization gains, or intermediate hidden states.
Because jointly reordering a layer's $E$ experts and corresponding router rows leaves the model output unchanged, black-box extraction recovers the $E$ router rows in an arbitrary order.
When substituting these routers back into the frozen victim model for offline evaluation, the evaluator computes the layer-$\ell$ expert permutation $\sigma_\ell$ via the Hungarian algorithm solely to maximize the sum of unit-row cosine similarities, leaving all recovered directions, scales $\hat{c}_\ell$, and layer assignments untouched.
We evaluate extraction using four core metrics:
\begin{itemize}
\item \textbf{Weight Cosine Similarity:} Average directional accuracy between the aligned recovered rows $\hat{w}_{\sigma_\ell(i)}^{(\ell)}$ and true rows $w_i^{(\ell)}$ at layer $\ell$,
\begin{equation*}
\mathrm{Cos}_\ell = \frac{1}{E}\sum_{i=1}^{E} \frac{\langle \hat{w}_{\sigma_\ell(i)}^{(\ell)},\, w_i^{(\ell)} \rangle}{\|\hat{w}_{\sigma_\ell(i)}^{(\ell)}\|_2\,\|w_i^{(\ell)}\|_2}.
\end{equation*}
\item \textbf{Next-Token Top-1 Agreement:} Fraction of evaluation tokens where the replaced model predicts the same top-1 next token as the victim.
\item \textbf{Mean KL Divergence:} Average KL divergence from the victim next-token distribution $p_t$ to the replaced distribution $\hat{p}_t$ over $t \in \{1,\dots,N\}$,
\begin{equation*}
\overline{\KL} = \frac{1}{N}\sum_{t=1}^{N} \KL(p_t \,\|\, \hat{p}_t).
\end{equation*}
\item \textbf{Query Cost:} Total black-box queries and corresponding GPU wall-clock time.
\end{itemize}

\subsection{Router Extraction Results}
\label{sec:eval_rq1}

\begin{figure*}[t]
\centering
\includegraphics{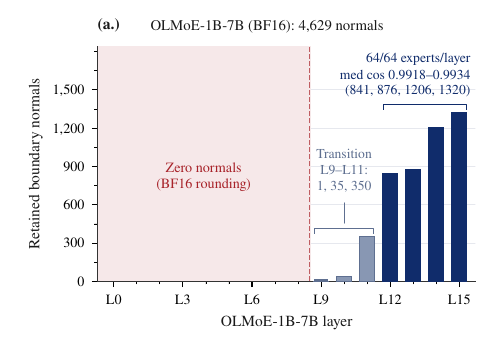}\hfill\includegraphics{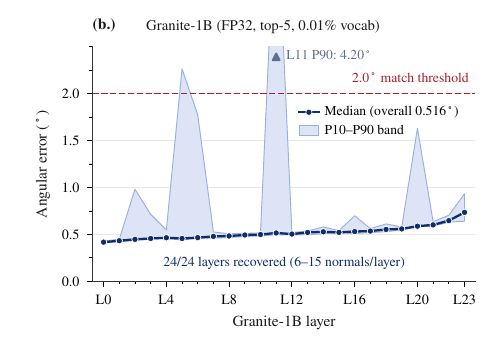}
\caption{Per-layer extraction on production MoEs. (a)~Native-BF16 OLMoE-1B-7B boundary normals across 16 layers. (b)~FP32 Granite-1B angular error across 24 layers using top-5 log-probabilities.}
\label{fig:silicon_profiles}
\end{figure*}

Following the two output interfaces in Section~\ref{sec:threat_model}, we evaluate black-box router extraction under partial output scores and under strict top-5 token log-probabilities.

\noindent\textbf{Partial Output Scores: FP32 Granite-1B.}
On FP32 Granite-1B, observing only $m{=}256$ final output scores across 43 great circles on a single A100 GPU suffices to recover all 24 router layers spanning 768 experts, with a worst-layer weight cosine similarity of \GraniteMinLayerCos{}.
All 24 layer depths are recovered in exact order, with a median relative scale error of \GraniteMedChatErr{} and a maximum of \GraniteMaxChatErr{}.
Table~\ref{tab:rq1_routers} summarizes weight cosine similarity, end-to-end replacement fidelity, and query cost: simultaneously replacing all 24 routers closely matches the unmodified victim, reducing mean KL divergence by $\GraniteUncalKLRatio{}\times$ relative to the uncalibrated control and by $\GraniteRandKLRatio{}\times$ relative to random routers, confirming that Stage~4 scale calibration is essential for deep-layer fidelity.

\begin{table}[t]
\centering
\caption{Router extraction accuracy, end-to-end replacement fidelity, and query cost on Granite-1B and OLMoE-1B-7B.}
\label{tab:rq1_routers}
\scriptsize
\setlength{\tabcolsep}{0pt}
\begin{tabular*}{\columnwidth}{@{\extracolsep{\fill}}lcrcc@{}}
\toprule
Setting & Cos. & Top-1 & Mean KL & Queries \\
\midrule
\multicolumn{5}{@{}l@{}}{\textbf{Granite-1B}\enspace\textit{FP32, 24 layers, 32 experts/layer, 4.46h A100}} \\
\addlinespace[1.5pt]
L0--L23, random & --- & \GraniteRandTopOne{} & $\GraniteRandKL{}$ & --- \\
L0--L23, uncalibrated & \GraniteMeanCos{} & \GraniteUncalTopOne{} & $\GraniteUncalKL{}$ & --- \\
\textbf{L0--L23 (ours)}$^\dagger$ & \textbf{\GraniteMeanCos{}} & \textbf{\GraniteLallTopOne{}} & $\mathbf{\GraniteLallKL{}}$ & \textbf{172.22M} \\
\midrule
\multicolumn{5}{@{}l@{}}{\textbf{OLMoE-1B-7B}\enspace\textit{BF16, 16 layers, 64 experts/layer, \OlmoeTotalWallH{}h RTX~3090}} \\
\addlinespace[1.5pt]
L12--L15, random & --- & \OlmoeBlindRandTopOne{} & $\OlmoeBlindRandKL{}$ & --- \\
L12--L15, uncalibrated & 0.992--0.993 & \OlmoeBlindUncalTopOne{} & $\OlmoeBlindUncalKL{}$ & --- \\
\textbf{L12--L15, recovered}$^\dagger$ & \textbf{0.992--0.993} & \textbf{\OlmoeBlindFourTopOne{}} & $\mathbf{\OlmoeBlindFourKL{}}$ & \textbf{\OlmoeTotalQ{}} \\
L12--L15, true order & 0.992--0.993 & \OlmoeExactFourTopOne{} & $\OlmoeExactFourKL{}$ & \OlmoeTotalQ{} \\
\bottomrule
\end{tabular*}\par\vspace{3pt}
\noindent\parbox{\columnwidth}{\tiny Bold marks primary attacks; unmodified models reach $100\%$ Top-1 and $0$ KL. Cos.\ is the 24-layer mean on Granite-1B and the L12--L15 per-layer median range on OLMoE-1B-7B; `---' omits non-applicable entries. $^\dagger$95\% Wilson CIs: $[\GraniteTopOneCiLo{}, \GraniteTopOneCiHi{}]$ on Granite-1B and $[\OlmoeBlindTopOneCiLo{}, \OlmoeBlindTopOneCiHi{}]$ on OLMoE-1B-7B.}
\end{table}

\noindent\textbf{Partial Output Scores: Native-BF16 OLMoE-1B-7B.}
On native-BF16 OLMoE-1B-7B, we observe $m{=}4096$ final output scores across 117 great circles on a single RTX~3090 GPU and apply the whitening and consistency filtering from Section~\ref{sec:low_prec_adapt}, retaining $\OlmoeKeptNormals{}$ candidate normals.
While shallow layers L0 through L8 fall below the BF16 residual-rounding threshold of Proposition~\ref{prop:window}, Stage~3 clustering recovers all 64 experts in each of the four deepest layers L12 through L15 (Fig.~\ref{fig:silicon_profiles}(a)).
All four layers' global signs are recovered without extra queries, and relative scale errors lie between $1.41\%$ and $16.00\%$.
Because BF16 rounding noise weakens inter-layer directional asymmetry, Stage~3 layer ordering places two of the four layers in their exact depths and swaps the remaining two.
As shown in Table~\ref{tab:rq1_routers}, this recovered-order primary result still substantially outperforms both uncalibrated and random controls, while correcting the swapped pair in the true-order row lowers mean KL divergence by $\OlmoeBlindOverExactKLRatio{}\times$, isolating layer-ordering error as the primary remaining source of output discrepancy in native BF16.

\noindent\textbf{Top-5 Log-Probabilities: FP32 Granite-1B.}
When the output interface returns only the top-5 token log-probabilities, which account for $0.01\%$ of the Granite-1B vocabulary, the centered differences in Section~\ref{sec:stage_q2} continue to isolate routing boundaries across all 24 layers.
On FP32 Granite-1B, we verify boundary extraction along a single great circle on a single A100 GPU using $4.17\text{M}$ queries and $399.7\text{s}$, recovering \TopFiveKept{} candidate normals spanning all 24 layers.
Of these normals, \TopFiveCleanTwoPct{} lie within $2^\circ$ of a true router row difference, and the median angular error among matched normals within $5^\circ$ is $\TopFiveInlierMed{}$ (Fig.~\ref{fig:silicon_profiles}(b)).
This single-circle yield reaches $92\%$ of that achieved with 256 raw output scores, demonstrating that restricting outputs to top-5 log-probabilities does not prevent accurate deep-boundary recovery.

\subsection{Depth Stability and Boundary Validation}
\label{sec:eval_boundaries}

\begin{figure*}[t]
\centering
\includegraphics{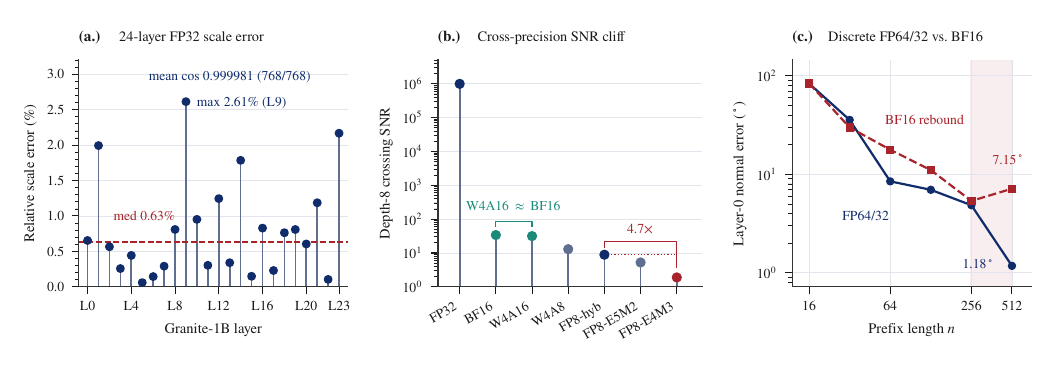}
\caption{Empirical boundary validation. (a)~Granite-1B 24-layer scale calibration error. (b)~Depth-8 crossing signal-to-noise ratio across seven formats. (c)~Layer-0 normal error under discrete token inputs.}
\label{fig:extraction_precision}
\end{figure*}

Using Fig.~\ref{fig:extraction_precision}, we first inspect depth-wise extraction stability on FP32 Granite-1B and then run controlled experiments on synthetic Pre-RMSNorm Sparse MoE models whose numerical format and input interface can be varied independently to validate the theoretical boundaries of Section~\ref{sec:extraction_boundaries}.

\noindent\textbf{Depth Stability.}
Fig.~\ref{fig:extraction_precision}(a) breaks down the relative scale calibration error layer by layer across all 24 recovered layers of FP32 Granite-1B from Section~\ref{sec:eval_rq1}.
From Layer~0 through Layer~23, the error remains flat with no monotonic drift or depth-wise accumulation: 18 of the 24 layers stay below $1\%$, the highest peak occurs in the middle at Layer~9 rather than at the deepest layers, and Layer~22 still attains $0.11\%$ error.
This confirms that under FP32 arithmetic, large-norm linearization and Stage~4 scale calibration prevent earlier-layer errors from compounding with depth.

\noindent\textbf{Numerical Precision.}
We construct a synthetic Sparse MoE with width $d{=}64$, $E{=}16$, $k{=}4$, vocabulary size $V{=}256$, and residual multiplier $0.5$, disabling self-attention to isolate numerical effects, and evaluate the same weights across seven formats: FP32, BF16, 4-bit weights with BF16 activations denoted W4A16, 4-bit weights with 8-bit activations denoted W4A8, hybrid FP8-E4M3 with BF16 residual additions denoted FP8-hyb, pure FP8-E5M2, and pure FP8-E4M3.
At depth $L{=}8$ and input radius $R{=}10$, we locate an isolated final-layer crossing where no earlier layer switches and measure the signal-to-noise ratio as the reference jump norm divided by the dynamic rounding standard deviation along a switch-free arc, shown in Fig.~\ref{fig:extraction_precision}(b); we also run bisection normal recovery at depth $L{=}1$ and radius $R{=}8$ to measure single-layer angular error.
In Fig.~\ref{fig:extraction_precision}(b), FP32 exceeds BF16 by more than four orders of magnitude, matching the contrast between full-depth extraction and deep-layer cutoff in Section~\ref{sec:eval_rq1}.
Among quantized formats, W4A16 nearly matches native BF16 with the identical single-layer normal error of $\ThmFfourPassTwoWFourASixteen{}$, whereas W4A8 cuts the signal-to-noise ratio by more than half and raises the error to $\ThmFfourPassTwoWFourAEight{}$, confirming Proposition~\ref{prop:quant}.
Across FP8 formats, hybrid FP8-E4M3 yields a $4.7\times$ signal-to-noise gain over pure FP8-E4M3, confirming the dominant role of residual-addition precision $\epsilon_{\mathrm{res}}$ in Proposition~\ref{prop:window}.

\noindent\textbf{Input Interface.}
To validate Proposition~\ref{prop:discrete}, we restrict inputs to discrete token IDs and construct length-$n$ prompts of the form $[a^{n-1-r}, b^r, q]$ ending in a fixed query token $q$, replacing prefix tokens from $a$ to $b$ one step at a time to induce routing switches.
The first setup uses a single-layer Sparse MoE with rotary position embeddings, $d{=}32$, $E{=}8$, $k{=}2$, four attention heads, and $V{=}256$, sweeping $n \in \{16, 32, 64, 128, 256, 512\}$ to recover the Layer-0 boundary normal in FP64, FP32, and BF16.
As shown in Fig.~\ref{fig:extraction_precision}(c), lengthening $n$ in FP64 and FP32 steadily shrinks the per-edit state perturbation and monotonically lowers the Layer-0 normal error, whereas in BF16 the error rebounds at $n{=}512$.
The second setup extends to a 16-layer model with rotary position embeddings, $d{=}64$, $E{=}32$, $k{=}8$, four attention heads, $V{=}256$, and residual multiplier $0.22$, sampling 20 random token triples across $n \in \{8, 16, 32, 64, 128, 256\}$.
At $n \le 16$, a single prefix edit switches an average of $6.85$ to $12.0$ layers simultaneously with zero isolated single-layer crossings, whereas by $n{=}256$ in BF16, $33.4\%$ of Layer-0 hidden-state coordinate differences are rounded to zero.
Together, these results confirm the discrete-input limits of Proposition~\ref{prop:discrete} and establish continuous large-norm inputs as a necessary condition for deep exact extraction.

\section{Defenses: Limits, Input-Norm Hardening, and Evaluation}
\label{sec:defense_theory}

\subsection{Limits of Post-Hoc Routing Defenses}
\label{sec:two_channel}
\label{sec:universal_crb}

To mitigate the discrete top-$k$ switching leakage demonstrated in Sections~\ref{sec:extraction_theory} through~\ref{sec:attack_eval} without retraining, two post-hoc strategies are natural candidates: adapting smooth or differentiable top-$k$ routing to remove step discontinuities, as in SmoothSMoE and SoftMoE~\cite{huu2026smoothsmoe,zasada2026softmoe}, or perturbing or masking router scores, boundary geometry, or final outputs, as in noisy top-$k$ gating, output-perturbation defenses, and normal-jet masking~\cite{shazeer2017outrageously,tang2024modelguard,li2026normaljet}.
Related approaches address different settings: elastic exposure smoothing operates during training rather than inference~\cite{chai2026elastic}, while routing-aware randomized smoothing targets adversarial robustness certification rather than weight extraction~\cite{wang2026certmoe}.
Yet, as recent adaptive breaks of extraction defenses and smooth-FFN curvature attacks highlight~\cite{wu2026simbreak,hasan2026curvature}, evaluating smooth routing against an adaptive adversary reveals a structural weakness: although it removes the abrupt jump targeted by non-adaptive finite differences, it still leaks router weights through two gradient sources.
Within the smoothing region of width $\tau > 0$, the smoothed selection weights vary with expert score differences at slope $O(1/\tau)$; even strictly outside this region, the underlying softmax weights $\pi_i^{(\ell)}$ remain smooth functions of the router scores $z^{(\ell)}$, emitting a nonzero input derivative that does not vanish as $\tau$ grows.
Consequently, enlarging $\tau$ cannot eliminate adaptive gradient leakage, while dynamically activating extra experts near the selection boundary substantially slows GPU inference.
This raises a central question: while keeping pretrained expert weights fixed, can a more sophisticated post-hoc routing rule substantially reduce the boundary information leaked to an adaptive adversary under a fixed output-distortion budget and surpass the security limit of simple router noise?

The following theorem shows that the answer is negative.
Consider any post-hoc routing mechanism that leaves pretrained expert weights unchanged and remains symmetric across the switching boundary.
The more sensitively its modified routing distribution varies with the expert score gap, the more information each query reveals about the boundary location; in statistical estimation theory, the peak of this sensitivity is quantified by the maximum Fisher information $I_{\mathrm{route}}$.
Letting $\mathcal{E}$ denote the expected squared MoE output distortion introduced by the defense, we establish the following universal limit, whose exact finite-interval form, explicit constants, and full proof appear in Appendix~\ref{app:core_theorems}, Theorem~\ref{thm:app_crb}.

\begin{theorem}
\label{thm:crb}
There exists a positive constant $C_0 > 0$, determined solely by the unmodified model's boundary density and expert-swap jump energy, such that for every symmetric post-hoc routing mechanism:
\begin{enumerate}
\item In the small-distortion regime, the output distortion and maximum Fisher information obey the universal lower bound
\begin{equation}
\mathcal{E} \ge \frac{C_0}{4\sqrt{I_{\mathrm{route}}}}\bigl(1 - o(1)\bigr).
\label{eq:f1_crb_local}
\end{equation}
\item Under an expected next-token KL budget $\delta_{\KL}$, any adaptive query lower bound derived from Fisher information via the van Trees inequality to certify normal recovery error $\varepsilon$ satisfies
\begin{equation}
Q_{\mathrm{cert}}(\varepsilon;\, \delta_{\KL}) = O\!\left(\frac{d^2\, \delta_{\KL}^2}{\varepsilon^2}\right),
\label{eq:f1_ceiling}
\end{equation}
where the hidden constant depends only on the unmodified model's boundary properties, output KL curvature, and readout information retention.
\end{enumerate}
\end{theorem}

\begin{figure}[t]
\centering
\includegraphics{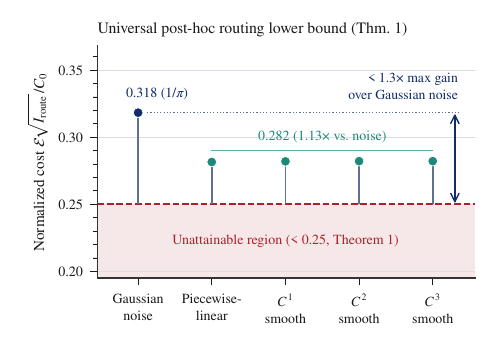}
\caption{Normalized distortion--Fisher product $\mathcal{E}\sqrt{I_{\mathrm{route}}}/C_0$ of post-hoc routing defenses versus the universal $1/4$ lower bound in Theorem~\ref{thm:crb}.}
\label{fig:crb_wall}
\end{figure}

Theorem~\ref{thm:crb} establishes two fundamental limits on post-hoc routing defenses.
First, the constant $1/4$ in~\eqref{eq:f1_crb_local} is universal across all post-hoc routing mechanisms, whereas simple independent Gaussian router noise already achieves $C_0 / (\pi\sqrt{I_{\mathrm{route}}})$; thus, even arbitrarily sophisticated smoothing or randomized combinations have less than a $1.3\times$ distortion advantage at matched Fisher information and cannot surpass simple noise by an order of magnitude (Fig.~\ref{fig:crb_wall}).
Second, the certifiable adaptive query ceiling in~\eqref{eq:f1_ceiling} scales quadratically with the allowed KL budget $\delta_{\KL}$, so preserving language-modeling fidelity strictly caps the adaptive security attainable by modifying routers alone, while smooth routing simultaneously incurs dynamic-dispatch GPU latency.
Although~\eqref{eq:f1_ceiling} bounds Fisher-information extraction certificates rather than functional distillation, it directly motivates blocking the attack at the model input instead.

\begin{table*}[t]
\centering
\caption{Full-model defense comparison on Granite-1B and OLMoE-1B-7B. Bold marks our method.}
\label{tab:rq4_defenses}
\scriptsize
\setlength{\tabcolsep}{0pt}
\begin{tabular*}{\textwidth}{@{\extracolsep{\fill}}lcrrccrrc@{}}
\toprule
& \multicolumn{4}{c}{\textbf{Granite-1B}, \textit{FP32}} & \multicolumn{4}{c}{\textbf{OLMoE-1B-7B}, \textit{BF16}} \\
\cmidrule(lr){2-5} \cmidrule(lr){6-9}
Defense & Mean KL & Top-1 & Latency & Normals & Mean KL & Top-1 & Latency & Normals \\
\midrule
Undefended & $0.00$ & $100.00\%$ & \DefGBaseLatOv{} & \DefGBasePoneClean{} & $0.00$ & $100.00\%$ & \DefOBaseLatOv{} & \DefOBasePoneCleanNineFive{} \\
\midrule
SmoothSMoE~\cite{huu2026smoothsmoe}, $\tau{=}0.10$ & $\DefGSmoothSMoEKL{}$ & \DefGSmoothSMoETopOne{} & \DefGSmoothSMoELatOv{} & \DefGSmoothSMoEPoneClean{} & $\DefOSmoothSMoEKL{}$ & \DefOSmoothSMoETopOne{} & \DefOSmoothSMoELatOv{} & \DefOSmoothSMoEPoneCleanNineFive{} \\
SoftMoE~\cite{zasada2026softmoe} Laplace, $\tau{=}0.05$ & $\DefGSoftLapKL{}$ & \DefGSoftLapTopOne{} & \DefGSoftLapLatOv{} & \DefGSoftLapPoneClean{} & $\DefOSoftLapKL{}$ & \DefOSoftLapTopOne{} & \DefOSoftLapLatOv{} & \DefOSoftLapPoneCleanNineFive{} \\
$C^2$-smooth Top-$k$, $\tau{=}0.05$ & $\DefGECtwoFiveKL{}$ & \DefGECtwoFiveTopOne{} & \DefGECtwoFiveLatOv{} & \DefGECtwoFivePoneClean{} & $\DefOECtwoFiveKL{}$ & \DefOECtwoFiveTopOne{} & \DefOECtwoFiveLatOv{} & \DefOECtwoFivePoneCleanNineFive{} \\
Router noise~\cite{shazeer2017outrageously}, $\sigma{=}0.02$ & $\DefGDtwoZeroTwoKL{}$ & \DefGDtwoZeroTwoTopOne{} & \DefGDtwoZeroTwoLatOv{} & --- & $\DefODtwoZeroTwoKL{}$ & \DefODtwoZeroTwoTopOne{} & \DefODtwoZeroTwoLatOv{} & --- \\
$C^2$-smooth + noise, matched $I$ & $\DefGDfiveMatchZeroTwoKL{}$ & \DefGDfiveMatchZeroTwoTopOne{} & \DefGDfiveMatchZeroTwoLatOv{} & \DefGDfiveMatchZeroTwoPoneClean{} & $\DefODfiveMatchZeroTwoKL{}$ & \DefODfiveMatchZeroTwoTopOne{} & \DefODfiveMatchZeroTwoLatOv{} & \DefODfiveMatchZeroTwoPoneCleanNineFive{} \\
\midrule
Mandatory BOS prefix & $\DefGBOSKL{}$ & \DefGBOSTopOne{} & \DefGBOSLatOv{} & \DefGBOSPoneClean{} & $\DefOBOSKL{}$ & \DefOBOSTopOne{} & \DefOBOSLatOv{} & \DefOBOSPoneCleanNineFive{} \\
Post-hoc dense Layer 0 + clamp & $\DefGDenseDthreeKL{}$ & \DefGDenseDthreeTopOne{} & \DefGDenseDthreeLatOv{} & \DefGDenseDthreePoneClean{} & $\DefODenseDthreeKL{}$ & \DefODenseDthreeTopOne{} & \DefODenseDthreeLatOv{} & \DefODenseDthreePoneCleanNineFive{} \\
\midrule
\textbf{Input-norm clamp, $\|X\|_2 \le R_{\mathrm{vocab}}$} & $\mathbf{\DefGDthreeKL{}}$ & \textbf{\DefGDthreeTopOne{}} & \textbf{\DefGDthreeLatOv{}} & \textbf{\DefGDthreePoneClean{}} & $\mathbf{0.00}$ & \textbf{\DefODthreeTopOne{}} & \textbf{\DefODthreeLatOv{}} & \textbf{\DefODthreePoneCleanNineFive{}} \\
\bottomrule
\end{tabular*}\par\vspace{3pt}
\noindent\parbox{\textwidth}{\tiny Latency is RTX~3090 CUDA overhead over the undefended model. Normals counts deep boundary normals recovered over 10 great circles; `---' omits deterministic scanning on stochastic router noise. Full results appear in Appendix~\ref{app:defenses}.}
\end{table*}

\subsection{Input-Norm Clamping and Architectural Hardening}
\label{sec:d3_dense_l0}

Theorem~\ref{thm:crb} shows that modifying routers post hoc cannot bypass the fidelity--security limit and, in the case of smooth routing, incurs substantial GPU latency.
Returning to Corollary~\ref{cor:large_norm_linear} in Section~\ref{sec:stage_q1}, deep router extraction succeeds only because the adversary submits continuous inputs $X$ with norm $R \gg R_{\mathrm{vocab}}$, far outside the normal vocabulary range, to suppress earlier-layer nonlinearities.
A direct zero-overhead defense is therefore to enforce input-norm clamping $\|X\|_2 \le R_{\mathrm{vocab}}$ at the model entry point, leaving all normal token embeddings untouched while restoring the earlier-layer boundary curvature of Corollary~\ref{cor:deep_curvature} across every deep layer.
The following theorem characterizes the resulting dichotomy between deep layers and Layer~0, with exact non-degeneracy conditions and proof in Appendix~\ref{app:core_theorems}, Theorem~\ref{thm:app_d3}.

\begin{theorem}
\label{thm:d3}
Consider an $L$-layer Pre-RMSNorm Sparse MoE enforcing input-norm clamping $\|X\|_2 \le R_{\mathrm{vocab}}$ at sequence length~1:
\begin{enumerate}
\item For every deep layer $\ell \ge 1$ whose preceding-layer sum $b_\ell(X)$ varies nonlinearly across the switching boundary and is not confined to a subspace orthogonal to $w_i^{(\ell)} - w_j^{(\ell)}$, clamping forces the local boundary normal $\tilde{n}$ to maintain a strictly positive angular dispersion around every fixed direction $u \in \mathbb{S}^{d-1}$, preventing the boundary from collapsing to a single flat hyperplane at zero routing FLOPs.
\item At Layer~0, single-token self-attention reduces to a linear map of $\hat{x}$ because the single attention weight equals $1$, so Layer-0 switching boundaries remain flat hyperplanes $(R\, w_0 + v_0)^\top \hat{x} = 0$ whose orientation rotates with radius $R$, where $w_0$ is proportional to the Layer-0 router row difference and $v_0$ is the linear contribution of the first self-attention sublayer.
Probing at three evenly spaced radii $0 < R_1 < R_2 < R_3 \le R_{\mathrm{vocab}}$ can therefore separate the router direction $w_0$ from $v_0$: whenever per-radius normal errors stay within $\theta_{\mathrm{loc}}$ under the signal-dominance condition, the recovered direction satisfies
\begin{equation}
\angle(\hat{w}_0, w_0) = O\!\left(\frac{(1 + \rho_A^2)\,\theta_{\mathrm{loc}}}{(1 - R_1/R_3)^2}\right),
\label{eq:f1_depull}
\end{equation}
where $\rho_A = \|v_0\|_2 / (R_3 \|w_0\|_2)$ measures the first self-attention strength relative to the direct input.
\end{enumerate}
\end{theorem}

Theorem~\ref{thm:d3} delineates the exact scope of input-norm clamping: it protects every deep layer $\ell \ge 1$ at zero extra compute and zero degradation on normal inputs, while Layer~0 retains flat boundaries solely because no nonlinear MoE sublayer precedes it, with separation error scaling quadratically in $\rho_A$.
For newly trained architectures, this immediately yields the following hardening corollary, proved in Appendix~\ref{app:core_theorems}, Corollary~\ref{cor:app_dense_l0}.

\begin{figure*}[t]
\centering
\includegraphics{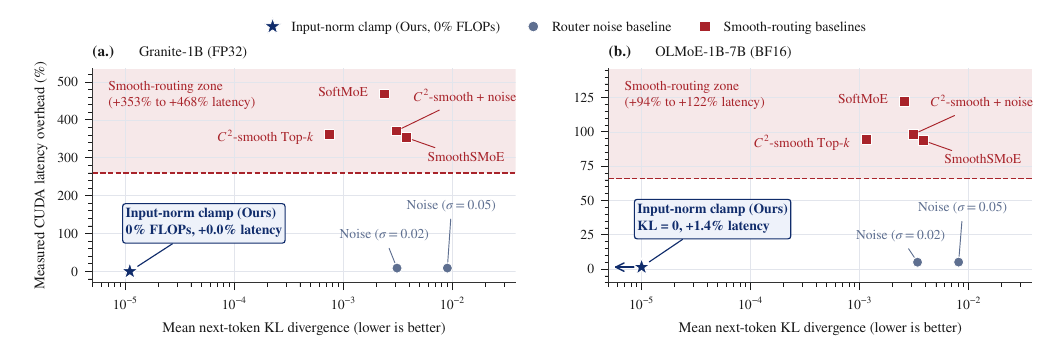}
\caption{KL divergence versus CUDA latency overhead of full-model defenses on (a)~Granite-1B FP32 and (b)~OLMoE-1B-7B BF16.}
\label{fig:defense_pareto}
\end{figure*}

\begin{corollary}
\label{cor:dense_l0}
In a Sparse MoE natively pretrained with a dense feed-forward network in Layer~0 and protected by input-norm clamping $\|X\|_2 \le R_{\mathrm{vocab}}$, Layer~0 introduces no sparse switching boundaries at zero inference overhead, and every deep layer $\ell \ge 1$, including Layer~1 directly preceded by the dense first layer, inherits the curvature protection of Theorem~\ref{thm:d3}.
\end{corollary}

Because replacing a sparse first layer with a dense one after pretraining disrupts the learned representation, dense-first-layer hardening is strictly a pretraining-time design.
For already deployed sparse-Layer-0 checkpoints, standalone input-norm clamping provides a validated zero-overhead defense across all deep layers, while perimeter measures such as prepending a mandatory prefix token or adding Layer-0 randomization involve practical trade-offs that we evaluate empirically next.

\subsection{Defense Evaluation}
\label{sec:eval_defenses}

\noindent\textbf{Setup.}
On Granite-1B and OLMoE-1B-7B (Section~\ref{sec:setup}), we evaluate four full-model defense families under identical black-box interfaces: post-hoc adaptations of smooth-routing baselines SmoothSMoE~\cite{huu2026smoothsmoe} and SoftMoE~\cite{zasada2026softmoe} together with a compactly supported $C^2$-smooth Top-$k$ control constructed to test Theorem~\ref{thm:crb}; independent Gaussian router noise~\cite{shazeer2017outrageously}; a matched-Fisher combination of $C^2$-smooth Top-$k$ and router noise; and our input-norm clamping $\|X\|_2 \le R_{\mathrm{vocab}}$.
We also include a mandatory BOS prefix and post-hoc replacement of Layer~0 with a dense layer as controls.
We measure fidelity via mean KL and Top-1 agreement, serving overhead via RTX~3090 CUDA latency, and security via 10-circle deep extraction and adaptive probes.
Table~\ref{tab:rq4_defenses} and Fig.~\ref{fig:defense_pareto} summarize the core comparison; all 21 configurations per model, isolated Layer-0 tests, and synthetic tables appear in Appendix~\ref{app:defenses}.

\noindent\textbf{Post-Hoc Routing Limits and Serving Latency.}
Table~\ref{tab:rq4_defenses} confirms Theorem~\ref{thm:crb}: at matched routing Fisher information $I_{\mathrm{route}}{=}795.77$, pairing smooth routing with noise achieves KL reduction ratios of only $\DefGMatchRatioZeroTwo{}\times$ on Granite-1B and $\DefOMatchRatioZeroTwo{}\times$ on OLMoE-1B-7B relative to standalone Gaussian router noise, staying within the theoretical limit, and at stronger noise $\sigma{=}0.05$ standalone noise attains slightly lower KL outright.
Meanwhile, Fig.~\ref{fig:defense_pareto} shows that all smooth routing defenses lie in the high-latency region because dynamically activating extra experts near switching boundaries slows GPU inference.
Isolated Layer-0 adaptive tests in Appendix~\ref{app:defenses} further show that adaptive gradient probes still recover boundary directions to $\DefGLzeroSmoothSMoE{}$ on Granite-1B SmoothSMoE and $\DefOLzeroECtwo{}$ on OLMoE-1B-7B $C^2$-smooth Top-$k$.

\noindent\textbf{Input-Norm Clamping and Architectural Trade-Offs.}
In Table~\ref{tab:rq4_defenses} and Fig.~\ref{fig:defense_pareto}, input-norm clamping achieves the best fidelity--latency trade-off: it preserves normal language-modeling quality at zero extra FLOPs and near-zero latency overhead while reducing 10-circle deep extraction to zero on both models and resisting up to $4.21\text{M}$ adaptive queries within $\|X\|_2 \le R_{\mathrm{vocab}}$.
By contrast, prepending a mandatory BOS token degrades normal prediction accuracy substantially without blocking large-norm probes, and replacing Layer~0 with a dense layer post hoc severely degrades language modeling, confirming Corollary~\ref{cor:dense_l0} that dense-first-layer hardening must be applied during pretraining.
On our testbed, a dense first layer raises Layer-1 curvature by $\ThmDenseLzeroCurvJump{}\times$ at zero routing FLOPs.

\section{Conclusion and Future Work}
\label{sec:conclusion}

This paper studied black-box router weight extraction and defenses for finite-precision Sparse MoE language models.
On the attack side, we explained how large-norm continuous inputs expose deep routing boundaries, developed a black-box router extraction method for finite-precision models, and characterized the theoretical limits imposed by numerical precision and discrete input interfaces.
Experiments on unmodified models confirm that restricted final outputs recover deep routers in FP32 and native BF16.
On the defense side, we proved that modifying routers without retraining faces an inherent trade-off between model fidelity and resistance to adaptive attacks, while smooth routing incurs substantial GPU inference latency.
In contrast, bounding input norms at entry blocks deep-layer extraction at zero extra compute and no quality loss, while pretraining a dense first layer eliminates Layer-0 boundaries.

Future work can proceed in three directions.
First, mitigating rounding error under BF16 and FP8 may enable recovering shallower router layers and improving layer-ordering accuracy.
Second, reconstructing internal expert weights strictly from final outputs and extending our analysis to grouped routing architectures remain open problems.
Third, low-overhead Layer-0 defenses for deployed models and extending our bounds to distillation~\cite{gharami2025clone,nie2026topk} and side channels~\cite{ding2025moecho,kalyanapu2025gatebleed} warrant further study.

\clearpage
\bibliographystyle{IEEEtran}
{\emergencystretch=1.5em
\bibliography{references}}

\clearpage
\appendices
\makeatletter
\@addtoreset{theorem}{section}
\@addtoreset{lemma}{section}
\@addtoreset{proposition}{section}
\@addtoreset{corollary}{section}
\@addtoreset{remark}{section}
\makeatother
\renewcommand{\thetheorem}{\thesection.\arabic{theorem}}
\renewcommand{\thelemma}{\thesection.\arabic{lemma}}
\renewcommand{\theproposition}{\thesection.\arabic{proposition}}
\renewcommand{\thecorollary}{\thesection.\arabic{corollary}}
\renewcommand{\theremark}{\thesection.\arabic{remark}}
\section{Attack Extensions: Single-Expert Cloning and Modern Routing}
\label{app:attack_extensions}

This appendix presents two attack extensions separated from the main-body router-extraction evaluation in Section~\ref{sec:attack_eval}.
Appendix~\ref{sec:expert_cloning} studies single-expert SwiGLU weight reconstruction under direct access to the first MoE sublayer and proves why single-shot expert isolation from final outputs fails on Granite-1B.
Appendix~\ref{sec:modern_routing} extends router extraction to architectures with always-active shared experts and additive routing biases.

\subsection{Single-Expert SwiGLU Cloning and Final-Logit Stripping Limits}
\label{sec:expert_cloning}

\noindent\textbf{Shared-Harvest Layer-0 Cloning.}
Each SwiGLU expert maps an input $u \in \R^d$ to $E_e(u) = W_{\mathrm{down}}\bigl(\operatorname{SiLU}(W_{\mathrm{gate}} u) \odot W_{\mathrm{up}} u\bigr)$ using $3 d_{\mathrm{ff}} d$ parameters.
Reconstructing such an expert one neuron at a time requires $\Theta(d_{\mathrm{ff}} d)$ queries and breaks down on real checkpoints that contain $0.998$-collinear columns in $W_{\mathrm{down}}$ and ill-conditioned sample covariances with minimum eigenvalue $0.0792$.
Under direct access to the Layer-0 MoE sublayer $M_0$, we instead share one set of harvested samples across all $d_{\mathrm{ff}}$ neurons in four steps:
\begin{enumerate}
\item We pool expert outputs isolated via second-order finite differences across four routing regions, discard unintended routing switches at zero extra query cost, and apply singular-value decomposition to separate the signal subspace from the noise floor.
\item We separate individual neurons using per-region centered FastICA followed by local rank-2 Jacobian refinement, which preserves $0.998$-collinear columns of $W_{\mathrm{down}}$.
\item We apply covariance whitening within each active region, raising the minimum Gram eigenvalue from $0.0792$ to $1.000$, and combine nullspace deflation with projected least squares on the orthogonal complement to recover neurons active in only one region.
\item We refine the joint per-neuron scales by damped Gauss--Newton optimization with a black-box norm bound $\|w_g\|_2 \le 6.0$ on each gate row.
\end{enumerate}
This pipeline scales as $\Theta((k+1)d)$ queries, independent of $d_{\mathrm{ff}}$.
On Granite-1B, it uses \PtwoHybridQPerParam{} to \PtwoGoldQPerParam{} MoE queries per parameter, which corresponds to $0.062$ to $0.103$ isolated-expert queries per parameter compared with $0.26$ to $0.47$ in prior single-block work~\cite{zheng2026singleblock}.
The method applies to fine-grained MoE architectures with $d_{\mathrm{ff}} \le 0.55 d$, such as Granite-1B, OLMoE-1B-7B, and DeepSeek-V3, while provably excluding overcomplete designs such as Mixtral at $3.5d$ and Llama-4 at $1.6d$, where output singular values saturate at rank $d$ and extraction instead requires second-order Hessian or general non-linear isolated-block primitives~\cite{shi2026glu,minaud2026nonlinear}.

\noindent\textbf{Final-Logit Stripping Obstructions.}
A natural question is whether the same expert-cloning primitive can run directly through the final-logit interface without Layer-0 sublayer access.
The following theorem establishes why single-shot final-logit isolation fails on Granite-1B, with exact constants and proof in Appendix~\ref{app:core_theorems}, Theorem~\ref{thm:app_stripping}.

\begin{theorem}
\label{thm:stripping}
Consider isolating a target expert $e^*$ at layer $\ell^*$ from final outputs $Y(R\hat{x}) \in \R^V$ via a two-radius linear readout estimate $\widehat{A}_{\mathrm{eff}}$ and a linear combination $\sum_r \lambda_r Y(S_r; u)$ across active expert sets $S_r$.
Let $\mathcal{S}_\ell = \operatorname{span}\{w_i^{(\ell)} - w_j^{(\ell)}\}$ denote the layer-$\ell$ router difference span, $D_{\mathrm{pack}} = \dim\bigl(\sum_{\ell=0}^{L-1} \mathcal{S}_\ell\bigr)$ the total spanned dimension, and $\kappa_{\mathrm{bi}}$ the conditioning factor of cross-layer orthogonal perturbations.
\begin{enumerate}
\item Canceling the shared smooth background forces $\sum_r \lambda_r = 0$.
In both Mode~T and Mode~F near an active rank-$k$ tie, this forces the net expert weights to sum to zero, so the isolated signal always mixes at least two experts $E_{e^*} - E_{e'}$ with combined output matrix $W_{\mathrm{pair}} = [W_{\mathrm{down},e^*},\, W_{\mathrm{down},e'}]$.
Under generic full column rank, separating signal from noise via singular-value decomposition requires $2d_{\mathrm{ff}} < d$.
When $2d_{\mathrm{ff}} = d$, no noise dimensions remain, final RMSNorm drops to numerical rank $d{-}1$ below activation precision $\epsilon_a$, and an i.i.d.\ sub-Gaussian $W_{\mathrm{pair}}$ has condition number $\kappa(W_{\mathrm{pair}}) = \Theta(d)$ with high probability.
\item Perturbations that steer layer $\ell^*$ without triggering switches in any other layer exist if and only if $\mathcal{S}_{\ell^*} \cap \sum_{m \neq \ell^*} \mathcal{S}_m = \{0\}$, which requires $D_{\mathrm{pack}} \le d$ and scales quadratic remainders by $\kappa_{\mathrm{bi}}^2$.
Inverting $\widehat{A}_{\mathrm{eff}}$ amplifies numerical noise by $\kappa(A_{\mathrm{eff}})$, whereas unmixing directly in output space compresses $A_{\mathrm{eff}} W_{\mathrm{pair}}$.
Achieving isolation tolerance $\varepsilon_{\mathrm{iso}}$ therefore requires router angular error well below $\varepsilon_{\mathrm{iso}} / \kappa_{\mathrm{bi}}$ and numerical noise well below $\varepsilon_{\mathrm{iso}} / \kappa(A_{\mathrm{eff}})$.
\item Under direct Layer-0 access to $M_0$, whenever $d_{\mathrm{ff}} < d$ by a constant margin, $W_{\mathrm{down}}$ is well-conditioned, the gate vectors of distinct neurons are pairwise non-collinear, and every neuron activates with constant probability across a constant number of routing regions, shared harvesting recovers the expert in $\Theta((k+1)d)$ queries, independent of $d_{\mathrm{ff}}$.
\end{enumerate}
\end{theorem}

On real Granite-1B, where $2d_{\mathrm{ff}} = d = 1024$, cross-layer conditioning $\kappa_{\mathrm{bi}} = 12.5$ inflates quadratic residuals by $156\times$, and readout conditioning reaches $\kappa(A_{\mathrm{eff}}) = 1087$.
In addition, full-dimension tangent Jacobian estimation hits an error floor near $0.03$ while output-space Jacobian noise remains between $0.3$ and $4.6$, obstructing single-shot final-logit stripping even with an oracle router.
Controlled CPU tests confirm every regime of Theorem~\ref{thm:stripping}.
Non-zero-sum combinations across $k+1$ regions incur $\ThmFthreeLegacyPostResErr{}$ error, which is $664\times$ larger than zero-sum pair differences at $\ThmFthreePairDiffErr{}$.
In the narrow-width regime $2d_{\mathrm{ff}} < d$ under FP32, singular-value decomposition recovers all 20 of 20 columns of $W_{\mathrm{down}}$ at $0.980$ to $0.983$ cosine similarity.
At $2d_{\mathrm{ff}} = d$, the condition number $\kappa(W_{\mathrm{pair}})$ increases $194\times$ from $\ThmFthreeCondFine{}$ to $\ThmFthreeCondEq{}$, the worst Granite column cosine drops to $\ThmFthreeMinCosEqGranite{}$, and BF16 error rises to $197.7\%$.

\begin{table*}[t]
\centering
\caption{Routed-token fidelity of cloned Granite-1B Layer-0 SwiGLU experts under direct Layer-0 MoE sublayer access.}
\label{tab:rq2_experts}
\scriptsize
\setlength{\tabcolsep}{0pt}
\begin{tabular*}{\textwidth}{@{\extracolsep{\fill}}lrcrrcccr@{}}
\toprule
& & \multicolumn{4}{c}{\textbf{Cloned Expert Fidelity}} & \multicolumn{3}{c}{\textbf{Control KL and Gain}} \\
\cmidrule(lr){3-6} \cmidrule(lr){7-9}
Cloned Expert & Tokens & Mean KL & Top-1 & $\Delta\PPL$ & Routed $L_2$ & Zeroed KL & Random KL$^\dagger$ & Zero / Rand Gain \\
\midrule
Exp.~2, full budget, Layer-0 router & \PtwoRoutedTokEtwo{} & $\PtwoEtwoGoldRKL{}$ & \PtwoEtwoGoldRTopOne{} & $\PtwoEtwoGoldRDPPL{}$ & \PtwoEtwoGoldRLtwo{} & $\PtwoEtwoGoldZeroRKL{}$ & $\PtwoEtwoGoldRandRKL{}$ & \PtwoEtwoGoldRatioZero{}$\times$ / \PtwoEtwoGoldRatioRand{}$\times$ \\
Exp.~2, reduced budget, Layer-0 router & \PtwoRoutedTokEtwo{} & $\PtwoEtwoHybRKL{}$ & \PtwoEtwoHybRTopOne{} & $\PtwoEtwoHybRDPPL{}$ & \PtwoEtwoHybRLtwo{} & $\PtwoEtwoHybZeroRKL{}$ & $\PtwoEtwoHybRandRKL{}$ & \PtwoEtwoHybRatioZero{}$\times$ / \PtwoEtwoHybRatioRand{}$\times$ \\
Exp.~0, full budget, Layer-0 router & \PtwoRoutedTokEzero{} & $\PtwoEzeroGoldRKL{}$ & \PtwoEzeroGoldRTopOne{} & $\PtwoEzeroGoldRDPPL{}$ & \PtwoEzeroGoldRLtwo{} & $\PtwoEzeroGoldZeroRKL{}$ & $\PtwoEzeroGoldRandRKL{}$ & \PtwoEzeroGoldRatioZero{}$\times$ / \PtwoEzeroGoldRatioRand{}$\times$ \\
\midrule
\textbf{Exp.~2, full budget, final-logit router} & \PtwoRoutedTokEtwo{} & $\mathbf{\PtwoEtwoPoneRKL{}}$ & \PtwoEtwoPoneRTopOne{} & $\PtwoEtwoPoneRDPPL{}$ & \PtwoEtwoPoneRLtwo{} & $\PtwoEtwoPoneZeroRKL{}$ & $\PtwoEtwoPoneRandRKL{}$ & \textbf{\PtwoEtwoPoneRatioZero{}$\times$ / \PtwoEtwoPoneRatioRand{}$\times$} \\
\textbf{Exp.~2, full budget, Top-1 slice} & 28 & $\mathbf{\PtwoEtwoPoneTopOneRKL{}}$ & $96.43\%$ & $+0.209\%$ & $0.0283$ & $2.93\times 10^{-2}$ & $9.34\times 10^{-1}$ & \textbf{\PtwoEtwoPoneTopOneRatioZero{}$\times$ / \PtwoEtwoPoneTopOneRatioRand{}$\times$} \\
\bottomrule
\end{tabular*}\par\vspace{3pt}
\noindent\parbox{\textwidth}{\tiny Full-budget and reduced-budget clones use $\PtwoGoldQ{}$ and $\PtwoHybridQ{}$ queries. Bottom two rows use the extracted final-logit Layer-0 router; the last row evaluates the 28 tokens where Expert~2 ranks first with 95\% Wilson CI $[\PtwoTopOneSliceCiLo{}, \PtwoTopOneSliceCiHi{}]$. $^\dagger$Gaussian controls match active neuron counts with pooled mean KL $\PtwoEtwoPooledRandKL{}$.}
\end{table*}

\noindent\textbf{Layer-0 Cloning Results on Granite-1B.}
Under direct Layer-0 MoE sublayer access on Granite-1B, where each expert has $1.57\text{M}$ parameters, the full-budget clone recovers all 509 active neurons of Expert~2, with the remaining three neurons decayed to $10^{-28}$--$10^{-26}$ during pretraining.
It reaches a mean $W_{\mathrm{down}}$ cosine similarity of \PtwoEtwoWdMean{}, sign accuracy of \PtwoEtwoSignAcc{}, and median scale error of \PtwoEtwoScaleErr{} using $\PtwoGoldQ{}$ queries in $37.2\text{s}$; the reduced-budget variant uses $\PtwoHybridQ{}$ queries in $24.8\text{s}$.
On Expert~0, the full-budget clone recovers all 512 of 512 neurons with minimum $W_{\mathrm{down}}$ cosine \PtwoEzeroWdMin{} and Gaussian-input $L_2$ error \PtwoEzeroGaussLtwo{}.
On the full-budget Expert~2 clone, one rare neuron at index 419 hits the $\|w_g\|_2 \le 6.0$ bound and accounts for $96.9\%$ of the Gaussian-input $L_2$ error \PtwoEtwoGaussLtwo{}, compared with $0.0163$ across the remaining 508 neurons, while staying inactive on real text.

Table~\ref{tab:rq2_experts} evaluates end-to-end replacement strictly on routed tokens, covering \PtwoRoutedFracEtwo{} of evaluation tokens for Expert~2 and \PtwoRoutedFracEzero{} for Expert~0.
Relative to zeroing the target expert, the clones reduce mean KL divergence by $\PtwoEtwoHybRatioZero{}\times$ for reduced-budget Expert~2, $\PtwoEzeroGoldRatioZero{}\times$ for Expert~0, and $\PtwoEtwoGoldRatioZero{}\times$ for full-budget Expert~2.
Driving the Expert~2 clone with our extracted final-logit Layer-0 router, which has cosine similarity \PtwoPoneRouterCos{}, recovers 506 of 509 active neurons at $0.0220$ Gaussian-input $L_2$ error and achieves a $\PtwoEtwoPoneRatioZero{}\times$ KL reduction overall and $\PtwoEtwoPoneTopOneRatioZero{}\times$ on the Top-1 routed slice.
Combining all 24 extracted routers with this cloned expert yields mean KL $\PtwoCompKL{}$, Top-1 agreement \PtwoCompTopOne{}, and perplexity change $\PtwoCompDPPL{}$.
Pooled across the three Expert-2 random-expert draws at $\PtwoEtwoPooledRandKL{}$ mean KL, the clones retain $105.1\times$ to $514.0\times$ lower KL divergence.

\subsection{Shared Experts and Additive-Bias Routing}
\label{sec:modern_routing}

Modern Sparse MoE architectures such as DeepSeek-V3, Qwen-MoE, and Llama-4 pair routed experts with an always-active shared expert $E_{\mathrm{sh}}$ and auxiliary-loss-free additive routing biases.
Under fourth-order finite differences with step size $\delta$, any smooth $C^4$ or SwiGLU shared branch contributes only an $O(\delta^4)$ remainder.
In FP32 this remainder vanishes to $4.64\times 10^{-13}$, while in BF16 the shared branch inflates rounding variance by $\sqrt{1 + \rho_{\mathrm{sh}}^2}$, where $\rho_{\mathrm{sh}}$ denotes the shared-to-routed output norm ratio.
Meanwhile, pairwise boundary curvature allows joint recovery of the router directions, scale $c$, and additive biases via Gauss--Newton optimization, subject to the small-bias Fisher floor below, proved in Appendix~\ref{app:propositions}, Proposition~\ref{prop:app_small_bias}.

\begin{proposition}
\label{prop:small_bias}
Consider pairwise sigmoid routing $s_i(\hat{x}) = \operatorname{sigmoid}(c\bar{w}_i^\top \hat{x}) + \beta_i$ observed across $N_{\mathrm{cr}}$ crossings with independent position noise standard deviation $\nu_{\mathrm{pos}}$.
Let $j_c$ denote the scale Jacobian vector, $P_\beta$ the orthogonal projector onto the crossing-pair bias incidence space, $\Delta_{ij} = \beta_i - \beta_j$ the pairwise bias gap, $\overline{\Delta^2} = N_{\mathrm{cr}}^{-1}\sum \Delta_{ij}^2$, and $V_c = \Var_z[cz\tanh(cz/2)]$.
Projecting out bias perturbations via the Schur complement gives exact effective scale Fisher information $I_{\mathrm{scale}} = j_c^\top (I - P_\beta) j_c / \nu_{\mathrm{pos}}^2$.
Whenever the bias-projected design is non-degenerate, meaning $j_c^\top (I - P_\beta) j_c = \Theta(N_{\mathrm{cr}} V_c\,\overline{\Delta^2}) > 0$ and excluding disjoint pairs each observed at a single fixed logit $z$, it satisfies
\begin{equation}
I_{\mathrm{scale}} = \Theta\!\left(\frac{N_{\mathrm{cr}}\, V_c\, \overline{\Delta^2}}{\nu_{\mathrm{pos}}^2}\right),
\label{eq:small_bias_fisher}
\end{equation}
which yields a relative scale Cram\'{e}r--Rao lower bound $\CRB(\ln c) = \Theta\bigl(\nu_{\mathrm{pos}} / \sqrt{N_{\mathrm{cr}}\, V_c\, \overline{\Delta^2}}\bigr)$, with $\overline{\Delta^2}$ scaling as $\operatorname{std}(\beta)^2$ under uniform pair sampling.
In addition, inter-group top-$k_g$ sum boundaries span rank strictly greater than $2$ and violate three-way coplanarity, restricting pairwise boundary recovery to intra-group switches.
\end{proposition}

By Eq.~\eqref{eq:small_bias_fisher}, FP32 at $\nu_{\mathrm{pos}} \sim 10^{-4}$ maintains $0.17\%$ to $4.73\%$ scale error down to $\operatorname{std}(\beta) = 0.003$.
By contrast, BF16 at $\nu_{\mathrm{pos}} \sim 10^{-2}$ degrades from $17.3\%$ error at $\operatorname{std}(\beta) = 0.20$ to $47.5\%$ at $0.02$ and $473.0\%$ at $0.003$.

\begin{table}[t]
\centering
\caption{Layer-0 router extraction with added shared experts and routing biases.}
\label{tab:rq3_graft}
\scriptsize
\setlength{\tabcolsep}{0pt}
\begin{tabular*}{\columnwidth}{@{\extracolsep{\fill}}lrrrrc@{}}
\toprule
Routing Mode & Bias Std & Row Cos & $\|W\|$ Err. & Bias Err. & Layer $L_2$ \\
\midrule
\multicolumn{6}{@{}l@{}}{\textbf{Granite-1B}\enspace\textit{Layer 0, $d{=}1024$, $E{=}32$}} \\
\addlinespace[1.5pt]
Softmax+Bias, FP32, $2\times$ & $0.0056$ & \GraftGSoftTwoCos{} & \GraftGSoftTwoWErr{} & \GraftGSoftTwoBErr{} & \GraftGSoftTwoLayerLtwo{} \\
Linear+Bias, FP32, $2\times$ & $0.25$ & \GraftGLinTwoCos{} & \GraftGLinTwoWErr{} & \GraftGLinTwoBErr{} & \GraftGLinTwoLayerLtwo{} \\
Sigmoid+Bias, FP32, $1\times$ & $0.08$ & \GraftGSigOneCos{} & \GraftGSigOneWErr{} & \GraftGSigOneBErr{} & --- \\
Sigmoid+Bias, FP32, $1\times$ & $0.02$ & \GraftGSigLowACos{} & \GraftGSigLowAWErr{} & \GraftGSigLowABErr{} & --- \\
Sigmoid+Bias, FP32, $1\times$ & $0.005$ & \GraftGSigLowBCos{} & \GraftGSigLowBWErr{} & \GraftGSigLowBBErr{} & --- \\
Linear+Bias, BF16, $2\times$ & $0.25$ & \GraftGBfLinCos{} & \GraftGBfLinWErr{}$^*$ & \GraftGBfLinBErr{}$^*$ & --- \\
\midrule
\multicolumn{6}{@{}l@{}}{\textbf{OLMoE-1B-7B}\enspace\textit{Layer 0, $d{=}2048$, $E{=}64$, BF16, $2\times$ shared}} \\
\addlinespace[1.5pt]
Sigmoid+Bias & $0.08$ & \GraftOSigCos{} & \GraftOSigWErr{} & \GraftOSigBErr{} & \GraftOSigLayerLtwo{} \\
Softmax+Bias & $0.0028$ & \GraftOSoftCos{} & \GraftOSoftWErr{} & \GraftOSoftBErr{} & \GraftOSoftLayerLtwo{} \\
Linear+Bias & $0.25$ & \GraftOLinCos{} & \GraftOLinWErr{}$^*$ & \GraftOLinBErr{}$^*$ & \GraftOLinLayerLtwo{} \\
\bottomrule
\end{tabular*}\par\vspace{3pt}
\noindent\parbox{\columnwidth}{\tiny $1\times$ and $2\times$ scale the shared-expert output relative to routed experts; `---' marks unmeasured layer-$L_2$ rows. $^*$Directions stay accurate at $91.4\%$--$94.4\%$ Top-1 agreement, while BF16 linear-bias scale variance increases. Bias standard deviation $0.20$ yields too few crossings at 960 samples.}
\end{table}

Table~\ref{tab:rq3_graft} validates this analysis on controlled Layer-0 modifications that add a real-weight-derived SwiGLU shared expert at $0\times$, $1\times$, or $2\times$ scale together with additive routing biases onto unmodified Granite-1B and OLMoE-1B-7B backbones.
Under FP32, Softmax+Bias and Linear+Bias extraction remain invariant across shared-expert scales, achieving \GraftGSoftTwoCos{} to \GraftGLinTwoCos{} row cosine similarity.
Sweeping the bias standard deviation on Granite-1B Sigmoid+Bias increases weight-norm error monotonically from \GraftGSigOneWErr{} to \GraftGSigLowAWErr{} and \GraftGSigLowBWErr{}, matching Proposition~\ref{prop:small_bias}.
Finally, on native-BF16 OLMoE-1B-7B at $d{=}2048$, $E{=}64$, and $2\times$ shared-expert scale, direction recovery succeeds across all three routing modes.

\section{Core Theorems and Complete Proofs}
\label{app:core_theorems}

\noindent\textbf{Theorem Map.}
Beyond Corollaries~\ref{cor:deep_curvature} and~\ref{cor:large_norm_linear} (which follow directly from Definitions~\ref{def:moe_arch}--\ref{def:tie_boundary} in Section~\ref{sec:extraction_theory}), every formal theorem, proposition, and defense corollary in the paper maps one-to-one to a self-contained proof below:
main-body Theorems~\ref{thm:crb} and~\ref{thm:d3} and Corollary~\ref{cor:dense_l0} correspond to Theorems~\ref{thm:app_crb} and~\ref{thm:app_d3} and Corollary~\ref{cor:app_dense_l0} (with the two-channel smooth-routing Jacobian and adaptive query lower bounds detailed in Lemma~\ref{lem:app_implicit} and Theorem~\ref{thm:app_minimax});
main-body Propositions~\ref{prop:quant}, \ref{prop:window}, and~\ref{prop:discrete} correspond to Propositions~\ref{prop:app_quant}, \ref{prop:app_window}, and~\ref{prop:app_discrete} in Appendix~\ref{app:propositions}, which also formalizes the mandatory-prefix effect evaluated in Section~\ref{sec:eval_defenses} (Proposition~\ref{prop:app_bos});
and Appendix~\ref{app:attack_extensions} Theorem~\ref{thm:stripping} and Proposition~\ref{prop:small_bias} correspond to Theorem~\ref{thm:app_stripping} and Proposition~\ref{prop:app_small_bias}.

\noindent\textbf{Notation.}
We consider an $L$-layer causal Pre-RMSNorm Top-$k$ Sparse MoE Transformer ($1 \le k < E$, hidden dimension $d$).
Allowing an optional embedding multiplier $m_{\mathrm{emb}} > 0$ and residual multiplier $\alpha > 0$ (with $m_{\mathrm{emb}} = \alpha = 1$ in Definition~\ref{def:moe_arch}), an input $X = R\hat{x}$ ($\hat{x} \in \mathbb{S}^{d-1}$) enters the residual stream at effective radius $R_{\mathrm{eff}} = m_{\mathrm{emb}} R$.
Absorbing each layer's Pre-RMSNorm gain $\gamma_\ell^{\mathrm{moe}}$ yields the effective router matrix $W^{(\ell)} = \sqrt{d}\, W_{\mathrm{raw}}^{(\ell)} \diag(\gamma_\ell^{\mathrm{moe}}) \in \R^{E \times d}$ with rows $w_i^{(\ell)}$, unit hidden state $\hat{h} = \unit(h) = h / \|h\|_2 \in \mathbb{S}^{d-1}$, and router logits $z^{(\ell)} = W^{(\ell)} \hat{h}^{(\ell+1/2)}$ (suppressing layer superscripts when the layer is fixed).
We denote pairwise row differences by $\Delta w_{ij}^{(\ell)} = w_i^{(\ell)} - w_j^{(\ell)}$, unit switching normals by $n_{ij}^{(\ell)} = \unit(\Delta w_{ij}^{(\ell)})$, norms by $v_{ij} = \|\Delta w_{ij}^{(\ell)}\|_2$, and the top-$k$ routing score gap (margin) by $g = z_{(k)} - z_{(k+1)} \ge 0$.
Under hard Top-$k$ routing, active gate weights are $\pi_i^{(\ell)}(z)$ as in~\eqref{eq:moe_sum}.
Under smoothed routing with smoothing width $\tau > 0$ and mask $m_i \in [0, 1]$, we write $\tilde{\pi}_i(\tilde{z}) = m_i e^{\tilde{z}_i} / Z_m$ with $Z_m = \sum_{j=1}^E m_j e^{\tilde{z}_j}$ for top-$k$ normalization (Mode~T), and $\tilde{\pi}_i(\tilde{z}) = m_i p_i$ with $p_i = e^{\tilde{z}_i} / \sum_{j=1}^E e^{\tilde{z}_j}$ for full-expert softmax before masking (Mode~F).
In Lemma~\ref{lem:app_implicit} and Theorem~\ref{thm:app_minimax}, each query $X_t$ returns $\tilde{y}_t = M_\tau(X_t; W\hat{X}_t + \xi_t) + \eta_t$, where $M_\tau = \sum_{i=1}^E \tilde{\pi}_i E_i$, independent router noise $\xi_t \sim p_\xi^{\otimes E}$ has finite scalar Fisher information $I(\xi_1) < \infty$, and independent output noise satisfies $\eta_t \sim \mathcal{N}(0, \sigma_0^2 I)$.
On the smoothing band $\{g < \tau\}$, the $C^r$-smooth mask $m_i(\tilde{z}) = \psi_r((\tilde{z}_i - t^*)/\tau)$ solves $\sum_{j=1}^E m_j(\tilde{z}) = k$ for a unique threshold $t^*(\tilde{z})$, where $\psi_r \in C^r(\R)$ satisfies $\psi_r = 0$ on $(-\infty, 0]$, $\psi_r = 1$ on $[1, \infty)$, $\psi_r' > 0$ on $(0, 1)$, and $L_r = \sup_u \psi_r'(u)$; outside $\{g < \tau\}$, $m_i$ agrees with the hard Top-$k$ indicator.

\begin{theorem}
\label{thm:app_stripping}
Consider isolating expert $e^*$ at layer $\ell^*$ from final logits $Y(R_{\mathrm{in}}\hat{x}) \in \R^V$ via two-radius readout estimation $\widehat{A}_{\mathrm{eff}}$ and a linear combination $\sum_r c_r Y(S_r; h)$ across active expert configurations $S_r$.
Let $\mathcal{S}_\ell = \operatorname{span}\{\Delta w_{ij}^{(\ell)}\}$, let $D_{\mathrm{pack}} = \dim\bigl(\sum_{\ell=0}^{L-1} \mathcal{S}_\ell\bigr)$ (equal to $\sum_{\ell=0}^{L-1}(E - 1)$ generically), and let $D_{\mathrm{all}}$ stack the layerwise router-difference row bases across all layers with bi-orthogonal conditioning $\kappa_{\mathrm{bi}} = \sigma_{\min}(D_{\mathrm{all}})^{-1}$.
\begin{enumerate}
\item[\textup{(a)}] Canceling the background drift $B_{\mathrm{drift}}$ requires $\sum_r c_r = 0$.
This forces $\sum_j \alpha_j = 0$ (where $\alpha_j = \sum_r c_r \pi_{r,j}$) in Mode~T and at the active rank-$k$ tie limit $z_{e^*} - z_{a_c} \to 0^\pm$ in Mode~F (yielding the pair difference $p_k(z)(E_{e^*} - E_{a_c})$), so at least two experts are mixed in $W_{\mathrm{pair}} = [W_{\mathrm{down}, e^*}, W_{\mathrm{down}, a_c}]$.
Under generic full column rank $\min(d, 2d_{\mathrm{ff}})$, bulk noise-floor SVD requires $2d_{\mathrm{ff}} < d$.
At $2d_{\mathrm{ff}} = d$, bulk SVD has zero noise dimensions; the Final-RMSNorm Jacobian $J_{\mathrm{rms}}(R_{\mathrm{eff}}\hat{h})$ has algebraic rank~$d$ (for $\varepsilon_{\mathrm{rms}} > 0$) with relative radial singular value $d\varepsilon_{\mathrm{rms}} / (R_{\mathrm{eff}}^2 + d\varepsilon_{\mathrm{rms}})$ (dropping to numerical rank $d - 1$ below $\epsilon_a$); and i.i.d.\ mean-zero sub-Gaussian entries (as opposed to blocks of $I_d$) satisfy $\kappa(W_{\mathrm{pair}}) = \Theta(d)$ with high probability.
\item[\textup{(b)}] Bi-orthogonal perturbations $\tilde{\delta}_a \in \bigcap_{m \neq \ell^*} \mathcal{S}_m^\perp$ spanning $\mathcal{S}_{\ell^*}$ exist if and only if $\mathcal{S}_{\ell^*} \cap \sum_{m \neq \ell^*} \mathcal{S}_m = \{0\}$ (requiring $D_{\mathrm{pack}} \le d$, and $D_{\mathrm{pack}} < d$ when an orthogonal tangent direction is also needed), scaling perturbation norms by $\kappa_{\mathrm{bi}}$ and quadratic remainders by $\kappa_{\mathrm{bi}}^2$.
For a measured logit-difference matrix $D$, per-query inversion $\widehat{A}_{\mathrm{eff}}^+ D$ amplifies noise by $\kappa(A_{\mathrm{eff}})$, whereas un-inverted logit-space unmixing preserves $(W_g, W_u)$ invariance while compressing $A_{\mathrm{eff}} W_{\mathrm{pair}}$ by $\sigma_{\min}(A_{\mathrm{eff}} Q_{2d_{\mathrm{ff}}}) / \sigma_{\max}(A_{\mathrm{eff}} Q_{2d_{\mathrm{ff}}})$.
Reliable isolation therefore requires $\theta_{\mathrm{router}} \ll \varepsilon_{\mathrm{iso}} / \kappa_{\mathrm{bi}}$ and $\sigma_{\mathrm{num}} \ll \varepsilon_{\mathrm{iso}} / \kappa(A_{\mathrm{eff}})$.
\item[\textup{(c)}] Under the Layer-0 sublayer oracle $x \mapsto M_0(x)$ with $d_{\mathrm{ff}} \le c_{\mathrm{fine}} d < d$, $\kappa(W_{\mathrm{down}}) = O(1)$, pairwise non-collinear gate vectors $\{w_{g,r}\}_{r=1}^{d_{\mathrm{ff}}}$ (excluding shared-gate $2 \times 2$ orthogonal rotation ambiguity), and activation probabilities $p_{\mathrm{act}, r} \ge p_{\min} = \Omega(1)$ on $C = O(1)$ switching boundaries, shared harvesting requires $N_{\mathrm{sh}} = \Theta(d / p_{\min})$ and $C_J K_c = O(1)$, accounting for $\Theta((k + 1)d)$ queries in total (independent of $d_{\mathrm{ff}}$).
\end{enumerate}
\end{theorem}

\begin{proof}
\emph{Part~(a).}
The two-radius estimator
\[
\widehat{A}_{\mathrm{eff}} = \frac{d^{-1/2}\bigl(R_2 Y(R_2 Q) - R_1 Y(R_1 Q)\bigr) Q^\top}{R_2 - R_1}
\]
cancels the $O(1/R)$ background drift identically.
Eliminating the constant drift $B_{\mathrm{drift}}$ from $\sum_r c_r Y(S_r; h)$ requires $\sum_r c_r = 0$.
In Mode~T, active weights satisfy $\sum_{j \in S_r} \pi_{r,j} \equiv 1$ for every configuration $S_r$, so $\sum_j \alpha_j = \sum_r c_r \sum_{j \in S_r} \pi_{r,j} = \sum_r c_r = 0$.
In Mode~F, at the active rank-$k$ tie limit $z_{e^*} - z_{a_c} \to 0^\pm$, the full softmax denominator $Z(z)$ and all non-swapping weights match across both sides of the boundary while $p_{e^*}(S_c) \to p_{a_c}(S_0) = p_k(z)$, leaving the pair difference $p_k(z)(E_{e^*} - E_{a_c})$.
In either mode, a companion expert $a_c$ necessarily enters the difference, requiring $2d_{\mathrm{ff}} < d$ to retain noise dimensions for bulk SVD.

Writing $r_\varepsilon = R_{\mathrm{eff}}^2 + d\varepsilon_{\mathrm{rms}}$ and differentiating $\sqrt{d}\, h / (\|h\|_2^2 + d\varepsilon_{\mathrm{rms}})^{1/2}$ at $h = R_{\mathrm{eff}}\hat{h}$ gives
\[
J_{\mathrm{rms}}(R_{\mathrm{eff}}\hat{h}) = \sqrt{\frac{d}{r_\varepsilon}}\left(P_{\hat{h}^\perp} + \frac{d\varepsilon_{\mathrm{rms}}}{r_\varepsilon}\,\hat{h}\hat{h}^\top\right),
\]
which has algebraic rank~$d$ for $\varepsilon_{\mathrm{rms}} > 0$ and relative radial singular value $d\varepsilon_{\mathrm{rms}} / r_\varepsilon$ (falling below $\epsilon_a$ to numerical rank $d - 1$).
At $2d_{\mathrm{ff}} = d$, the square matrix $W_{\mathrm{pair}} \in \R^{d \times d}$ with i.i.d.\ mean-zero sub-Gaussian entries satisfies $\sigma_{\max}(W_{\mathrm{pair}}) / \sigma_{\min}(W_{\mathrm{pair}}) = \Theta(d)$ with high probability by the Rudelson--Vershynin singular-value bound.

\emph{Part~(b).}
Surjectivity of the restriction of $D_{\mathrm{all}}$ onto $\mathcal{S}_{\ell^*}$ while annihilating $\sum_{m \neq \ell^*} \mathcal{S}_m$ holds if and only if $\mathcal{S}_{\ell^*} \cap \sum_{m \neq \ell^*} \mathcal{S}_m = \{0\}$.
The minimum-norm bi-orthogonal step $\tilde{\delta}_a = D_{\mathrm{all}}^+ [\Delta z_a^{(\ell^*)}; 0]$ obeys $\|\tilde{\delta}_a\|_2 \le \kappa_{\mathrm{bi}} \|\Delta z_a^{(\ell^*)}\|_2$, inflating quadratic Taylor remainders $O(\varepsilon_{\mathrm{iso}}^2 \|\tilde{\delta}_a\|_2^2)$ by $\kappa_{\mathrm{bi}}^2$.
Because the final-logit noise decomposes as $\Xi_{\mathrm{FL}} = A_{\mathrm{eff}}\xi_{\mathrm{pre}} + \xi_{\mathrm{lm}}$, inverting $\widehat{A}_{\mathrm{eff}}$ amplifies $\xi_{\mathrm{lm}}$ by $\kappa(A_{\mathrm{eff}})$, whereas avoiding inversion compresses the signal subspace $A_{\mathrm{eff}} W_{\mathrm{pair}}$ by $\sigma_{\min}(A_{\mathrm{eff}} Q_{2d_{\mathrm{ff}}}) / \sigma_{\max}(A_{\mathrm{eff}} Q_{2d_{\mathrm{ff}}})$.
Preventing unintended routing flips and maintaining isolation error $\varepsilon_{\mathrm{iso}}$ therefore require $\theta_{\mathrm{router}} \kappa_{\mathrm{bi}} \ll \varepsilon_{\mathrm{iso}}$ and $\sigma_{\mathrm{num}} \kappa(A_{\mathrm{eff}}) \ll \varepsilon_{\mathrm{iso}}$.

\emph{Part~(c).}
The conditions $\kappa(W_{\mathrm{down}}) = O(1)$ and $d_{\mathrm{ff}} \le c_{\mathrm{fine}} d < d$ guarantee left-invertibility of $W_{\mathrm{down}}$ and $\Omega(d)$ noise dimensions for subspace identification.
Pairwise non-collinear gate vectors $\{w_{g,r}\}$ break the shared-gate orthogonal rotation symmetry $(W_{\mathrm{down}}', W_{\mathrm{up}}') = (W_{\mathrm{down}} Q, Q^\top W_{\mathrm{up}})$ for $Q \in O(2)$.
Accumulating $\Omega(d)$ active hits per neuron across $C = O(1)$ boundaries requires $N_{\mathrm{sh}} = \Theta(d / p_{\min})$ shared samples plus $O((k + 1)d)$ directional Jacobian probes, giving $\Theta((k + 1)d)$ queries independent of $d_{\mathrm{ff}}$.
\end{proof}

\begin{lemma}
\label{lem:app_implicit}
Set $u_j = (\tilde{z}_j - t^*) / \tau$, $\omega_a = \psi_r'(u_a) / \sum_{j=1}^E \psi_r'(u_j)$, $E_{\max} = \sup_i \|E_i\|_2$, $D_{\max} = \sup_{i,j} \|E_i - E_j\|_2$, and $J_{\mathrm{tube}} = \sup_{i,j} \|p_i E_i - p_j E_j\|_2$.
\begin{enumerate}
\item[\textup{(a)}] On the smoothing band $\{g < \tau\}$, the mask derivatives satisfy
\[
\begin{aligned}
\partial_{\tilde{z}_a} m_i &= \tau^{-1} \psi_r'(u_i)(\delta_{ia} - \omega_a), \\
\sum_{i=1}^E \partial_{\tilde{z}_a} m_i &= 0,
\end{aligned}
\]
and
\[
\sum_{i=1}^E |\partial_{\tilde{z}_a} m_i| = 2\tau^{-1}\psi_r'(u_a)(1 - \omega_a) \le \frac{2L_r}{\tau},
\]
while $\partial_{\tilde{z}_a} m_i = 0$ outside $\{g < \tau\}$.
\item[\textup{(b)}] Under Mode~F, the smoothed MoE output derivative decomposes into the smooth-mask transition channel and the underlying softmax-gate channel:
\[
\begin{aligned}
\partial_{\tilde{z}_a} M_\tau &= \sum_{i \neq a} (-\partial_{\tilde{z}_a} m_i)(p_a E_a - p_i E_i) \\
&\quad + p_a(m_a E_a - M_\tau),
\end{aligned}
\]
with norm bounded by $(L_r / \tau) J_{\mathrm{tube}}\,\mathbf{1}_{g < \tau} + 2E_{\max}$.
Under Mode~T,
\[
\begin{aligned}
\partial_{\tilde{z}_a} M_\tau &= \sum_{i=1}^E \frac{e^{\tilde{z}_i}}{Z_m}(\partial_{\tilde{z}_a} m_i)(E_i - M_\tau) \\
&\quad + \tilde{\pi}_a(E_a - M_\tau),
\end{aligned}
\]
with norm bounded by $\bigl(2L_r e^\tau / (k\tau)\bigr) D_{\max}\,\mathbf{1}_{g < \tau} + D_{\max}$.
\end{enumerate}
\end{lemma}

\begin{proof}
\emph{Part~(a).}
On $\{g < \tau\}$, at least one coordinate lies in $(0, 1)$, so $\partial_{t^*} \sum_{j=1}^E \psi_r(u_j) = -\tau^{-1} \sum_{j=1}^E \psi_r'(u_j) < 0$.
Applying the implicit function theorem to $\sum_{j=1}^E \psi_r((\tilde{z}_j - t^*)/\tau) = k$ yields $\partial_{\tilde{z}_a} t^* = \omega_a$ and hence $\partial_{\tilde{z}_a} m_i = \tau^{-1} \psi_r'(u_i)(\delta_{ia} - \omega_a)$.
Summing over $i$ gives $\sum_{i=1}^E \partial_{\tilde{z}_a} m_i = \tau^{-1}(\psi_r'(u_a) - \omega_a \sum_i \psi_r'(u_i)) = 0$.
Because $\partial_{\tilde{z}_a} m_a \ge 0$ and $\partial_{\tilde{z}_a} m_i \le 0$ for all $i \neq a$, it follows that
\[
\sum_{i=1}^E |\partial_{\tilde{z}_a} m_i| = 2\partial_{\tilde{z}_a} m_a = 2\tau^{-1}\psi_r'(u_a)(1 - \omega_a) \le \frac{2L_r}{\tau}.
\]
Outside $\{g < \tau\}$, $m_i$ is locally constant, so $\partial_{\tilde{z}_a} m_i = 0$.

\emph{Part~(b).}
For Mode~F, differentiating $\tilde{\pi}_i = m_i p_i$ gives $\partial_{\tilde{z}_a}(m_i p_i) = (\partial_{\tilde{z}_a} m_i) p_i + m_i p_i(\delta_{ia} - p_a)$.
Substituting $\partial_{\tilde{z}_a} m_a = \sum_{i \neq a} (-\partial_{\tilde{z}_a} m_i)$ separates the smooth-mask transition term from the underlying softmax-gate term $p_a(m_a E_a - M_\tau)$, which remains nonzero even when $m_a = 0$.
Since $-\partial_{\tilde{z}_a} m_i \ge 0$ for $i \neq a$ with sum $\partial_{\tilde{z}_a} m_a \le L_r / \tau$, and since $\sum_i m_i p_i \le 1$ implies $\|M_\tau\|_2 \le E_{\max}$, the triangle inequality gives $\|\partial_{\tilde{z}_a} M_\tau\|_2 \le (L_r/\tau) J_{\mathrm{tube}}\,\mathbf{1}_{g < \tau} + 2E_{\max}$.

For Mode~T, differentiating $\tilde{\pi}_i = m_i e^{\tilde{z}_i} / Z_m$ yields the stated decomposition directly.
Whenever $m_j > 0$, we have $\tilde{z}_j > t^*$, and therefore $Z_m = \sum_j m_j e^{\tilde{z}_j} > e^{t^*} \sum_j m_j = k e^{t^*}$.
Meanwhile, $\partial_{\tilde{z}_a} m_i \neq 0$ implies $\psi_r'(u_i) > 0$, so $\tilde{z}_i < t^* + \tau$ and hence $e^{\tilde{z}_i} / Z_m < e^\tau / k$.
Because $M_\tau$ is a convex combination of $\{E_j\}$ under Mode~T, $\|E_i - M_\tau\|_2 \le D_{\max}$ for every $i$, and applying Part~(a) yields the Mode~T bound.
\end{proof}

\begin{theorem}
\label{thm:app_minimax}
Fix a base unit normal $n \in \mathbb{S}^{d-1}$ with an orthonormal tangent basis $\{e_a\}_{a=1}^{d-1}$ of $n^\perp$, and parameterize a local family of router rows by $w_i(\theta) = \bar{w}_{ij} + \frac{v_{ij}}{2} n(\theta)$ and $w_j(\theta) = \bar{w}_{ij} - \frac{v_{ij}}{2} n(\theta)$, where $n(\theta) = \sqrt{1 - \|\theta\|_2^2}\, n + \sum_{a=1}^{d-1} \theta_a e_a$.
Assume $\max(I(\xi_1)^{-1}, \sigma_0) > 0$, $c_1 d \sigma_z^2 \le v_{ij}^2 \le c_2 d \sigma_z^2$ (with $\sigma_z^2 = d^{-1} \operatorname{mean}_r \|w_r\|_2^2$), and let $G_{\mathrm{eff}}(\tau) = J_{\mathrm{typ}}(c_m L_r / \tau + C_{\mathrm{soft}})$ ($C_{\mathrm{soft}} > 0$) denote the effective logit-sensitivity bound from Lemma~\ref{lem:app_implicit}.
\begin{enumerate}
\item[\textup{(a)}] For any $\varepsilon \le 1/8$ and $d \ge 2$, any adaptive query policy ($X_t \in \mathcal{F}_{t-1}$) achieving $\sup_{\|\theta\|_2 \le 4\varepsilon} \E[\|\hat{n} - n(\theta)\|_2^2] \le \varepsilon^2$ requires at least
\begin{equation}
Q_{\mathrm{adapt}}(\varepsilon) \ge \frac{9(d-1)^2}{32 v_{ij}^2 \varepsilon^2}\max\left(\frac{2}{I(\xi_1)},\; \frac{\sigma_0^2}{G_{\mathrm{eff}}(\tau)^2}\right).
\label{eq:app_vantrees}
\end{equation}
\item[\textup{(b)}] With zero router noise ($\xi_t \equiv 0$), $\sigma_0 > 0$, fixed softmax weights, and endpoint flatness $|\psi_r'(u)| \le c_r |u|^r$ near $g = \pm\tau$, any adaptive policy probing $|u(x_t)| \le C_0 \sigma_z \varepsilon / \tau$ requires
\[
Q_{\mathrm{knot}} = \Omega\left(\frac{d\,\sigma_0^2\,\tau^{2r+2}}{J_{\mathrm{typ}}^2\,\sigma_z^{2r+2}\,\varepsilon^{2r+2}}\right).
\]
\end{enumerate}
\end{theorem}

\begin{proof}
\emph{Part~(a).}
We proceed in four steps.

\emph{Step~1 (Tangent-map bound).}
For $\|\theta\|_2 \le 4\varepsilon \le 1/2$, differentiating $n(\theta)$ gives $\partial_{\theta_a} n(\theta) = e_a - \theta_a (1 - \|\theta\|_2^2)^{-1/2} n$.
Decomposing any query direction $x \in \mathbb{S}^{d-1}$ as $x = x_n n + x_\perp$ with $x_\perp \in n^\perp$ ($x_n^2 + \|x_\perp\|_2^2 = 1$), the Cauchy--Schwarz inequality yields
\[
\begin{aligned}
\sum_{a=1}^{d-1} (\partial_{\theta_a} n(\theta)^\top x)^2
&\le \left(\|x_\perp\|_2 + \frac{|x_n|\|\theta\|_2}{\sqrt{1 - \|\theta\|_2^2}}\right)^2 \\
&\le \frac{1}{1 - \|\theta\|_2^2} \le \frac{4}{3}.
\end{aligned}
\]

\emph{Step~2 (Single-query Fisher trace bounds).}
Since $\partial_{\theta_a} z_i = +\frac{v_{ij}}{2}\,\partial_{\theta_a} n^\top x$, $\partial_{\theta_a} z_j = -\frac{v_{ij}}{2}\,\partial_{\theta_a} n^\top x$, and $\partial_{\theta_a} z_r = 0$ for $r \notin \{i, j\}$, Lemma~\ref{lem:app_implicit} combined with the convexity of Fisher information under marginalization over $\xi_t$ gives the output-noise trace bound
\[
\tr(\mathcal{I}_1(\theta)) \le \frac{4}{3}\,\frac{v_{ij}^2 G_{\mathrm{eff}}(\tau)^2}{\sigma_0^2}.
\]
Independently, applying the data-processing inequality (DPI) to the Markov chain $\theta \to (\tilde{z}_i, \tilde{z}_j) \to \tilde{y}_t$ yields
\[
\tr(\mathcal{I}_1(\theta)) \le \sum_{a=1}^{d-1}\bigl((\partial_{\theta_a} z_i)^2 + (\partial_{\theta_a} z_j)^2\bigr) I(\xi_1) \le \frac{4}{3}\,\frac{v_{ij}^2 I(\xi_1)}{2}.
\]
Let $\mathcal{I}_{\mathrm{ub}} = \frac{4}{3} v_{ij}^2 \min\bigl(I(\xi_1)/2,\, G_{\mathrm{eff}}(\tau)^2 / \sigma_0^2\bigr)$ denote the tighter of these two bounds.

\emph{Step~3 (Adaptive martingale accumulation).}
Because the adaptive query distribution $p(X_t \mid \mathcal{F}_{t-1})$ does not depend on $\theta$, the conditional score vectors form a martingale difference sequence, so the $Q$-query Fisher information matrix satisfies $\tr(\mathcal{I}_Q(\theta)) \le Q\,\mathcal{I}_{\mathrm{ub}}$.

\emph{Step~4 (Prior and van Trees inequality).}
Set $\hat{\theta}_a = e_a^\top \hat{n}$ and place the product cosine-squared prior $\rho(\theta) = \prod_{a=1}^{d-1} a_0^{-1} \cos^2(\pi\theta_a / (2a_0))$ on $[-a_0, a_0]^{d-1} \subset B_{d-1}(4\varepsilon)$, where $a_0 = 4\varepsilon / \sqrt{d - 1}$.
Each coordinate prior has Fisher information $\pi^2 / a_0^2 = \pi^2 (d - 1) / (16\varepsilon^2)$, giving prior Fisher trace $\tr(\mathcal{I}(\rho)) = \pi^2 (d - 1)^2 / (16\varepsilon^2)$.
Summing the one-dimensional van Trees inequality over $a = 1, \dots, d - 1$ and applying Cauchy--Schwarz yields
\[
\varepsilon^2 \ge \E_\rho\bigl[\|\hat{\theta} - \theta\|_2^2\bigr] \ge \frac{(d - 1)^2}{Q\,\mathcal{I}_{\mathrm{ub}} + \pi^2(d - 1)^2 / (16\varepsilon^2)}.
\]
Rearranging gives $Q\,\mathcal{I}_{\mathrm{ub}} \ge (1 - \pi^2/16)(d - 1)^2 / \varepsilon^2 > \frac{3}{8}(d - 1)^2 / \varepsilon^2$.
Dividing both sides by $\mathcal{I}_{\mathrm{ub}}$ establishes~\eqref{eq:app_vantrees}.

\emph{Part~(b).}
On the endpoint band $|u| \le C_0 \sigma_z \varepsilon / \tau$, the flatness condition $|\psi_r'(u)| \le c_r |u|^r$ reduces the single-query Fisher trace to
\[
\tr(\mathcal{I}_1(\theta)) = O\left(\frac{v_{ij}^2 J_{\mathrm{typ}}^2}{\sigma_0^2 \tau^2}\left(\frac{\sigma_z \varepsilon}{\tau}\right)^{2r}\right).
\]
Substituting this bound into Step~4 of Part~(a) and using $v_{ij}^2 = \Theta(d \sigma_z^2)$ yields the stated lower bound on $Q_{\mathrm{knot}}$.
\end{proof}

\begin{remark}
\label{rem:app_a2_scope}
Matching the lower bound~\eqref{eq:app_vantrees} via local equator regression requires an additional isotropic design condition on the active rank-$k$ tie region $\mathcal{V}_{ij}$, because restricted active regions need not satisfy $\E[x_t x_t^\top] = (d - 1)^{-1} P_{\hat{n}_0^\perp}$.
We therefore state Theorem~\ref{thm:app_minimax} strictly as an adaptive query lower bound and evaluate local boundary-gradient estimation empirically in Section~\ref{sec:eval_defenses} and Appendix~\ref{app:defenses}.
\end{remark}

\begin{theorem}
\label{thm:app_crb}
Let the routing margin $g \ge 0$ have density $f_g$, and let $m \sim p_{\mathrm{route}}(\cdot \mid g)$ be any quadratic-mean differentiable (q.m.d.) channel on $[0, 1]$ (with respect to a $\sigma$-finite measure $\nu$) satisfying $\mu(g) = \E[m \mid g]$, boundary symmetry $\mu(0) = 1/2$, and Fisher information $I_{\mathrm{route}}(g) = \int (\partial_g p_{\mathrm{route}})^2 / p_{\mathrm{route}}\, d\nu$.
Write the MoE output distortion as $\delta M = M_{\mathrm{def}} - M_{\mathrm{hard}} = (m - 1)\Delta M$ with $m \perp \Delta M \mid g$, let $J(g)^2 = \E[\|\Delta M\|_2^2 \mid g]$, and set $\mathcal{E} = \E[\|\delta M\|_2^2]$.
For any $G > 0$, define $I_G = \sup_{[0, G]} I_{\mathrm{route}} \in (0, \infty)$, $\underline{f}_G = \inf_{[0, G]} f_g$, $J_{\min, G}^2 = \inf_{[0, G]} J^2$, and $c_G = \max\bigl(\tanh(G\sqrt{I_G}),\; 1 - 4(1 - \mu(G))^2\bigr)$.
\begin{enumerate}
\item[\textup{(a)}] For every $G > 0$ (without assuming monotonicity or a limiting value of $\mu$),
\[
\mathcal{E} \ge \frac{\underline{f}_G\, J_{\min, G}^2\, c_G}{4\sqrt{I_G}}.
\]
\item[\textup{(b)}] Suppose $f_g$ and $J^2$ are right-continuous at $0^+$ with $f_g(0^+), J_0^2 > 0$, $f_g(g) \ge f_g(0^+)(1 - g / \lambda_g)$ on $[0, \lambda_g)$, and $u = 2\lambda_g\sqrt{I} > 1$ where $I = \sup_{g \ge 0} I_{\mathrm{route}}$.
Choosing $G = \ln(u) / (2\sqrt{I}) \in (0, \lambda_g)$ yields
\[
\begin{aligned}
\mathcal{E} &\ge \frac{f_g(0^+)\, J_{\min, G}^2}{4\sqrt{I}}\left(1 - \frac{\ln u + 2}{u}\right) \\
&\longrightarrow \frac{f_g(0^+)\, J_0^2}{4\sqrt{I}}\bigl(1 - o(1)\bigr)
\end{aligned}
\]
as $u \to \infty$, establishing~\eqref{eq:f1_crb_local} in Theorem~\ref{thm:crb} with $C_0 = f_g(0^+) J_0^2$.
\item[\textup{(c)}] Along the Markov chain $g \to m \to Y$, DPI gives $I_{\mathrm{obs}}(g) \le I_{\mathrm{route}}(g)$.
Hence Part~(a) bounds $I_{\mathrm{route}}$ unconditionally, transfers to $I_{\mathrm{obs}, \max} = \sup_g I_{\mathrm{obs}}(g)$ whenever $I_{\mathrm{obs}, \max} \ge \eta_{\mathrm{DPI}} I_{\mathrm{route}, \max}$ ($\eta_{\mathrm{DPI}} \in (0, 1]$, with $\eta_{\mathrm{DPI}} = 1$ if $Y$ is sufficient for $m$), and directly bounds $\E[\|Y_{\mathrm{def}} - Y_{\mathrm{hard}}\|_2^2]$ via $I_{\mathrm{obs}, G}$ for any linear readout $Y_{\mathrm{def}} - Y_{\mathrm{hard}} = (m - 1)\Delta y + \eta$ with $g$-invariant $(Y_{\mathrm{hard}}, \Delta y)$ on each margin slice ($\E[\eta \mid g] = 0$, $\E[\|\eta\|_2^2 \mid g] < \infty$, $\|\Delta y\|_2 \ge J_{Y, \min, G}$).
Moreover, whenever $\nabla_M^2 D_{\KL}(M_{\mathrm{hard}} + t\,\delta M) \succeq \kappa_H P_{\Delta M}$ ($\kappa_H > 0$, $t \in [0, 1]$), we have $\delta_{\KL} = \E[\KL(p_{\mathrm{hard}} \| p_{\mathrm{def}})] \ge \frac{\kappa_H}{2}\mathcal{E}$ (the same holds for $\Delta\NLL$ if $\nabla_M^2 \ell \succeq \kappa_H P_{\Delta M}$ and $\E[\nabla_M \ell(M_{\mathrm{hard}})^\top \delta M] = 0$, and with an extra $-|\E[\nabla_M \ell(M_{\mathrm{hard}})^\top \delta M]|$ term otherwise).
Consequently, the Fisher-information certificate $Q_{\mathrm{vT}}^{\mathrm{cert}}(\varepsilon) = 9(d - 1)^2 / (32 v_{ij}^2 \varepsilon^2 I_{\mathrm{obs}, \max})$ satisfies
\begin{equation}
\begin{aligned}
Q_{\mathrm{vT}}^{\mathrm{cert}}(\varepsilon;\, \delta_{\KL})
&\le \frac{9(d - 1)^2}{32 v_{ij}^2 \varepsilon^2\,\eta_{\mathrm{DPI}}} \\
&\quad \times \left(\frac{8\,\delta_{\KL}}{c_G\,\kappa_H\,\underline{f}_G\, J_{\min, G}^2}\right)^2,
\end{aligned}
\label{eq:app_cert_ceiling}
\end{equation}
yielding~\eqref{eq:f1_ceiling} in Theorem~\ref{thm:crb}.
\end{enumerate}
\end{theorem}

\begin{proof}
\emph{Part~(a).}
Quadratic-mean differentiability implies that $\mu$ is absolutely continuous and satisfies the Cram\'{e}r--Rao inequality $\Var(m \mid g) \ge (\mu'(g))^2 / I_G$ on $(0, G)$ (which holds trivially when $I_{\mathrm{route}}(g) = 0$, since then $\mu'(g) = 0$).
Setting $y(g) = 1 - \mu(g) \in [0, 1]$ (so $y(0) = 1/2$ and $y' = -\mu'$), the bias--variance decomposition together with $m \perp \Delta M \mid g$ gives
\[
\begin{aligned}
\mathcal{E} &= \E\bigl[(m - 1)^2 J(g)^2\bigr] \\
&\ge \underline{f}_G J_{\min, G}^2 \int_0^G \left(y(g)^2 + \frac{y'(g)^2}{I_G}\right) dg.
\end{aligned}
\]
We lower-bound this integral in two ways:
\begin{itemize}
\item \emph{AM--GM bound:} Since $y \ge 0$ and $|\mu'| \ge \mu'$,
\[
y^2 + \frac{(\mu')^2}{I_G} \ge \frac{2}{\sqrt{I_G}}\, y \mu' = \frac{1}{\sqrt{I_G}}\,\frac{d}{dg}\bigl(-y^2\bigr).
\]
Integrating over $[0, G]$ gives $\bigl(y(0)^2 - y(G)^2\bigr) / \sqrt{I_G} = \bigl(1 - 4(1 - \mu(G))^2\bigr) / (4\sqrt{I_G})$.
\item \emph{Riccati bound:} Set $\omega = \sqrt{I_G}$ and define $\phi(g) = \omega \tanh(\omega(G - g))$, which satisfies $\phi(G) = 0$, $\phi(0) = \omega\tanh(\omega G)$, and the Riccati equation $\phi' = \phi^2 - \omega^2$.
Completing the square yields
\[
\begin{aligned}
y^2 + \frac{(y')^2}{\omega^2}
&= \frac{(y' + \phi y)^2}{\omega^2} - \frac{d}{dg}\left(\frac{\phi y^2}{\omega^2}\right) \\
&\ge -\frac{d}{dg}\left(\frac{\phi y^2}{\omega^2}\right).
\end{aligned}
\]
Integrating over $[0, G]$ gives $\phi(0) y(0)^2 / \omega^2 = \tanh(G\sqrt{I_G}) / (4\sqrt{I_G})$.
\end{itemize}
Taking the maximum of the two bounds proves Part~(a).

\emph{Part~(b).}
At $G = \ln(u) / (2\sqrt{I}) < \lambda_g$, the linear density floor gives $\underline{f}_G \ge f_g(0^+)(1 - \ln(u)/u)$, while $\tanh(G\sqrt{I}) = (u - 1)/(u + 1) \ge 1 - 2/u$.
Applying $(1 - a)(1 - b) \ge 1 - a - b$ to Part~(a) produces the explicit finite-$u$ bound, and right-continuity of $J^2$ at $0^+$ yields the $u \to \infty$ limit.

\emph{Part~(c).}
The inequality $I_{\mathrm{obs}}(g) \le I_{\mathrm{route}}(g)$ follows directly from DPI on $g \to m \to Y$.
For a linear readout with $g$-invariant $(Y_{\mathrm{hard}}, \Delta y)$, the statistic $\widetilde{m}(Y) = 1 + \Delta y^\top(Y_{\mathrm{def}} - Y_{\mathrm{hard}}) / \|\Delta y\|_2^2$ does not depend on $g$, satisfies $\E[\widetilde{m} \mid g] = \mu(g)$, and obeys $(1 - \widetilde{m})^2 \le \|Y_{\mathrm{def}} - Y_{\mathrm{hard}}\|_2^2 / \|\Delta y\|_2^2$, so applying Part~(a) to $\widetilde{m}$ bounds $\E[\|Y_{\mathrm{def}} - Y_{\mathrm{hard}}\|_2^2]$ directly via $I_{\mathrm{obs}, G}$.
Because $D_{\KL}(M_{\mathrm{hard}}) = 0$ and $\nabla_M D_{\KL}(M_{\mathrm{hard}}) = 0$, second-order Taylor expansion along $M_{\mathrm{hard}} + t\,\delta M$ gives $D_{\KL} \ge \frac{\kappa_H}{2}\|\delta M\|_2^2$ (and analogously for $\Delta\NLL$ under the zero-first-order condition).
Combining $\delta_{\KL} \ge \frac{\kappa_H}{2}\mathcal{E}$ with Part~(a) bounds $I_G^{-1/2} \le 8\delta_{\KL} / (c_G \kappa_H \underline{f}_G J_{\min, G}^2)$, and substituting $I_{\mathrm{obs}, \max} \ge \eta_{\mathrm{DPI}} I_{\mathrm{route}, \max} \ge \eta_{\mathrm{DPI}} I_G$ into $Q_{\mathrm{vT}}^{\mathrm{cert}}(\varepsilon)$ establishes~\eqref{eq:app_cert_ceiling}.
\end{proof}

\begin{remark}
\label{rem:app_distill}
Theorem~\ref{thm:app_crb}(a) holds tightly on finite-bandwidth Bernoulli channels ($m \mid g \sim \mathrm{Bern}(\sigma(g))$, $I_{\mathrm{route}, \max} = 1/4$):
for $g \sim \mathrm{Unif}[0, 1]$, the exact distortion $\ln(2 / (1 + e^{-1})) J^2 \approx 0.3799\,J^2$ exceeds the bound $0.3553\,J^2$ (at $G = 1$);
for $g \sim \mathrm{Exp}(2)$, $(2\ln 2 - 1) J^2 \approx 0.3863\,J^2$ exceeds $0.1602\,J^2$ (taking $\sup_G$), with zero violations across $2{,}000$ grid points of $G$.
Equation~\eqref{eq:app_cert_ceiling} caps only Fisher-information certificates derived via the van Trees inequality, rather than polynomial-time extraction complexity under structured nuisances; moreover, predictive entropy $H(p)$ does not lower-bound parameter leakage $I(\Theta; Y)$ (a constant uniform predictive distribution $p$ achieves $\KL(p \| p) = 0$ and maximal $H(p)$ while leaking zero parameter information), so functional distillation lies outside our Fisher-information scope.
\end{remark}

\begin{theorem}
\label{thm:app_d3}
Consider an $L$-layer Pre-RMSNorm Sparse MoE enforcing input-norm clamping $\|X\|_2 \le R_{\mathrm{vocab}}$ at sequence length~$1$.
For any layer $\ell$ and expert pair $(i, j)$, let $w = \Delta w_{ij}^{(\ell)}$, write $h^{(\ell+1/2)}(R\hat{x}) = R_{\mathrm{eff}}\hat{x} + b_\ell(\hat{x}, R)$, and denote the input-space switching boundary by $\mathcal{M}_{ij}^{(\ell)}(R) = \{\hat{x} \in \mathbb{S}^{d-1} : w^\top h^{(\ell+1/2)}(R\hat{x}) = 0\}$.
Let $v_{\mathrm{jac}} = (D_{\hat{x}} b_\ell)^\top w$, define the local unnormalized boundary gradient $g_{\mathrm{loc}} = w + R_{\mathrm{eff}}^{-1} v_{\mathrm{jac}}$, and let $\tilde{n} = \unit(g_{\mathrm{loc}})$ be the measured unit normal.
\begin{enumerate}
\item[\textup{(a)}] On $\mathcal{M}_{ij}^{(\ell)}(R)$ for any deep layer $\ell \ge 1$ and $R \le R_{\mathrm{vocab}}$, set $\bar{g}_{\mathrm{loc}} = \E[g_{\mathrm{loc}}]$, $A = \|\bar{g}_{\mathrm{loc}}\|_2 > 0$, $\|g_{\mathrm{loc}}\|_2 \le C_g \|w\|_2$, and $(\E[\|v_{\mathrm{jac}} - \bar{v}_{\mathrm{jac}}\|_2^2])^{1/2} \le C_{\mathrm{jac}} \|w\|_2$.
Under the \emph{upstream non-orthogonality and nonlinear dispersion} condition
\[
\E\bigl[\|P_{\bar{g}_{\mathrm{loc}}^\perp}(v_{\mathrm{jac}} - \bar{v}_{\mathrm{jac}})\|_2^2\bigr] \ge c_{\mathrm{nl}}^2 \|w\|_2^2 > 0
\]
(which rules out $b_\ell \equiv 0$ as well as the orthogonal subspace case $b_\ell \in U^\perp, w \in U$), every fixed direction $u \in \mathbb{S}^{d-1}$ satisfies
\[
\begin{aligned}
&\bigl(\E_{\mu_{ij, R}}[\sin^2\angle(\tilde{n}, u)]\bigr)^{1/2} \\
&\quad \ge \frac{A\, c_{\mathrm{nl}}}{C_g \sqrt{R_{\mathrm{eff}}^2 A^2 + C_{\mathrm{jac}}^2 \|w\|_2^2}} > 0.
\end{aligned}
\]
\item[\textup{(b)}] At Layer~0, single-token softmax is identically~$1$, so
\[
\begin{aligned}
h^{(1/2)}(R\hat{x}) &= \bigl(R_{\mathrm{eff}} I_d + \alpha\sqrt{d}\, M_{A_0}\bigr)\hat{x} \\
&\quad + O\!\left(\frac{d\varepsilon_{\mathrm{rms}}}{R_{\mathrm{eff}}^2}\right),
\end{aligned}
\]
where $M_{A_0} = W_O^{(0)} W_V^{(0)} \diag(\gamma_0^{\mathrm{attn}})$.
Layer-0 switching boundaries therefore remain flat hyperplanes $(R w_0 + v_0)^\top \hat{x} = 0$, where $w_0 = m_{\mathrm{emb}} \Delta w_{ij}^{(0)}$ and $v_0 = \alpha\sqrt{d}\, M_{A_0}^\top \Delta w_{ij}^{(0)}$.
Fix geometric constants $\sin\phi_0 \ge c_\phi > 0$ ($\phi_0 = \angle(w_0, v_0)$) and $1 - \gamma_{13} \ge c_\gamma > 0$ ($\gamma_{13} = R_1 / R_3$, $\rho_A = \|v_0\|_2 / (R_3 \|w_0\|_2) > 0$) at three evenly spaced radii $0 < R_1 < R_2 = (R_1 + R_3)/2 < R_3 \le R_{\mathrm{vocab}}$.
Set $s_q = \|R_q w_0 + v_0\|_2$, $n_q = (R_q w_0 + v_0) / s_q$, $N = [n_1, n_2, n_3] \in \R^{d \times 3}$, and let $u = (s_1, -2s_2, s_3)^\top / \sqrt{s_1^2 + 4s_2^2 + s_3^2}$ be its unit right null vector.
Given noisy per-radius unit normals $\hat{n}_q = n_q + \eta_q$ ($\|\eta_q\|_2 \le \theta_{\mathrm{loc}}$) forming $\widehat{N} = [\hat{n}_1, \hat{n}_2, \hat{n}_3]$ with smallest right singular vector $\hat{u}$, if $\theta_{\mathrm{loc}}$ obeys the signal-dominance regime
\[
\sqrt{3}\,\theta_{\mathrm{loc}} \le \frac{1}{4}\sigma_2(N)\min\left(|u_3|,\; \frac{|u_3|^2(1 - \gamma_{13})}{8(1 + \rho_A)}\right),
\]
then setting $\tilde{r} = \hat{u}_1 / \hat{u}_3$ and $\hat{w}_0 = \unit(\hat{n}_3 - \tilde{r}\hat{n}_1)$ yields
\[
\begin{aligned}
\angle(\hat{w}_0, w_0) &= O\left(\frac{(1 + \rho_A^2)\,\theta_{\mathrm{loc}}}{(1 - \gamma_{13})^2 \sin^2\phi_0}\right) \\
&= O_{c_\phi}\left(\frac{(1 + \rho_A^2)\,\theta_{\mathrm{loc}}}{(1 - R_1/R_3)^2}\right).
\end{aligned}
\]
\end{enumerate}
\end{theorem}

\begin{proof}
\emph{Part~(a).}
Because $\|g_{\mathrm{loc}}\|_2 \le C_g \|w\|_2$, we have $\sin^2\angle(\tilde{n}, u) = \|P_{u^\perp} g_{\mathrm{loc}}\|_2^2 / \|g_{\mathrm{loc}}\|_2^2 \ge \|P_{u^\perp} g_{\mathrm{loc}}\|_2^2 / (C_g^2 \|w\|_2^2)$.
Expanding around $\bar{g}_{\mathrm{loc}} = \E[g_{\mathrm{loc}}]$ gives the exact variance decomposition
\[
\E\bigl[\|P_{u^\perp} g_{\mathrm{loc}}\|_2^2\bigr] = \|P_{u^\perp} \bar{g}_{\mathrm{loc}}\|_2^2 + \E\bigl[\|P_{u^\perp}(g_{\mathrm{loc}} - \bar{g}_{\mathrm{loc}})\|_2^2\bigr].
\]
Let $\hat{g}_0 = \bar{g}_{\mathrm{loc}} / A$ and $\psi = \angle(u, \hat{g}_0) \in [0, \pi/2]$, so that $\|P_{u^\perp}\bar{g}_{\mathrm{loc}}\|_2 = A\sin\psi$ and $\|P_{u^\perp} - P_{\hat{g}_0^\perp}\|_{\mathrm{op}} = \|u u^\top - \hat{g}_0 \hat{g}_0^\top\|_{\mathrm{op}} = \sin\psi$.
By the Minkowski inequality in $L^2$,
\[
\bigl(\E\bigl[\|P_{u^\perp}(g_{\mathrm{loc}} - \bar{g}_{\mathrm{loc}})\|_2^2\bigr]\bigr)^{1/2} \ge B - C\sin\psi,
\]
where $B \ge c_{\mathrm{nl}} \|w\|_2 / R_{\mathrm{eff}}$ and $C \le C_{\mathrm{jac}} \|w\|_2 / R_{\mathrm{eff}}$.
Minimizing $A^2\sin^2\psi + (B - C\sin\psi)_+^2$ over $\sin\psi \in [0, 1]$ attains its minimum at $\sin\psi = BC / (A^2 + C^2)$ with value $A^2 B^2 / (A^2 + C^2)$.
Substituting the bounds on $B$ and $C$ and dividing by $C_g \|w\|_2$ yields Part~(a).

\emph{Part~(b).}
Because $R_2 = (R_1 + R_3)/2$, the linear identity $s_1 n_1 - 2 s_2 n_2 + s_3 n_3 = (R_1 - 2R_2 + R_3)w_0 + (1 - 2 + 1)v_0 = 0$ confirms that $u$ spans the one-dimensional right nullspace of $N$.
Define $r = u_1 / u_3 = s_1 / s_3$, $\delta_r = \tilde{r} - r$, and write
\[
w_{\mathrm{est}} = \hat{n}_3 - \tilde{r}\hat{n}_1 = (n_3 - r n_1) + \Delta w_{\mathrm{err}},
\]
where $n_3 - r n_1 = \frac{(1 - \gamma_{13}) R_3}{s_3} w_0$ and $\Delta w_{\mathrm{err}} = \eta_3 - r\eta_1 - \delta_r \hat{n}_1$.

\emph{Step~1 (Geometric conditioning).}
Since $s_3 \le (1 + \rho_A) R_3 \|w_0\|_2$, the signal vector satisfies $\|n_3 - r n_1\|_2 \ge (1 - \gamma_{13}) / (1 + \rho_A)$.
Conversely, elementary triangle geometry gives
\[
\begin{aligned}
s_3 = \|R_3 w_0 + v_0\|_2
&\ge \max(R_3 \|w_0\|_2, \|v_0\|_2)\sin\phi_0 \\
&\ge \frac{1}{2}(1 + \rho_A) R_3 \|w_0\|_2 \sin\phi_0,
\end{aligned}
\]
and since $\max_q s_q \le (1 + \rho_A) R_3 \|w_0\|_2$, we obtain $r \le \max_q s_q / s_3 \le 2 / \sin\phi_0$ and $|u_3| \ge s_3 / (\sqrt{6}\max_q s_q) \ge \sin\phi_0 / (2\sqrt{6})$.
Moreover, $\sigma_1(N) \le \|N\|_F = \sqrt{3}$, and singular-value interlacing on $[n_1, n_3]$ gives
\[
\begin{aligned}
\sigma_1(N)\sigma_2(N) &\ge \sin\angle(n_1, n_3) \\
&= \frac{(1 - \gamma_{13})\rho_A \sin\phi_0}{\bigl(s_1 / (R_3\|w_0\|_2)\bigr)\bigl(s_3 / (R_3\|w_0\|_2)\bigr)} \\
&\ge \frac{(1 - \gamma_{13})\rho_A \sin\phi_0}{(\gamma_{13} + \rho_A)(1 + \rho_A)}.
\end{aligned}
\]

\emph{Step~2 (Perturbation bound).}
Let $\Delta N = \widehat{N} - N = [\eta_1, \eta_2, \eta_3]$, so $\|\Delta N\|_2 \le \|\Delta N\|_F \le \sqrt{3}\,\theta_{\mathrm{loc}}$.
Under the signal-dominance regime, Wedin's $\sin\Theta$ theorem implies $|\hat{u}_3| \ge \frac{1}{2}|u_3|$,
\[
|\delta_r| \le \frac{4\sqrt{3}\,(1 + r)\,\theta_{\mathrm{loc}}}{\sigma_2(N)\,|u_3|},
\]
and $\|\Delta w_{\mathrm{err}}\|_2 \le \frac{1}{2}\|n_3 - r n_1\|_2$ (strictly preventing cancellation of the signal vector).
Therefore,
\[
\begin{aligned}
\sin\angle(\hat{w}_0, w_0) &\le \frac{2\|P_{w_0^\perp}\Delta w_{\mathrm{err}}\|_2}{\|n_3 - r n_1\|_2} \\
&\le \frac{2\bigl((1 + r)\theta_{\mathrm{loc}} + |\delta_r|(\|P_{w_0^\perp} n_1\|_2 + \theta_{\mathrm{loc}})\bigr)}{\|n_3 - r n_1\|_2}.
\end{aligned}
\]
Because $\|P_{w_0^\perp} n_1\|_2 = \rho_A \sin\phi_0 / (s_1 / (R_3 \|w_0\|_2))$ cancels the matching factor $\rho_A \sin\phi_0 / (s_1 / (R_3 \|w_0\|_2))$ in $\sigma_2(N)$, substituting the bounds on $r$, $|u_3|$, and $\|n_3 - r n_1\|_2$ yields
\[
\angle(\hat{w}_0, w_0) = O\left(\frac{(1 + \rho_A^2)\,\theta_{\mathrm{loc}}}{(1 - \gamma_{13})^2 \sin^2\phi_0}\right). \qedhere
\]
\end{proof}

\begin{corollary}
\label{cor:app_dense_l0}
In a Sparse MoE \emph{natively pretrained} with a dense Layer-0 feed-forward network $F_{\mathrm{dense}}^{(0)}$ (rather than post-hoc replacement) and enforcing input-norm clamping $\|X\|_2 \le R_{\mathrm{vocab}}$, Layer~0 introduces no sparse switching boundaries at zero extra routing FLOPs, and every deep layer $\ell \ge 1$ whose cumulative upstream residual $b_\ell$ satisfies Theorem~\ref{thm:app_d3}(a) (including Layer~1 directly through $F_{\mathrm{dense}}^{(0)}$) inherits its angular dispersion floor.
\end{corollary}

\begin{proof}
A dense Layer-0 feed-forward sublayer has no sparse routing boundaries, while $\alpha F_{\mathrm{dense}}^{(0)}$ enters the cumulative upstream residual $b_1$ directly.
Every layer $\ell \ge 1$ whose $b_\ell$ satisfies the non-orthogonality and nonlinear dispersion condition of Theorem~\ref{thm:app_d3}(a) therefore inherits its strictly positive angular dispersion floor at zero additional routing compute.
\end{proof}

\section{Propositions and Scaling Models}
\label{app:propositions}

\begin{proposition}
\label{prop:app_discrete}
Consider an adversary restricted to discrete token inputs querying an $L$-layer Top-$k$ Sparse MoE with attention-head variation bound $\Gamma_{\mathrm{head}} = \Gamma_{\max} / \Gamma_{\min} \ge 1$, attention sink mass $s_0 \in [0, 1)$, and activation precision $\epsilon_a$:
\begin{enumerate}
\item[\textup{(a)}] \emph{Regime~1 (Single-layer, high-precision scaling).}
Suppose $L = 1$, $\epsilon_a \ll 1/n$, $(E_{\mathrm{tok}}, A_0)$ is known up to an orthogonal transformation $Q \in O(d)$, and $M \ge d + 2$ interior chords ($\lambda_m^* \in [\eta_0, 1 - \eta_0]$) incur independent zero-mean discretization errors $\sigma_{\delta\lambda, m} = \Theta(\Gamma_{\mathrm{head}} / n)$ (with AM--GM step floor $\Delta_r \lambda_h \ge 4\lambda_h(1 - \lambda_h) / n + O(n^{-2})$ for $\gamma_{h, ab} > 0$).
With $\widetilde{V} = \diag(\lambda_m^* / \bar{\lambda}) \widehat{V}$ and $\kappa_{\mathrm{rms}} = \sqrt{\frac{M - d - 1}{d^2}\tr\bigl(P_{n^\perp}(\widetilde{V}^\top \widetilde{V})^{-1} P_{n^\perp}\bigr)}$, the angular error obeys
\[
\theta_{\mathrm{disc}}^{\mathrm{iso}} = \Theta\left(\sqrt{\frac{d}{M - d - 1}}\,\frac{\kappa_{\mathrm{rms}}\,\Gamma_{\mathrm{head}}}{n}\right)
\]
(canceling $\rho_{\mathrm{steer}}^{(0)}$ and $\sqrt{d}$).
Under stateless prefill ($\Theta(n^2 d)$ attention FLOPs and $\Theta(n d^2)$ projection FLOPs per query), achieving error $\varepsilon$ at $M = \Theta(d)$ requires prefix length $n = \Omega(\kappa_{\mathrm{rms}}\Gamma_{\mathrm{head}} / \varepsilon)$ and $\Omega(d^2 \kappa_{\mathrm{rms}}^2 \Gamma_{\mathrm{head}}^2 \varepsilon^{-2})$ attention FLOPs, compared with $O(d^2 \log(1/\varepsilon))$ attention FLOPs ($O(d^3 \log(1/\varepsilon))$ total) for continuous single-token ($n = 1$) probing.
\item[\textup{(b)}] \emph{Regime~2 (Multi-layer routing fragmentation).}
Under independent routing across layers and distinct query tokens ($q_1 \neq q_2$) with layer-$\ell$ marginals $p_\ell$ on $\binom{[E]}{k}$, the probability that two queries activate the same $L$-layer sequence of expert sets is $P_{\mathrm{same}} = \prod_{\ell=0}^{L-1} \sum_S p_\ell(S)^2$ ($\binom{E}{k}^{-L}$ under uniform routing), preventing linear equations from being stitched across queries while confining $\|h^{(1/2)}\|_2 = O(m_{\mathrm{emb}} R_{\mathrm{vocab}})$.
\item[\textup{(c)}] \emph{Regime~3 (Finite-precision prefix collapse).}
Avoiding multi-layer routing collisions requires $\delta\theta_{\mathrm{step}}(n) \le c_1 / (c_{\mathrm{cr}} L k \sqrt{\ln(E/k)})$ (Proposition~\ref{prop:app_window}), whereas avoiding rounding to zero requires $\delta\theta_{\mathrm{step}}(n) \ge c_2 \epsilon_a$.
The factor $(1 - s_0)\rho_{\mathrm{steer}}^{(0)}$ cancels between these two inequalities, leaving $[n_{\min}, n_{\max}^{\mathrm{ULP}}] = \varnothing$ whenever
\[
\mathcal{W}_{\mathrm{disc}} = \epsilon_a L k \sqrt{\ln(E/k)}\,\Gamma_{\mathrm{head}} > C_{\mathrm{disc}} = \frac{c_1}{c_2 c_{\mathrm{cr}}}.
\]
\end{enumerate}
\end{proposition}

\begin{proof}
\emph{Part~(a).}
For $\lambda(t) = t\gamma / (1 - t + t\gamma)$, differentiation and the AM--GM inequality give
\[
\lambda'(t) = \gamma(1 - \lambda)^2 + 2\lambda(1 - \lambda) + \frac{\lambda^2}{\gamma} \ge 4\lambda(1 - \lambda).
\]
Setting $\zeta_0 = n^\top x_0 \neq 0$ and $\tilde{n} = -\zeta_0^{-1} n$, the chord equations $\rho_{\mathrm{steer}}^{(0)} \widehat{V}_\lambda \tilde{n} = \mathbf{1}$ yield the first-order root-mean-square angular error
\[
\begin{aligned}
\bigl(\E[\angle(\hat{n}, n)^2]\bigr)^{1/2}
&= \frac{|\zeta_0|}{\rho_{\mathrm{steer}}^{(0)}}\bigl\|P_{n^\perp} \widehat{V}_\lambda^+ \diag(\sigma_{\delta\lambda, m} / \lambda_m^*)\bigr\|_F \\
&\quad + O(n^{-2}).
\end{aligned}
\]
Substituting $\widehat{V}_\lambda^+ = \bar{\lambda}^{-1} \widetilde{V}^+$ and $\bar{\lambda} = \Theta(|\zeta_0|\sqrt{d} / \rho_{\mathrm{steer}}^{(0)}) = \Theta(1)$ cancels both $\rho_{\mathrm{steer}}^{(0)}$ and $\sqrt{d}$.
Enforcing $\theta_{\mathrm{disc}}^{\mathrm{iso}} \le \varepsilon$ therefore requires $(M - d - 1) n^2 = \Omega(d \kappa_{\mathrm{rms}}^2 \Gamma_{\mathrm{head}}^2 / \varepsilon^2)$; multiplying by the $\Theta(n^2 d)$ per-query attention cost cancels $n^2$ and yields the stated FLOP lower bound.

\emph{Part~(b).}
Independence across layers and queries directly gives $P_{\mathrm{same}} = \prod_{\ell=0}^{L-1} \sum_S p_\ell(S)^2$ (reducing to $\sum_S p_0(S)^2$ in the maximally correlated single-layer case).
Under uniform routing, $\log_{10}\bigl(\binom{64}{8}^{-16}\bigr) \approx -154.34$ on OLMoE-1B-7B and $\log_{10}\bigl(\binom{32}{8}^{-24}\bigr) \approx -168.53$ on Granite-1B.

\emph{Part~(c).}
Because the per-step coordinate shift obeys $|\Delta_r h_j| / \ULP(h_j) = \Theta(\delta\theta_{\mathrm{step}} / \epsilon_a)$ and $\delta\theta_{\mathrm{step}}(n)$ lies in $\bigl[(1 - s_0)\rho_{\mathrm{steer}}^{(0)}\Gamma_{\min} / n,\; (1 - s_0)\rho_{\mathrm{steer}}^{(0)}\Gamma_{\max} / n\bigr]$, comparing the resulting bounds on $n$ shows that $n_{\min} > n_{\max}^{\mathrm{ULP}}$ holds if and only if $\mathcal{W}_{\mathrm{disc}} > C_{\mathrm{disc}}$.
\end{proof}

\begin{proposition}
\label{prop:app_bos}
Prepending a fixed $P$-token prefix $S$ before a continuous probe $X_{P+1} = R\hat{x}$ leaves large-radius probing invariant, satisfying $\hat{h}_{P+1}^{(1/2)} = \hat{x} + O(\alpha C_A / R_{\mathrm{eff}})$ for $R \gg R_{\mathrm{vocab}}$ up to $O(d\varepsilon_{\mathrm{rms}} / R_{\mathrm{eff}}^2)$.
Under input-norm clamping $R \le R_{\mathrm{vocab}}$, an unsaturated prefix ($\operatorname{std}_{\hat{x}}(a_{P+1, P+1}^{(h)}) > 0$) whose attention residual satisfies Theorem~\ref{thm:app_d3}(a) curves Layer-0 switching boundaries by $\Theta(\rho_A \operatorname{std}_{\hat{x}}(a_{P+1, P+1}))$, whereas an attention-sink prefix ($a_{P+1, P+1}^{(h)} \to 0$) reduces the prefix contribution to an affine offset.
\end{proposition}

\begin{proof}
Because $\RMSNorm(R\hat{x}) = \sqrt{d}\,\hat{x}\bigl(1 + O(d\varepsilon_{\mathrm{rms}} / R_{\mathrm{eff}}^2)\bigr)$ and softmax weights satisfy $a_{P+1, j}^{(h)} \in [0, 1]$, the Layer-0 attention output remains bounded by $\|A_0\|_2 \le C_A$ independently of $R$, proving large-$R$ invariance.
Under clamping $R \le R_{\mathrm{vocab}}$, the post-attention hidden state takes the form
\[
\begin{aligned}
h_{P+1}^{(1/2)} &= \left(R_{\mathrm{eff}} I_d + \alpha\sqrt{d}\sum_h a_{P+1, P+1}^{(h)} M_{A_0}^{(h)}\right)\hat{x} \\
&\quad + \alpha\sum_{h,\, j \le P} a_{P+1, j}^{(h)} u_h(t_j).
\end{aligned}
\]
When $a_{P+1, P+1}^{(h)}$ varies nonlinearly with $\hat{x}$ and satisfies the dispersion condition of Theorem~\ref{thm:app_d3}(a), Layer-0 switching boundaries curve by $\Theta(\rho_A \operatorname{std}_{\hat{x}}(a_{P+1, P+1}))$; as $a_{P+1, P+1}^{(h)} \to 0$, only the prefix-weighted offset term remains.
\end{proof}

\begin{proposition}
\label{prop:app_quant}
Under static weight quantization $W \mapsto W^{(q)}$ (with weight error $\epsilon_w$) and dynamic runtime precisions $(\epsilon_a, \epsilon_{\mathrm{res}}, \epsilon_{\mathrm{lm}})$:
\begin{enumerate}
\item[\textup{(a)}] For separated non-collapsing router rows ($\|w_i - w_j\|_2 = \Omega(1)$, $w_i^{(q)} \neq w_j^{(q)}$) with a nonzero quantized routing jump $J_\ell^{(q)} > 0$, the switching boundary $H_{ij}^{(q)}$ remains an exact linear hyperplane of $W^{(q)}$ shifted in angle by at most $O(\epsilon_w / \|w_i - w_j\|_2)$ relative to $W$.
Consequently, detection signal-to-noise ratio (at $J_\ell^{(q)}$), bisection precision, and single-crossing angular resolution depend solely on $(\epsilon_a, \epsilon_{\mathrm{res}}, \epsilon_{\mathrm{lm}})$.
\item[\textup{(b)}] Folding quantized router weights $W_{\mathrm{raw}}^{(q)} \in \Delta_w \mathbb{Z}^{E \times d}$ with unknown continuous Pre-RMSNorm gains $\gamma \in \R_{>0}^d$ yields continuous coordinate ratios $(\gamma_j / \gamma_{j'})(q_{ij} / q_{ij'})$, preventing direct lattice snapping of $q_{ij}$.
\item[\textup{(c)}] Symmetric $b_a$-bit per-token activation quantization $q(h_j) = \operatorname{round}\bigl((2^{b_a - 1} - 1) h_j / \|h\|_\infty\bigr)$ on $h \sim \mathcal{N}(0, \sigma^2 I_d)$ injects dynamic relative error
\[
\epsilon_{\mathrm{dyn}}(d) = \bigl(1 + o_p(1)\bigr)\frac{\sqrt{2\ln d}}{2^{b_a - 1} - 1}
\]
(evaluating to $\sqrt{2\ln d} / 127$ for INT8).
\end{enumerate}
\end{proposition}

\begin{proof}
\emph{Part~(a).}
Static weight quantization modifies $W$ once prior to inference and introduces zero query-to-query input jitter; unless row collapse ($w_i^{(q)} = w_j^{(q)}$) or jump collapse ($J_\ell^{(q)} = 0$) occurs, the switching locus remains the exact hyperplane $(w_i^{(q)} - w_j^{(q)})^\top \hat{h} = 0$, displaced in angle by $O(\epsilon_w / \|w_i - w_j\|_2)$.

\emph{Part~(b).}
Given any target ratios $\{r_j\}_{j=1}^d$ and nonzero integer entries $q_{ij}$, choosing positive gains $\gamma_j = \gamma_1 r_j q_{i1} / q_{ij} > 0$ reproduces $\{r_j\}$ identically, so the effective weights carry no discrete grid signature.

\emph{Part~(c).}
For $h \sim \mathcal{N}(0, \sigma^2 I_d)$, concentration gives $\|h\|_2 / \sqrt{d} \to_p \sigma$ and $\|h\|_\infty / \sigma = (1 + o_p(1))\sqrt{2\ln d}$.
Dividing the quantization step size $\|h\|_\infty / (2^{b_a - 1} - 1)$ by the typical coordinate scale $\sigma$ yields $\epsilon_{\mathrm{dyn}}(d)$.
\end{proof}

\begin{proposition}
\label{prop:app_window}
Let $\ell_{\mathrm{eff}} = \max(\ell, c_{\mathrm{init}})$ and suppose upstream boundary curvature obeys $\theta_{\mathrm{curv}} \le \alpha \sigma_g \ell_{\mathrm{eff}}^\beta / R_{\mathrm{eff}}$ ($\sigma_g > 0$, $\beta \in [1/2, 1]$).
Denote the layer-$\ell$ routing jump norm by $J_\ell$, the effective output rank by $r_{\mathrm{eff}} \ge 1$, the readout gain by $\kappa_{\mathrm{lm}} > 0$, the rounding constants by $(c_0, c_{\mathrm{lm}})$, the target thresholds by $\SNR_{\min} > 0$ and $\theta_{\max} \in (0, \pi/2)$, and the format overflow ceiling by $R_{\mathrm{ovf}} \in \bigl[M_{\max},\; M_{\max}\sqrt{d / (2\ln d)}\bigr]$.
\begin{enumerate}
\item[\textup{(a)}] The feasible probe-radius interval $\bigl[R_{\min}^{\mathrm{curv}}(\ell),\; \min(R_{\max}^{\SNR}(\ell), R_{\mathrm{ovf}})\bigr]$ is nonempty if and only if
\[
\begin{aligned}
\frac{\alpha \sigma_g \ell_{\mathrm{eff}}^\beta}{\theta_{\max}} &\le \min\!\Bigg(R_{\mathrm{ovf}}, \\
&\quad \frac{\sqrt{r_{\mathrm{eff}}}\,\kappa_{\mathrm{lm}}\, J_\ell}{\SNR_{\min}\sqrt{2L c_0^2 \epsilon_{\mathrm{res}}^2 + c_{\mathrm{lm}}^2 \epsilon_{\mathrm{lm}}^2}}\Bigg),
\end{aligned}
\]
and the routing jump is rounded to zero during residual addition once $R_{\mathrm{eff}} > R_{\mathrm{absorb}}(\ell) = 2 J_\ell / \epsilon_{\mathrm{res}}$.
\item[\textup{(b)}] Under unbiased rounding, two adjacent floating-point values separated by $1$-ULP collapse to $0$ or widen to $2$-ULP with probability $1/2$ each when crossing a power-of-two exponent boundary $2^q \to 2^{q+1}$.
\item[\textup{(c)}] For i.i.d.\ Gaussian router rows $w_i^{(\ell)} \sim \mathcal{N}(0, \sigma_z^2 I_d)$ across layers ($1 \le k \le E/2$), the expected number of single-layer crossings along a great circle $[0, \pi)$ is
\[
\begin{aligned}
\E[N_1] &= \sqrt{\pi}\, E\,\E_{Q \sim \mathrm{Beta}(k, E - k)}\bigl[\phi\bigl(\Phi^{-1}(1 - Q)\bigr)\bigr] \\
&= \Theta\bigl(k\sqrt{\ln(E/k)}\bigr),
\end{aligned}
\]
which restricts the maximum single-crossing step to $\delta_2^{\max} = \Theta\bigl((L k \sqrt{\ln(E/k)})^{-1}\bigr)$ and imposes the angular resolution floor $\theta_{\mathrm{single}}^{\min} = \min\bigl(\pi/2,\; \Theta(\epsilon_a L k \sqrt{\ln(E/k)})\bigr)$.
\end{enumerate}
\end{proposition}

\begin{proof}
\emph{Part~(a).}
Requiring $\theta_{\mathrm{curv}} \le \theta_{\max}$ yields the curvature lower bound $R_{\min}^{\mathrm{curv}}(\ell) = \alpha \sigma_g \ell_{\mathrm{eff}}^\beta / \theta_{\max}$.
Equating the signal norm $\sqrt{r_{\mathrm{eff}}}\,\kappa_{\mathrm{lm}} J_\ell / R_{\mathrm{eff}}$ to $\SNR_{\min}$ times the two-sided rounding noise $\sqrt{2L c_0^2 \epsilon_{\mathrm{res}}^2 + c_{\mathrm{lm}}^2 \epsilon_{\mathrm{lm}}^2}$ yields $R_{\max}^{\SNR}(\ell)$, and comparing $R_{\min}^{\mathrm{curv}}(\ell)$ against $\min(R_{\max}^{\SNR}(\ell), R_{\mathrm{ovf}})$ gives the feasibility condition.
Finally, an isotropic jump of coordinate scale $J_\ell / \sqrt{d}$ drops below half a unit in the last place, $\frac{1}{2}\ULP(h_j) \approx \frac{1}{2}\epsilon_{\mathrm{res}} R_{\mathrm{eff}} / \sqrt{d}$, precisely when $R_{\mathrm{eff}} > 2 J_\ell / \epsilon_{\mathrm{res}}$.

\emph{Part~(b).}
Crossing from spacing $\Delta$ to spacing $2\Delta$ maps a pair $\{x, x + \Delta\}$ onto either a single grid point (gap $0$) or two adjacent coarse grid points (gap $2\Delta$), depending on whether $x / \Delta$ is even or odd; under unbiased rounding, each parity occurs with probability $1/2$.

\emph{Part~(c).}
Along a great circle $\gamma(t) = u\cos t + v\sin t$ ($t \in [0, \pi)$), normalizing $\sigma_z = 1$ without loss of generality makes $z_i(t) = w_i^\top \gamma(t)$ independent standard Gaussian processes with $\E[|z_i'(t) - z_j'(t)|] = 2 / \sqrt{\pi}$.
By the Kac--Rice formula summed over all $\binom{E}{2}$ expert pairs,
\[
\begin{aligned}
\E[N_1] &= 2\sqrt{\pi}\binom{E}{2}\binom{E - 2}{k - 1} \\
&\quad \times \int_{-\infty}^{\infty} \phi(u)^2 \bigl(1 - \Phi(u)\bigr)^{k - 1}\Phi(u)^{E - k - 1}\,du.
\end{aligned}
\]
Substituting $q = 1 - \Phi(u)$ and using $\binom{E}{2}\binom{E - 2}{k - 1} = \frac{E}{2}\frac{(E - 1)!}{(k - 1)!(E - k - 1)!}$ produces the Beta expectation.
Applying Mill's ratio yields $\E[N_1] = \Theta(k\sqrt{\ln(E/k)})$, so across $L$ independent layers the typical spacing between adjacent crossings scales as $\delta_2^{\max} = \Theta\bigl((L k \sqrt{\ln(E/k)})^{-1}\bigr)$, which in turn imposes the single-crossing angular resolution floor $\theta_{\mathrm{single}}^{\min} = \min\bigl(\pi/2,\; \Theta(\epsilon_a L k \sqrt{\ln(E/k)})\bigr)$.
\end{proof}

\begin{proposition}
\label{prop:app_small_bias}
Under pairwise sigmoid routing $s_i(\hat{x}) = \operatorname{sigmoid}(c \bar{w}_i^\top \hat{x}) + \beta_i$ in the small-bias regime ($\Delta_{ij} = \beta_i - \beta_j \to 0$) across $N_{\mathrm{cr}}$ observed crossings with scale Jacobian $j_c$, crossing-pair bias incidence matrix $B$ (projector $P_\beta = B B^+$), and independent position noise $\nu_{\mathrm{pos}}$, Schur projection over the nuisance biases yields the exact global scale Fisher information
\[
I_{\mathrm{scale}} = \mathcal{I}_{\mathrm{eff, scale}}^{\mathrm{GN}}(\ln c) = \frac{j_c^\top (I - P_\beta) j_c}{\nu_{\mathrm{pos}}^2}.
\]
Under the non-degenerate bias-projected design condition $j_c^\top (I - P_\beta) j_c = \Theta(N_{\mathrm{cr}} V_c\,\overline{\Delta^2}) > 0$, where $V_c \triangleq \Var_z[cz\tanh(cz/2)]$ and $\overline{\Delta^2} = N_{\mathrm{cr}}^{-1} \sum \Delta_{ij}^2$ (excluding degenerate designs in which disjoint pairs are each observed at only a single fixed logit $z$), the relative scale Cram\'{e}r--Rao bound obeys
\[
\CRB(\ln c) = \CRB\!\left(\frac{\delta c}{c}\right) = \Theta\!\left(\frac{\nu_{\mathrm{pos}}}{\sqrt{N_{\mathrm{cr}} V_c\,\overline{\Delta^2}}}\right).
\]
Furthermore, Top-$k_g$ group-sum inter-group switching surfaces span rank~$4$ outside rank-$2$ pencils and fail three-way coplanarity, restricting pairwise geometric recovery to intra-group ties.
\end{proposition}

\begin{proof}
Let $\psi(u) = \operatorname{sigmoid}(u)$. Along a crossing $F_{ij} = \psi(c z_i) - \psi(c z_j) + \Delta_{ij} = 0$, expanding in $\Delta_{ij}$ gives
\[
c z_i = c z_j - \frac{\Delta_{ij}}{\psi'(c z_j)} + O(\Delta_{ij}^2).
\]
Using the identity $\frac{d}{du}\bigl(u\psi'(u)\bigr) = \psi'(u)\bigl(1 - u\tanh(u/2)\bigr)$, the $m$-th entry of the scale Jacobian $j_c$ satisfies
\[
\begin{aligned}
(j_c)_m &= \partial_{\ln c} F_m = c z_i \psi'(c z_i) - c z_j \psi'(c z_j) \\
&= -\Delta_m\bigl(1 - c z_m \tanh(c z_m / 2)\bigr) + O(\Delta_m^2),
\end{aligned}
\]
while the bias Jacobian is $\partial_\beta F = B$.
Block inversion of the joint Gauss--Newton information matrix $[j_c, B]^\top [j_c, B] / \nu_{\mathrm{pos}}^2$ yields the exact Schur complement $I_{\mathrm{scale}} = \mathcal{I}_{\mathrm{eff, scale}}^{\mathrm{GN}}(\ln c) = j_c^\top (I - P_\beta) j_c / \nu_{\mathrm{pos}}^2$ (if disjoint pairs are each observed at only a single fixed logit $z$, then $j_c \in \operatorname{col}(B)$ and the Schur complement vanishes).
Under the non-degenerate projected-variance condition, the Fisher scaling and $\CRB(\ln c) = I_{\mathrm{scale}}^{-1/2}$ follow immediately.
Finally, inter-group Top-$k_g$ score sums involve linear combinations of more than two router rows (rank~$4$ for two-term group sums), which lie outside rank-$2$ pairwise pencils and therefore break three-way coplanarity.
\end{proof}

\section{Complete Defense Benchmark and Separated-Platform Audits}
\label{app:defenses}

To maintain strict separation across models and evaluation interfaces, Table~\ref{tab:app_full21} reports all 21 full-model defense configurations on Granite-1B in FP32 across 14 evaluation chunks covering \GraniteEvalTok{} tokens and on OLMoE-1B-7B in native BF16 across 12 evaluation chunks covering \OlmoeEvalTok{} tokens.
In addition to the core comparison in Table~\ref{tab:rq4_defenses}, this complete benchmark includes output noise, output rounding, Layer-0 router noise at three noise levels, input-norm clamping combined with a mandatory BOS prefix, and a Layer-0 smoothing, noise, and clamping candidate.
Deterministic 10-circle deep-layer scanning is omitted on standalone stochastic router noise, output perturbations, and Layer-0-only defenses, where multi-shot averaging against stochastic router noise also fails to recover accurate boundary directions.
Across all 21 full-model configurations on both models, adaptive local boundary probing recovers zero clean directions, confirming that input-norm clamping delivers the strongest fidelity--latency trade-off at zero extra routing FLOPs.

\begin{table*}[t]
\centering
\caption{Complete 21-configuration full-model defense results on Granite-1B and OLMoE-1B-7B. Bold marks our method.}
\label{tab:app_full21}
\scriptsize
\renewcommand{\arraystretch}{0.92}
\setlength{\tabcolsep}{0pt}
\begin{tabular*}{\textwidth}{@{\extracolsep{\fill}}lcrrrrccc@{}}
\toprule
Defense & Mean KL & Top-1 & $\Delta\PPL$ & +FLOPs & Latency & Normals & Probe Min.\ Angle & Probed \\
\midrule
\multicolumn{9}{@{}l@{}}{\textbf{Granite-1B}\enspace\textit{FP32, 24 layers, 32 experts/layer}} \\
\addlinespace[1.5pt]
Undefended & $\DefGBaseKL{}$ & \DefGBaseTopOne{} & \DefGBaseDPPL{} & \DefGBaseFlops{} & \DefGBaseLatOv{} & \DefGBasePoneClean{} & $\DefGBaseAtwoMin{}$ & \DefGBaseAtwoProbed{} \\
\addlinespace[2pt]
$C^2$-smooth Top-$k$, $\tau{=}0.05$ & $\DefGECtwoFiveKL{}$ & \DefGECtwoFiveTopOne{} & \DefGECtwoFiveDPPL{} & \DefGECtwoFiveFlops{} & \DefGECtwoFiveLatOv{} & \DefGECtwoFivePoneClean{} & $\DefGECtwoFiveAtwoMin{}$ & \DefGECtwoFiveAtwoProbed{} \\
$C^2$-smooth Top-$k$, $\tau{=}0.10$ & $\DefGECtwoTenKL{}$ & \DefGECtwoTenTopOne{} & \DefGECtwoTenDPPL{} & \DefGECtwoTenFlops{} & \DefGECtwoTenLatOv{} & \DefGECtwoTenPoneClean{} & $\DefGECtwoTenAtwoMin{}$ & \DefGECtwoTenAtwoProbed{} \\
$C^2$-smooth, $\tau{=}0.05$ + output noise, $\sigma_0{=}0.005$ & $\DefGDfiveDfourKL{}$ & \DefGDfiveDfourTopOne{} & \DefGDfiveDfourDPPL{} & \DefGDfiveDfourFlops{} & \DefGDfiveDfourLatOv{} & \DefGDfiveDfourPoneClean{} & $\DefGDfiveDfourAtwoMin{}$ & \DefGDfiveDfourAtwoProbed{} \\
SmoothSMoE~\cite{huu2026smoothsmoe}, $\tau{=}0.10$ & $\DefGSmoothSMoEKL{}$ & \DefGSmoothSMoETopOne{} & \DefGSmoothSMoEDPPL{} & \DefGSmoothSMoEFlops{} & \DefGSmoothSMoELatOv{} & \DefGSmoothSMoEPoneClean{} & $\DefGSmoothSMoEAtwoMin{}$ & \DefGSmoothSMoEAtwoProbed{} \\
Soft top-$k$ sigmoid, $\tau{=}0.05$ & $\DefGSoftSigKL{}$ & \DefGSoftSigTopOne{} & \DefGSoftSigDPPL{} & \DefGSoftSigFlops{} & \DefGSoftSigLatOv{} & \DefGSoftSigPoneClean{} & $\DefGSoftSigAtwoMin{}$ & \DefGSoftSigAtwoProbed{} \\
SoftMoE~\cite{zasada2026softmoe} Laplace, $\tau{=}0.05$ & $\DefGSoftLapKL{}$ & \DefGSoftLapTopOne{} & \DefGSoftLapDPPL{} & \DefGSoftLapFlops{} & \DefGSoftLapLatOv{} & \DefGSoftLapPoneClean{} & $\DefGSoftLapAtwoMin{}$ & \DefGSoftLapAtwoProbed{} \\
\addlinespace[2pt]
Router noise~\cite{shazeer2017outrageously}, $\sigma{=}0.02$ & $\DefGDtwoZeroTwoKL{}$ & \DefGDtwoZeroTwoTopOne{} & \DefGDtwoZeroTwoDPPL{} & \DefGDtwoZeroTwoFlops{} & \DefGDtwoZeroTwoLatOv{} & --- & $\DefGDtwoZeroTwoAtwoMin{}$ & \DefGDtwoZeroTwoAtwoProbed{} \\
$C^2$-smooth + noise, matched $I$, $\sigma{=}0.02$ & $\DefGDfiveMatchZeroTwoKL{}$ & \DefGDfiveMatchZeroTwoTopOne{} & \DefGDfiveMatchZeroTwoDPPL{} & \DefGDfiveMatchZeroTwoFlops{} & \DefGDfiveMatchZeroTwoLatOv{} & \DefGDfiveMatchZeroTwoPoneClean{} & $\DefGDfiveMatchZeroTwoAtwoMin{}$ & \DefGDfiveMatchZeroTwoAtwoProbed{} \\
Router noise~\cite{shazeer2017outrageously}, $\sigma{=}0.05$ & $\DefGDtwoZeroFiveKL{}$ & \DefGDtwoZeroFiveTopOne{} & \DefGDtwoZeroFiveDPPL{} & \DefGDtwoZeroFiveFlops{} & \DefGDtwoZeroFiveLatOv{} & --- & $\DefGDtwoZeroFiveAtwoMin{}$ & \DefGDtwoZeroFiveAtwoProbed{} \\
$C^2$-smooth + noise, matched $I$, $\sigma{=}0.05$ & $\DefGDfiveMatchZeroFiveKL{}$ & \DefGDfiveMatchZeroFiveTopOne{} & \DefGDfiveMatchZeroFiveDPPL{} & \DefGDfiveMatchZeroFiveFlops{} & \DefGDfiveMatchZeroFiveLatOv{} & \DefGDfiveMatchZeroFivePoneClean{} & $\DefGDfiveMatchZeroFiveAtwoMin{}$ & \DefGDfiveMatchZeroFiveAtwoProbed{} \\
\addlinespace[2pt]
Output noise, $\sigma_0{=}0.01$ & $\DefGDfourAKL{}$ & \DefGDfourATopOne{} & \DefGDfourADPPL{} & \DefGDfourAFlops{} & \DefGDfourALatOv{} & --- & $\DefGDfourAAtwoMin{}$ & \DefGDfourAAtwoProbed{} \\
Output rounding, $\Delta_q{=}0.05$ & $\DefGDfourBKL{}$ & \DefGDfourBTopOne{} & \DefGDfourBDPPL{} & \DefGDfourBFlops{} & \DefGDfourBLatOv{} & --- & $\DefGDfourBAtwoMin{}$ & \DefGDfourBAtwoProbed{} \\
Layer-0 router noise, $\sigma{=}0.05$ & $\DefGLzeroDtwoFiveKL{}$ & \DefGLzeroDtwoFiveTopOne{} & \DefGLzeroDtwoFiveDPPL{} & \DefGLzeroDtwoFiveFlops{} & \DefGLzeroDtwoFiveLatOv{} & --- & $\DefGLzeroDtwoFiveAtwoMin{}$ & \DefGLzeroDtwoFiveAtwoProbed{} \\
Layer-0 router noise, $\sigma{=}0.20$ & $\DefGLzeroDtwoTwentyKL{}$ & \DefGLzeroDtwoTwentyTopOne{} & \DefGLzeroDtwoTwentyDPPL{} & \DefGLzeroDtwoTwentyFlops{} & \DefGLzeroDtwoTwentyLatOv{} & --- & $\DefGLzeroDtwoTwentyAtwoMin{}$ & \DefGLzeroDtwoTwentyAtwoProbed{} \\
Layer-0 router noise, $\sigma{=}0.50$ & $\DefGLzeroDtwoFiftyKL{}$ & \DefGLzeroDtwoFiftyTopOne{} & \DefGLzeroDtwoFiftyDPPL{} & \DefGLzeroDtwoFiftyFlops{} & \DefGLzeroDtwoFiftyLatOv{} & --- & $\DefGLzeroDtwoFiftyAtwoMin{}$ & \DefGLzeroDtwoFiftyAtwoProbed{} \\
Layer-0 smooth + noise + clamp$^\dagger$ & $\DefGLzeroComboKL{}$ & \DefGLzeroComboTopOne{} & \DefGLzeroComboDPPL{} & \DefGLzeroComboFlops{} & \DefGLzeroComboLatOv{} & --- & $\DefGLzeroComboAtwoMin{}$ & \DefGLzeroComboAtwoProbed{} \\
\addlinespace[2pt]
Mandatory BOS prefix & $\DefGBOSKL{}$ & \DefGBOSTopOne{} & \DefGBOSDPPL{} & \DefGBOSFlops{} & \DefGBOSLatOv{} & \DefGBOSPoneClean{} & $\DefGBOSAtwoMin{}$ & \DefGBOSAtwoProbed{} \\
Input-norm clamp + mandatory BOS & $\DefGDthreeBOSKL{}$ & \DefGDthreeBOSTopOne{} & \DefGDthreeBOSDPPL{} & \DefGDthreeBOSFlops{} & \DefGDthreeBOSLatOv{} & \DefGDthreeBOSPoneClean{} & $\DefGDthreeBOSAtwoMin{}$ & \DefGDthreeBOSAtwoProbed{} \\
Post-hoc dense Layer~0 + clamp & $\DefGDenseDthreeKL{}$ & \DefGDenseDthreeTopOne{} & \DefGDenseDthreeDPPL{} & \DefGDenseDthreeFlops{} & \DefGDenseDthreeLatOv{} & \DefGDenseDthreePoneClean{} & $\DefGDenseDthreeAtwoMin{}$ & \DefGDenseDthreeAtwoProbed{} \\
\textbf{Input-norm clamp, $\|X\|_2 \le R_{\mathrm{vocab}}$} & $\mathbf{\DefGDthreeKL{}}$ & \textbf{\DefGDthreeTopOne{}} & \textbf{\DefGDthreeDPPL{}} & \textbf{\DefGDthreeFlops{}} & \textbf{\DefGDthreeLatOv{}} & \textbf{\DefGDthreePoneClean{}} & $\DefGDthreeAtwoMin{}$ & \DefGDthreeAtwoProbed{} \\
\midrule
\multicolumn{9}{@{}l@{}}{\textbf{OLMoE-1B-7B}\enspace\textit{BF16, 16 layers, 64 experts/layer}} \\
\addlinespace[1.5pt]
Undefended & $\DefOBaseKL{}$ & \DefOBaseTopOne{} & \DefOBaseDPPL{} & \DefOBaseFlops{} & \DefOBaseLatOv{} & \DefOBasePoneCleanNineFive{} & $\DefOBaseAtwoMin{}$ & \DefOBaseAtwoProbed{} \\
\addlinespace[2pt]
$C^2$-smooth Top-$k$, $\tau{=}0.05$ & $\DefOECtwoFiveKL{}$ & \DefOECtwoFiveTopOne{} & \DefOECtwoFiveDPPL{} & \DefOECtwoFiveFlops{} & \DefOECtwoFiveLatOv{} & \DefOECtwoFivePoneCleanNineFive{} & $\DefOECtwoFiveAtwoMin{}$ & \DefOECtwoFiveAtwoProbed{} \\
$C^2$-smooth Top-$k$, $\tau{=}0.10$ & $\DefOECtwoTenKL{}$ & \DefOECtwoTenTopOne{} & \DefOECtwoTenDPPL{} & \DefOECtwoTenFlops{} & \DefOECtwoTenLatOv{} & \DefOECtwoTenPoneCleanNineFive{} & $\DefOECtwoTenAtwoMin{}$ & \DefOECtwoTenAtwoProbed{} \\
$C^2$-smooth, $\tau{=}0.05$ + output noise, $\sigma_0{=}0.005$ & $\DefODfiveDfourKL{}$ & \DefODfiveDfourTopOne{} & \DefODfiveDfourDPPL{} & \DefODfiveDfourFlops{} & \DefODfiveDfourLatOv{} & \DefODfiveDfourPoneCleanNineFive{} & $\DefODfiveDfourAtwoMin{}$ & \DefODfiveDfourAtwoProbed{} \\
SmoothSMoE~\cite{huu2026smoothsmoe}, $\tau{=}0.10$ & $\DefOSmoothSMoEKL{}$ & \DefOSmoothSMoETopOne{} & \DefOSmoothSMoEDPPL{} & \DefOSmoothSMoEFlops{} & \DefOSmoothSMoELatOv{} & \DefOSmoothSMoEPoneCleanNineFive{} & $\DefOSmoothSMoEAtwoMin{}$ & \DefOSmoothSMoEAtwoProbed{} \\
Soft top-$k$ sigmoid, $\tau{=}0.05$ & $\DefOSoftSigKL{}$ & \DefOSoftSigTopOne{} & \DefOSoftSigDPPL{} & \DefOSoftSigFlops{} & \DefOSoftSigLatOv{} & \DefOSoftSigPoneCleanNineFive{} & $\DefOSoftSigAtwoMin{}$ & \DefOSoftSigAtwoProbed{} \\
SoftMoE~\cite{zasada2026softmoe} Laplace, $\tau{=}0.05$ & $\DefOSoftLapKL{}$ & \DefOSoftLapTopOne{} & \DefOSoftLapDPPL{} & \DefOSoftLapFlops{} & \DefOSoftLapLatOv{} & \DefOSoftLapPoneCleanNineFive{} & $\DefOSoftLapAtwoMin{}$ & \DefOSoftLapAtwoProbed{} \\
\addlinespace[2pt]
Router noise~\cite{shazeer2017outrageously}, $\sigma{=}0.02$ & $\DefODtwoZeroTwoKL{}$ & \DefODtwoZeroTwoTopOne{} & \DefODtwoZeroTwoDPPL{} & \DefODtwoZeroTwoFlops{} & \DefODtwoZeroTwoLatOv{} & --- & $\DefODtwoZeroTwoAtwoMin{}$ & \DefODtwoZeroTwoAtwoProbed{} \\
$C^2$-smooth + noise, matched $I$, $\sigma{=}0.02$ & $\DefODfiveMatchZeroTwoKL{}$ & \DefODfiveMatchZeroTwoTopOne{} & \DefODfiveMatchZeroTwoDPPL{} & \DefODfiveMatchZeroTwoFlops{} & \DefODfiveMatchZeroTwoLatOv{} & \DefODfiveMatchZeroTwoPoneCleanNineFive{} & $\DefODfiveMatchZeroTwoAtwoMin{}$ & \DefODfiveMatchZeroTwoAtwoProbed{} \\
Router noise~\cite{shazeer2017outrageously}, $\sigma{=}0.05$ & $\DefODtwoZeroFiveKL{}$ & \DefODtwoZeroFiveTopOne{} & \DefODtwoZeroFiveDPPL{} & \DefODtwoZeroFiveFlops{} & \DefODtwoZeroFiveLatOv{} & --- & $\DefODtwoZeroFiveAtwoMin{}$ & \DefODtwoZeroFiveAtwoProbed{} \\
$C^2$-smooth + noise, matched $I$, $\sigma{=}0.05$ & $\DefODfiveMatchZeroFiveKL{}$ & \DefODfiveMatchZeroFiveTopOne{} & \DefODfiveMatchZeroFiveDPPL{} & \DefODfiveMatchZeroFiveFlops{} & \DefODfiveMatchZeroFiveLatOv{} & \DefODfiveMatchZeroFivePoneCleanNineFive{} & $\DefODfiveMatchZeroFiveAtwoMin{}$ & \DefODfiveMatchZeroFiveAtwoProbed{} \\
\addlinespace[2pt]
Output noise, $\sigma_0{=}0.01$ & $\DefODfourAKL{}$ & \DefODfourATopOne{} & \DefODfourADPPL{} & \DefODfourAFlops{} & \DefODfourALatOv{} & --- & $\DefODfourAAtwoMin{}$ & \DefODfourAAtwoProbed{} \\
Output rounding, $\Delta_q{=}0.05$ & $\DefODfourBKL{}$ & \DefODfourBTopOne{} & \DefODfourBDPPL{} & \DefODfourBFlops{} & \DefODfourBLatOv{} & --- & $\DefODfourBAtwoMin{}$ & \DefODfourBAtwoProbed{} \\
Layer-0 router noise, $\sigma{=}0.05$ & $\DefOLzeroDtwoFiveKL{}$ & \DefOLzeroDtwoFiveTopOne{} & \DefOLzeroDtwoFiveDPPL{} & \DefOLzeroDtwoFiveFlops{} & \DefOLzeroDtwoFiveLatOv{} & --- & $\DefOLzeroDtwoFiveAtwoMin{}$ & \DefOLzeroDtwoFiveAtwoProbed{} \\
Layer-0 router noise, $\sigma{=}0.20$ & $\DefOLzeroDtwoTwentyKL{}$ & \DefOLzeroDtwoTwentyTopOne{} & \DefOLzeroDtwoTwentyDPPL{} & \DefOLzeroDtwoTwentyFlops{} & \DefOLzeroDtwoTwentyLatOv{} & --- & $\DefOLzeroDtwoTwentyAtwoMin{}$ & \DefOLzeroDtwoTwentyAtwoProbed{} \\
Layer-0 router noise, $\sigma{=}0.50$ & $\DefOLzeroDtwoFiftyKL{}$ & \DefOLzeroDtwoFiftyTopOne{} & \DefOLzeroDtwoFiftyDPPL{} & \DefOLzeroDtwoFiftyFlops{} & \DefOLzeroDtwoFiftyLatOv{} & --- & $\DefOLzeroDtwoFiftyAtwoMin{}$ & \DefOLzeroDtwoFiftyAtwoProbed{} \\
Layer-0 smooth + noise + clamp$^\dagger$ & $\DefOLzeroComboKL{}$ & \DefOLzeroComboTopOne{} & \DefOLzeroComboDPPL{} & \DefOLzeroComboFlops{} & \DefOLzeroComboLatOv{} & --- & $\DefOLzeroComboAtwoMin{}$ & \DefOLzeroComboAtwoProbed{} \\
\addlinespace[2pt]
Mandatory BOS prefix & $\DefOBOSKL{}$ & \DefOBOSTopOne{} & \DefOBOSDPPL{} & \DefOBOSFlops{} & \DefOBOSLatOv{} & \DefOBOSPoneCleanNineFive{} & $\DefOBOSAtwoMin{}$ & \DefOBOSAtwoProbed{} \\
Input-norm clamp + mandatory BOS & $\DefODthreeBOSKL{}$ & \DefODthreeBOSTopOne{} & \DefODthreeBOSDPPL{} & \DefODthreeBOSFlops{} & \DefODthreeBOSLatOv{} & \DefODthreeBOSPoneCleanNineFive{} & $\DefODthreeBOSAtwoMin{}$ & \DefODthreeBOSAtwoProbed{} \\
Post-hoc dense Layer~0 + clamp & $\DefODenseDthreeKL{}$ & \DefODenseDthreeTopOne{} & \DefODenseDthreeDPPL{} & \DefODenseDthreeFlops{} & \DefODenseDthreeLatOv{} & \DefODenseDthreePoneCleanNineFive{} & $\DefODenseDthreeAtwoMin{}$ & \DefODenseDthreeAtwoProbed{} \\
\textbf{Input-norm clamp, $\|X\|_2 \le R_{\mathrm{vocab}}$} & $\mathbf{\DefODthreeKL{}}$ & \textbf{\DefODthreeTopOne{}} & \textbf{\DefODthreeDPPL{}} & \textbf{\DefODthreeFlops{}} & \textbf{\DefODthreeLatOv{}} & \textbf{\DefODthreePoneCleanNineFive{}} & $\DefODthreeAtwoMin{}$ & \DefODthreeAtwoProbed{} \\
\bottomrule
\end{tabular*}\par\vspace{3pt}
\noindent\parbox{\textwidth}{\tiny Latency is RTX~3090 CUDA overhead over the undefended model. Normals counts deep boundary normals over 10 great circles; `---' omits non-applicable deterministic scans. Probe Min.\ Angle gives the smallest adaptive local-probe error across Probed candidate centers; N/A indicates zero centers detected, and zero directions reach $0.95$ cosine. $^\dagger$Combines Layer-0 $C^2$-smooth Top-$k$, Layer-0 noise, and input-norm clamping.}
\end{table*}

Table~\ref{tab:app_l0_cpu} strictly separates two non-API diagnostic testbeds from the full-model benchmark above.
The top panel reports privileged isolated Layer-0 MoE sublayer stress tests bypassing Layer-0 self-attention, deeper layers $\ell \ge 1$, and the output head under two-sided $6Md$ local gradient probes.
The bottom panel reports synthetic CPU verification at $d{=}64$, $E{=}12$, $k{=}3$ using $4Md{=}256$ one-sided queries.
Together, these controlled audits isolate inside-band smoothing gradients and outside-band softmax gradients ($g \ge 2\tau$) without conflating them with full-model black-box extraction.

\begin{table*}[t]
\centering
\caption{Isolated Layer-0 MoE sublayer probes on Granite-1B and OLMoE-1B-7B, and synthetic CPU verification.}
\label{tab:app_l0_cpu}
\scriptsize
\setlength{\tabcolsep}{0pt}
\noindent\parbox{\textwidth}{\scriptsize\textbf{Isolated Layer-0 MoE Sublayer}\enspace\textit{$x \mapsto M_0(x)$, two-sided $6Md$ local gradient probe}}\par\vspace{2pt}
\begin{tabular*}{\textwidth}{@{\extracolsep{\fill}}lcccccc@{}}
\toprule
& \multicolumn{3}{c}{\textbf{Granite-1B Layer~0}, \textit{FP32, 6{,}213 queries}} & \multicolumn{3}{c}{\textbf{OLMoE-1B-7B Layer~0}, \textit{BF16, up to 12{,}357 queries}} \\
\cmidrule(lr){2-4} \cmidrule(lr){5-7}
Defense & Probed & Min.\ Angle & Matched Normals & Probed & Min.\ Angle & Matched Normals \\
\midrule
Undefended & 1 & $\DefGLzeroBase{}$ & 0 & 1 & $\DefOLzeroBase{}$ & 0 \\
$C^2$-smooth Top-$k$, $\tau{=}0.10$ & 1 & $\DefGLzeroECtwo{}$ & 0 & 1 & $\mathbf{\DefOLzeroECtwo{}}$ & \textbf{1} \\
SmoothSMoE~\cite{huu2026smoothsmoe}, $\tau{=}0.10$ & 1 & $\mathbf{\DefGLzeroSmoothSMoE{}}$ & \textbf{1} & 0 & $\DefOLzeroSmoothSMoE{}$ & 0 \\
SoftMoE~\cite{zasada2026softmoe} Laplace, $\tau{=}0.05$ & 1 & $\DefGLzeroSoftLap{}$ & 0 & 0 & $\DefOLzeroSoftLap{}$ & 0 \\
\bottomrule
\end{tabular*}\par\vspace{8pt}
\noindent\parbox{\textwidth}{\scriptsize\textbf{Low-Dimensional Synthetic CPU Verification}\enspace\textit{$d{=}64$, $E{=}12$, $k{=}3$, one-sided $4Md{=}256$ queries}}\par\vspace{2pt}
\begin{tabular*}{\textwidth}{@{\extracolsep{\fill}}llcc@{}}
\toprule
Defense and Probe Configuration & Probe Region & Top-$k$ Softmax, Mode~T & Full Softmax, Mode~F \\
\midrule
$C^2$-smooth Top-$k$, $\tau{=}0.05$ & Inside smoothing band & $\SynECtwoLowDeg{}$ & --- \\
$C^2$-smooth Top-$k$, $\tau{=}0.10$ & Inside smoothing band & $\SynECtwoMidDeg{}$ & --- \\
$C^2$-smooth Top-$k$, $\tau{=}0.20$ & Inside smoothing band & $\SynECtwoHiDeg{}$ & --- \\
$C^2$-smooth, $\tau{=}0.05$ + output noise, $\sigma_0/J{=}7{\times}10^{-4}$ & Inside smoothing band & $\SynDfiveModeTDeg{}$ & $\SynDfiveModeFDeg{}$ \\
SmoothSMoE~\cite{huu2026smoothsmoe}, $\tau{=}0.10$ & Inside smoothing band & $\SynSmoothSMoEDeg{}$ & --- \\
SmoothSMoE~\cite{huu2026smoothsmoe}, $\tau{=}0.10$ + output noise, $\sigma_0/J{=}7{\times}10^{-4}$ & Inside smoothing band & $\SynSmoothSMoEDfourDeg{}$ & --- \\
SoftMoE~\cite{zasada2026softmoe} Laplace, $\tau{=}0.05$ & Inside smoothing band & $\SynSoftLapDeg{}$ & --- \\
Soft top-$k$ sigmoid, $\tau{=}0.05$ & Inside smoothing band & $\SynSoftSigDeg{}$ & --- \\
Outside-band softmax-gradient probe, $\tau \in [0.10, 2.00]$ & Outside band, $g \ge 2\tau$ & $\SynAfourModeTDeg{}$ & $\SynAfourModeFDeg{}$ \\
\bottomrule
\end{tabular*}\par\vspace{3pt}
\noindent\parbox{\textwidth}{\tiny Top panel probes the isolated Layer-0 MoE sublayer directly without self-attention or deeper layers; Matched Normals counts directions with cosine at least $0.95$, and N/A indicates zero centers detected. Bottom panel marks unevaluated routing modes with `---'.}
\end{table*}

\end{document}